\documentclass[12pt,letterpaper]{article}

\usepackage[T1]{fontenc}
\usepackage[utf8]{inputenc}
\usepackage{lmodern}
\usepackage{amsmath,amsthm,amssymb,bbm}
\usepackage{enumitem}
\usepackage{graphicx,booktabs,array,caption,etoolbox,needspace}
\usepackage{microtype}
\usepackage[dvipsnames,svgnames,x11names]{xcolor}

\usepackage[authoryear,round]{natbib}
\bibpunct{(}{)}{;}{a}{}{,}
\usepackage[unicode,colorlinks=true,linkcolor=blue,filecolor=Maroon,
  citecolor=Blue,urlcolor=Blue]{hyperref}
\usepackage{bookmark,xurl}
\newcommand{\spacingset}[1]{\renewcommand{\baselinestretch}{#1}\small\normalsize}
\newcommand{\paperbodyspacing}{\spacingset{1}}

\newtheorem{theorem}{Theorem}
\newtheorem{lemma}[theorem]{Lemma}
\newtheorem{proposition}[theorem]{Proposition}
\theoremstyle{remark}
\newtheorem{remark}{Remark}
\newtheorem{assumption}{Assumption}
\theoremstyle{definition}
\newtheorem{algorithm}{Algorithm}

\newcommand{\E}{\mathbb{E}}
\newcommand{\bP}{\mathbb{P}}
\newcommand{\R}{\mathbb{R}}
\newcommand{\Var}{\mathrm{Var}}
\newcommand{\Cov}{\mathrm{Cov}}
\newcommand{\ind}{\mathbbm{1}}
\newcommand{\cA}{\mathcal{A}}
\newcommand{\cB}{\mathcal{B}}
\newcommand{\cD}{\mathcal{D}}
\newcommand{\cF}{\mathcal{F}}
\newcommand{\cH}{\mathcal{H}}
\newcommand{\cI}{\mathcal{I}}
\newcommand{\cJ}{\mathcal{J}}
\newcommand{\cX}{\mathcal{X}}
\newcommand{\cY}{\mathcal{Y}}
\newcommand{\cQ}{\mathcal{Q}}

\newsavebox{\tablebox}
\newenvironment{fitwidth}{\begin{lrbox}{\tablebox}}{\end{lrbox}\ifdim\wd\tablebox>\linewidth\resizebox{\linewidth}{!}{\usebox{\tablebox}}\else\usebox{\tablebox}\fi}

\let\originaltable\table
\let\endoriginaltable\endtable
\renewenvironment{table}[1][!t]{\originaltable[!t]}{\endoriginaltable}

\newcommand{\papertitle}{Comparing and Ranking Conditional Generative Models via Expected Conditional Maximum Mean Discrepancy}
\hypersetup{pdftitle={\papertitle},pdfauthor={Yanglei Song, Xinming Ma, Yun Yang, and Xiaofeng Shao},
  pdfkeywords={Conditional distribution; Generative model evaluation; Kernel score; Minimax testing; Simultaneous inference}}

\begin{document}
\spacingset{1}

\begin{center}
{\LARGE\bfseries \papertitle}

\medskip
{\large Yanglei Song, Xinming Ma, Yun Yang, and Xiaofeng Shao\footnote{Yanglei Song is Associate Professor at Department of Mathematics and Statistics at Queen's University, Canada.
Xinming Ma is a master's student at Department of Statistics and Data Science at Washington University in St Louis, USA.
Yun Yang is Associate Professor at University of Maryland College Park, USA.
Xiaofeng Shao is Professor at Department of Statistics and Data Science, and Department of Economics at Washington University in St Louis, USA.
Emails: \texttt{yanglei.song@queensu.ca}, \texttt{mxinming@wustl.edu}, \texttt{yy84@umd.edu} and \texttt{shaox@wustl.edu}.
Song's research is partially supported by NSERC Grant RGPIN-2020-04256.
Yang's research is partially supported by NSF grant DMS-2210717.
Shao's research is partially supported by NSF grants NSF-DMS 2526477 and NSF-DMS 2524356.}}
\end{center}
\medskip
\bigskip
\begin{abstract}
\paperbodyspacing
Comparing conditional generative models requires accounting for uncertainty in both observed and generated responses. We develop a paired test based on expected conditional maximum mean discrepancy (ECMMD) to assess whether one generator approximates the true conditional law more closely than another. The test averages paired kernel score differences over an independent evaluation sample of size $n$, with $M$ draws per generator at each covariate. We establish asymptotic size control and characterize power, allowing the variance of the paired difference to vanish. We show that the minimax separation rate for the difference in squared ECMMD ranges from $n^{-1/2}$ to $\max\{n^{-1},(nM)^{-1/2}\}$ across classes that differ in how close the generator laws must be when their risks are nearly equal. The paired test attains each rate without knowing the class. These rates are optimal among procedures that can use the evaluation sample and previous draws to choose the generator and covariate for each of their $2nM$ draws. For a growing family, we establish asymptotic validity for simultaneous pairwise comparisons, rank sets and a confidence set for all risk minimizers. We give a sufficient separation rate for reporting true orderings and excluding inferior generators. Simulations and two photometric redshift studies illustrate the procedures.
\end{abstract}
\paperbodyspacing

\section{Introduction}

A conditional generative model takes a covariate value as input and generates a random response. When several generators are available, we seek to determine whether one approximates the true conditional response law more closely than another, on average over the evaluation population. This question arises when comparing architectures, tuning parameters or numerical sampling schemes.  In our simultaneous comparison of ten galaxy
redshift generators (Section~\ref{sec:sdss}), for example, an empirical ranking alone does not tell us which pairwise orderings the data support. Quantifying uncertainty in these comparisons requires accounting for variation from both the evaluation sample and the finite draws from each generator.  In this work, we develop paired tests for differences in fit and establish how small a difference can be detected for a given evaluation sample size and generation budget. For several generators, we give simultaneous rank sets and a confidence set for all generators attaining the best fit among the candidates.

The generators in such a comparison may represent the conditional distribution in different ways. Mixture density networks \citep{bishop1994} and conditional neural spline flows
\citep{durkan2019,winkler2019}, for example, specify a conditional density. Diffusion-based regression \citep{han2022} and flow matching \citep{lipman2023} with covariates as inputs \citep{wildberger2023} generate responses from noise through a sequence of sampling steps. Engression \citep{shen2025} and Wasserstein generative regression \citep{song2026} provide conditional draws without an explicit density. We therefore use a common criterion whose pairwise differences can be estimated using only observed responses and conditional draws from each generator.

Let $P(\cdot\mid x)$ denote the true conditional response law and $Q_\ell(\cdot\mid x)$ the law of generator $\ell$, for
$\ell=1,\ldots,L$. We measure fit by the squared expected conditional maximum mean discrepancy (ECMMD) between the true and generated conditional laws \citep{huang2022,chatterjee2024}. For a fixed response kernel $K$, let $d_\ell$ denote this squared discrepancy, which we call the ECMMD risk of generator $\ell$. Define
\[
d_\ell=\E_X\!\left[\operatorname{MMD}_K^2
  \bigl(P(\cdot\mid X),Q_\ell(\cdot\mid X)\bigr)\right],
\qquad \Delta_{\ell k}=d_k-d_\ell,
\]
where the expectation is over the evaluation covariate distribution. A positive $\Delta_{\ell k}$ favors generator $\ell$.  With a characteristic
response kernel, ECMMD is zero exactly when the conditional laws agree at almost every evaluation covariate value.

Other criteria differ in what they require from the generator and which discrepancies they can detect. \citet{gao2026} construct confidence intervals for differences in integrated Kullback--Leibler (KL) risk using conditional density ratios at the observed responses, which implicit generators generally do not provide. \citet{soloveitchik2021} introduce the conditional Fr\'echet Inception Distance (CFID) using a joint Gaussian approximation to covariate and response features. They give a plug-in estimator but do not develop a test for comparing the CFIDs of two generators. \citet{okita2026} computes Fr\'echet distances between observed and generated features within strata. Both Fr\'echet-based criteria can miss distributional differences when the feature means and covariances used in the comparison agree. Appendix~\ref{app:sec:literature} relates our comparison to tests of equality of conditional laws and to proper scoring rules, and discusses limitations of the KL comparison and CFID.
\citet{huang2022} also consider MMD between the joint laws of covariates and responses using a product kernel. When the covariate kernel becomes nearly constant in high dimensions, joint MMD primarily reflects
differences between the marginal response laws and can have low
sensitivity to differences in conditional fit \citep{jin2026}. For unconditional generators, \citet{bounliphone2016} compare two MMDs while accounting for the dependence induced by a shared reference sample, whereas we study paired comparisons of conditional fit.

In this work, we fix the generators before observing an independent evaluation sample of $n$ covariate--response pairs $(X_i,Y_i)$. We observe one response $Y_i$ at each $X_i$, but we can draw a response from any generator at any covariate value. With $M\geq2$ independent draws from a generator at each observed
$X_i$, \citet{huang2022} estimate its ECMMD risk up to a common term using a finite-sample version of the kernel score \citep{gneiting2007}.
To compare generators $\ell$ and $k$, we use the paired difference $S_{i\ell}-S_{ik}$ between their scores in \eqref{eq:score}, which has mean $\Delta_{\ell k}=d_k-d_\ell$. Because both generators are evaluated on the same observations, the variance of the paired difference can be of smaller order than either marginal score variance. For example, when the two generators have the same conditional
law, $\Var(S_{i\ell}-S_{ik})=O(M^{-1})$ as $M\to\infty$, while the marginal score variances can remain bounded away from zero
(Lemma~\ref{lem:scalar-variance} and Section~\ref{sec:m1-main}).
We note that in experiments on temperature and wind speed forecasting, \citet{chen2024ensemble} use paired differences in energy and variogram scores to compare ensemble postprocessing methods.

Our contributions are as follows. First, we determine how small a
positive difference in ECMMD risk can be detected with $n$ evaluation observations and a budget of $2nM$ generator draws. We consider testing $H_0:\Delta_{12}\leq0$ against $H_1:\Delta_{12}>0$, where $\Delta_{12}=d_2-d_1$. At each step, a procedure may draw a response from either generator at any covariate value, using the evaluation sample and all previous draws to make both choices. Let $b$ be the ECMMD between the two generator laws. We consider alternatives satisfying $b^2\leq R\Delta_{12}^{\gamma}$, with $R$ fixed and $0\leq\gamma\leq 1$ (Section~\ref{sec:scalar-minimax}). Thus, larger values of $\gamma$ require the generator laws to be closer when their risks are nearly equal. At a fixed asymptotic level, uniform consistency is possible if and only if the minimum risk gap is of
larger order than
$\max\{n^{-1/(2-\gamma)},(nM)^{-1/2}\}$. At $\gamma=0$, this minimax rate is $n^{-1/2}$ for every $M$. For $\gamma>0$, additional draws improve the rate until $M$ is of order $n^{\gamma/(2-\gamma)}$, beyond which the rate is $n^{-1/(2-\gamma)}$.

Second, we develop a paired test that averages kernel score differences over the evaluation sample, using $M$ draws from each generator at each observed covariate. Under a moment condition that allows the variance of the paired difference to vanish, we establish asymptotic size control and characterize power.  We identify settings in which size control
holds whether $M$ is fixed or grows at any rate with $n$. We also give a nondegeneracy condition on the variance due to finite generation under which $M=o(n)$ suffices. In addition, we show that the paired test attains the minimax separation rate above without knowing $\gamma$. To quantify the gain
from pairing, we compare the test with a procedure that projects
jointly calibrated intervals for the two mean scores to an interval for their difference. When $M\asymp n$, there are alternatives with $n^{-1}\ll\Delta_{12}\ll n^{-1/2}$ for which the power of the paired test tends to one and that of the projection procedure tends to zero.

Third, we develop simultaneous inference for $L$ conditional generators, allowing $L$ to grow with $n$. We use paired score differences and stepdown calibration \citep{romano2005} to construct pairwise comparisons that asymptotically control the probability of reporting any incorrect ordering. These comparisons yield simultaneous rank sets that cover the full range of ranks allowed by ties \citep{mogstad2024}. To identify plausible minimizers, we adapt the candidatewise comparisons of \citet{lei2020}. We compare each generator with all its competitors using the full evaluation sample and calibrate the candidatewise tests jointly by stepdown. The resulting confidence set contains \emph{all} population minimizers
with asymptotic probability at least $1-\alpha$, yet it can exclude a generator whose rank set includes first place. Under the corresponding pairwise risk-gap conditions, the
two-generator rate with $n/\log L$ in place of $n$ suffices both
to report true orderings and to exclude inferior generators.

Finally, we present simulation studies that examine error control
and show how pairing and additional generator draws affect power.
In our Sloan Digital Sky Survey study with 100 photometric covariates, four of the ten generators have simultaneous rank sets that include first place, while the direct test of optimality retains three as possible risk minimizers. In GalaxiesML, we compare ten pretrained image encoders for redshift prediction using mixture density networks and neural spline flows. The two analyses support the same ordering
for 41 of the 45 encoder pairs.

The rest of the paper is organized as follows.
Section~\ref{sec:scalar} develops the paired test for two generators and
establishes its size, power and minimax properties.
Section~\ref{sec:method} presents the simultaneous
procedures and their guarantees. Sections~\ref{sec:simulations}
and~\ref{sec:real-data} give the numerical studies and the two applications,
followed by discussion in Section~\ref{sec:discussion}.

\section{Comparing two conditional generators}
\label{sec:scalar}
Let $(X,Y)$ take values in $\cX\times\cY$, with covariate law $P_X$ and conditional response law $P(\cdot\mid x)$. Suppose we observe an i.i.d.\ \textit{evaluation} sample $\{(X_i,Y_i): i \in [n]:= \{1,\ldots,n\}\}$,  and compare two conditional generators with output laws $Q_1(\cdot\mid x)$ and $Q_2(\cdot\mid x)$. The generators are constructed independently of the evaluation sample. All inference is conditional on the data and randomization used to construct them.

Let $K:\cY \times \cY \to [0,\infty)$ be a \textit{fixed} positive definite response kernel, with $0<\sup_{y \in \cY} K(y,y)\leq C_K<\infty$, where $C_K$ is a constant. Let $\cH$ be its reproducing kernel Hilbert space (RKHS) and write $\phi(y)=K(y,\cdot)$. We assume that $\cX$ and $\cY$ are standard Borel spaces, the conditional laws are measurable probability kernels, and $\phi$ is strongly measurable; see \cite[Remark 15]{huang2022kernel}. Define the conditional mean embeddings $\mu_P(x)=\int \phi(y) P(dy|x)$ and $\mu_j(x)=\int \phi(y) Q_j(dy|x)$. We measure the discrepancy between generator $j$ and the true conditional law by the squared expected conditional MMD (ECMMD), and define its value $d_j$ and the difference in squared ECMMD
$\Delta$ by
\begin{equation}\label{eq:target}
d_j=\E\|\mu_P(X)-\mu_j(X)\|_{\cH}^2,
\qquad \Delta=\Delta_{12}=d_2-d_1.
\end{equation}
Our goal is to test whether generator 1 has smaller ECMMD risk than generator 2 in the evaluation population:
\begin{equation}\label{eq:scalar-hypothesis}
H_0:\Delta\leq0\qquad\text{versus}\qquad H_1:\Delta>0.
\end{equation}
Note that the two generators can have the same risk even when their conditional laws differ.

\begin{remark}
In \cite{huang2022}, ECMMD is proposed to compare generative models. Specifically, for each $j$,
$d_j = C_0- \E\left[2\langle \mu_P(X), \mu_j(X) \rangle_{\cH} - \|\mu_{j}(X)\|_{\cH}^2\right]$, where $C_0 :=\E\|\mu_P(X)\|^2$.
Since $C_0$ is common to all conditional generators, it is equivalent to rank them in terms of $d_j-C_0$. \citet{huang2022} develop an unbiased estimator of
$d_j-C_0$ and analyze its variance. We use paired score differences to construct tests and confidence sets for ECMMD comparisons.
\end{remark}

\subsection{Paired inference and variance}
In this subsection, we consider a paired approach to test \eqref{eq:scalar-hypothesis}. For $i \in [n]$ and $j \in [2]$, at each $X_i$, we generate $M=M_n\geq2$ responses $\widetilde Y_{ijm}$ from generator $j$ for $m \in [M]$. Given $X_i$, these responses have laws $Q_j(\cdot\mid X_i)$, are mutually independent, and are independent of $Y_i$. In addition,  $(X_i,Y_i,(\widetilde Y_{ijm})_{j\in[2],m\in[M]})$ are independent over $i\in[n]$. Define
\begin{equation}\label{eq:score}
S_{ij}=\frac2M\sum_{m=1}^M K(Y_i,\widetilde Y_{ijm})
-\binom M2^{-1}\sum_{1\leq m<m' \leq M}K(\widetilde Y_{ijm},\widetilde Y_{ijm'}),\qquad j=1,2.
\end{equation}
Note that $\E S_{ij}=\E\|\mu_P(X)\|^2-d_j$. In addition, let
\begin{equation}\label{eq:contrast}
Z_{i,M}=Z_i^{(12)}=S_{i1}-S_{i2},\quad
\widehat\Delta=\widehat\Delta_{12}=\frac1n\sum_iZ_{i,M},\quad
\widehat\sigma^2=\widehat v_{12}=\frac1n\sum_i(Z_{i,M}-\widehat\Delta)^2.
\end{equation}
The paired mean $\widehat\Delta$ is unbiased for $\Delta$, and $\widehat\sigma^2$ estimates the variance of $Z_{i,M}$. For $0<\alpha<1$ and the standard normal $(1-\alpha)$ quantile $z_{1-\alpha}$, we reject $H_0$ if and only if
\begin{equation}\label{eq:scalar-test}
T_{n,M}:=\frac{\sqrt n\widehat\Delta}{\widehat\sigma}>z_{1-\alpha},
\end{equation}
where we set $T_{n,M}=0$ when $\widehat\sigma=0$. We write $\psi_{n,M}:=\ind\{T_{n,M}>z_{1-\alpha}\}$ for this test.

The standard error of $\widehat\Delta$ is $\sigma_M/\sqrt n$, where $\sigma_M^2=\Var(Z_{i,M})$. The next lemma decomposes and bounds the variance $\sigma_M^2$.  Let $(X,Y,(\widetilde Y_{jm})_{j,m},Z_M)$ have the same distribution as $(X_i,Y_i,(\widetilde Y_{ijm})_{j,m},Z_{i,M})$. Define $\bar\mu(x):=(\mu_1(x)+\mu_2(x))/2$.
If we were to generate infinitely many responses at $X$, then the almost sure limit of $Z_M$ would be
\begin{equation}\label{eq:scalar-ideal}
Z_\infty:=\E[Z_M\mid X,Y]
=2\langle\phi(Y)-\bar\mu(X),\delta(X)\rangle_{\cH},\quad \text{ where } \;\delta(x):=\mu_1(x)-\mu_2(x).
\end{equation}

\begin{lemma}\label{lem:scalar-variance}
Let  $\zeta_{jm}:=\phi(\widetilde Y_{jm})-\mu_j(X)$, and define
\begin{equation}\label{eq:second_moments}
a_0:=\Var(Z_\infty),\quad
a_1:=4\sum_{j=1}^2\E\langle\phi(Y)-\mu_j(X),\zeta_{j1}\rangle_{\cH}^2,
\qquad
a_2:=2\sum_{j=1}^2\E\langle\zeta_{j1},\zeta_{j2}\rangle_{\cH}^2.
\end{equation}
Then we have
\begin{equation}\label{eq:scalar-variance}
\sigma_M^2=a_0+\frac{a_1}{M}+\frac{a_2}{M(M-1)},
\qquad
\sigma_M^2\leq16C_K \E\|\delta(X)\|_{\cH}^2 +\frac{32C_K^2}{M}.
\end{equation}
\end{lemma}

The proof of Lemma~\ref{lem:scalar-variance} is given in Appendix~\ref{app:sec:variance}. In the decomposition, $a_0 = \Var(Z_\infty)$ is the variance after generation is averaged out, while the other two terms are due to finite generation. Their coefficients $a_1$ and $a_2$ do not depend on $M$.  When the candidate mean embeddings are close, $\E\|\delta(X)\|_{\cH}^2$ is small, yielding a small $a_0$ and, for sufficiently large $M$, a small $\sigma_M^2$. This happens, for example, when both candidates approximate $P(\cdot\mid x)$ sufficiently accurately in ECMMD, since $\E\|\delta(X)\|_{\cH}^2\leq2(d_1+d_2)$.

To choose $M$ in practice, we may estimate $\{a_j\}$ from an
independent pilot sample. We then look for the smallest $M$ for
which the estimated variance due to finite generation is at most a specified fraction of that from the evaluation sample. See  Appendix~\ref{app:pilot-choice-M} for details and the computational cost of the comparison, and Appendix~\ref{app:gaussian-pilot-M} for a simulation study.

\subsection{Size control and power analysis}
We assume $n, M\geq2$ and, to avoid degenerate cases, $\sigma_M^2>0$.  We use normal approximation \citep{bentkus1996berry} for Studentized means to establish size and power, allowing both the population laws and $M$ to vary with $n$.

\begin{theorem}[Size control  of the paired test]\label{thm:scalar-size}
Fix $0<\alpha<1$. There is a constant $C_\alpha$, depending only on $\alpha$, such that, under $H_0$ in \eqref{eq:scalar-hypothesis},
\begin{equation}
\bP(\psi_{n,M}=1)\leq\alpha+C_\alpha\frac{\beta_{3,M}}{\sqrt n}, \;\; \text{ where } \;\; \beta_{3,M}
:=\frac{\E|Z_M-\Delta|^3}{\sigma_M^3}.
\end{equation}
At the boundary $\Delta=0$, $\big|\bP(\psi_{n,M}=1)-\alpha\big|
\leq C_\alpha\frac{\beta_{3,M}}{\sqrt n}$.
\end{theorem}
See Appendix~\ref{app:proof:scalar-size} for the proof. Consequently, if $\beta_{3,M}/\sqrt n\to0$, the test has asymptotic level at most $\alpha$ under $H_0$, and rejection probability tending to $\alpha$ when $\Delta=0$. These conclusions hold uniformly over families for which $\sup\beta_{3,M}/\sqrt n\to0$.

To make the dependence on $M$ more explicit, define
\begin{equation}\label{eq:scalar-component-moments}
m_0:=\E|Z_\infty-\Delta|^3,\quad m_1:=\sum_{j=1}^2\E|\langle\phi(Y)-\mu_j(X),\zeta_{j1}\rangle_{\cH}|^3,
\quad
m_2:=\sum_{j=1}^2\E|\langle\zeta_{j1},\zeta_{j2}\rangle_{\cH}|^3,
\end{equation}
where $\zeta_{jm}$ is defined in Lemma~\ref{lem:scalar-variance}. These quantities do not depend on $M$ and are the third-moment analogues of $a_0,a_1,a_2$ in \eqref{eq:second_moments}. For a universal constant $C$, we have
\begin{equation}\label{eq:scalar-explicit-moment}
\frac{\beta_{3,M}}{\sqrt n}
\leq\frac{C}{\sqrt n}
\frac{m_0+M^{-3/2}m_1+\{M(M-1)\}^{-3/2}m_2}
{[a_0+a_1/M+a_2/\{M(M-1)\}]^{3/2}}.
\end{equation}
Thus, the right-hand side tending to zero is sufficient for size validity; see Appendix~\ref{app:proof:scalar-moment-checks} for the proof. The population quantities $a_\ell$ and $m_\ell$ may vary with $n$.

In particular, suppose that, for a constant $C'<\infty$ independent of $n$,
\begin{equation}\label{eq:scalar-relative-moments}
m_\ell\leq C'a_\ell^{3/2},\qquad \ell\in\{0,1,2\}.
\end{equation}
Then $\beta_{3,M}\leq CC'$ uniformly over $M\geq2$, so the error
term in Theorem~\ref{thm:scalar-size} is $O(n^{-1/2})$ with no restriction on $M$.  These conditions allow any of $a_0,a_1,a_2$ to vanish, and  cover cases in which $n\sigma_M^2$ stays bounded or tends to zero. Note that if $P_X$, $P(\cdot\mid x)$ and both candidate laws are fixed, such a finite $C'$ always exists.

A simpler sufficient condition for $\beta_{3,M}/\sqrt n\to0$ is that
$n\left(a_0+\frac{a_1}{M}+\frac{a_2}{M(M-1)}\right)$ tends to $\infty$.
Indeed, since the kernel is bounded, we show  in Appendix~\ref{app:proof:scalar-moment-checks} that $\beta_{3,M}/\sqrt n\leq12C_K/\sqrt{n\sigma_M^2}$. Thus, for example, if $a_0\geq\kappa>0$ for some constant $\kappa$, we have size validity for arbitrary $M\geq2$. If $a_1\geq\kappa'>0$ for some constant $\kappa'$, then $M=o(n)$ suffices without a lower bound on $a_0$.
The lower bound on $a_1$ is natural when the generators approach a nondegenerate true conditional law. For example, suppose that $P_X$ and $P$ are fixed and $\E_X d_{\rm TV}\{Q_j(\cdot\mid X),P(\cdot\mid X)\}\to0$ for $j=1,2$, where $d_{\rm TV}$ denotes total variation distance. Then
$a_1\to \kappa_*:=8\E\langle\phi(Y)-\mu_P(X),\phi(Y')-\mu_P(X)\rangle_{\cH}^2$,
where $Y$ and $Y'$ are conditionally i.i.d.\ given $X$. Thus, if $\kappa_*>0$, we can take $\kappa'=\kappa_*/2$ for sufficiently large $n$; see Appendix~\ref{app:proof:scalar-generation-limit}.

We next study power under the same moment condition.  Let $\Phi$ denote the standard normal distribution function.

\begin{theorem}[Power of the paired test]\label{thm:scalar-power}
Fix $0<\alpha<1$. Consider any sequence of population and conditional generator laws with deterministic $M=M_n\geq2$ such that $\sigma_M>0$ and $\beta_{3,M}/\sqrt n\to0$. Then
\begin{equation}\label{eq:scalar-power-approx}
\bP(\psi_{n,M}=1)
=1-\Phi\{z_{1-\alpha}-\vartheta_{n,M}\}+o(1),\quad \text{ where } \; \vartheta_{n,M}:=\frac{\sqrt n\Delta}{\sigma_M}.
\end{equation}
Consequently, rejection probability tends to one if and only if $\vartheta_{n,M}\to\infty$. If $\vartheta_{n,M}\to\vartheta\in\mathbb R$, it tends to $1-\Phi(z_{1-\alpha}-\vartheta)$.
The approximation holds uniformly over families for which $\sup\beta_{3,M}/\sqrt n\to0$.
\end{theorem}

See Appendix~\ref{app:proof:scalar-power} for the proof. Under the assumptions of  Theorem \ref{thm:scalar-power}, when $\Delta>0$, consistency is equivalent to
${n\Delta^2}/\{a_0+a_1/M+a_2/[M(M-1)]\}\to \infty$.
To express this criterion in terms of the risk difference, suppose that, for some fixed $0\leq\gamma\leq1$ and $A>0$,
\begin{equation}\label{eq:lower_bound_rate}
b^2\leq A\Delta^\gamma,\qquad
b^2:=\E\|\mu_1(X)-\mu_2(X)\|_{\cH}^2,\qquad \Delta>0.
\end{equation}
At $\gamma=0$, this condition always holds with $A=4C_K$, so the
generator laws can remain far apart in ECMMD as their risk gap tends to zero. For $\gamma>0$, the laws must approach one another in ECMMD as the gap tends to zero. Larger values of $\gamma$ give a tighter bound on $b^2$ for a given small risk gap.

\begin{remark}\label{rem:scalar-margin}
When generator~1 has the true conditional law ($P=Q_1$), the risk
gap is $\Delta=b^2$. Thus \eqref{eq:lower_bound_rate} holds with
equality for $\gamma=1$ and $A=1$. For these alternatives, no fixed $A$ suffices when $\gamma>1$, since $\Delta^\gamma$ tends to zero faster than $\Delta$ as the risk gap shrinks.

For $\gamma=1$, a sufficient condition for \eqref{eq:lower_bound_rate}
is $d_1\leq\eta^2b^2$ for some fixed $0\leq\eta<1/2$, which gives
$\Delta\geq(1-2\eta)b^2$. Another sufficient condition is
$d_1\leq\lambda d_2$ for some fixed $0\leq\lambda<1$, in which case $\Delta\geq\frac{1-\sqrt{\lambda}}{1+\sqrt{\lambda}}\,b^2$.
The latter condition gives a fixed relative improvement in squared ECMMD even when both $d_1$ and $d_2$ are positive and tend to zero.
See Appendix~\ref{app:proof:scalar-margin}.
\end{remark}

\begin{remark}\label{rem:binary-gamma} We give an example to illustrate \eqref{eq:lower_bound_rate} for
intermediate values of $\gamma$. At every  $x$, let $P(\cdot\mid x)$, $Q_1(\cdot\mid x)$
and $Q_2(\cdot\mid x)$ be Bernoulli laws with success probabilities
$p=(1-h)/2$, $q_1=(1-h^t)/2$ and $q_2=(1+h^t)/2$, respectively,
where $0<h<1$ and $0\leq t\leq1$. Consider the kernel $K(y,y')=yy'$
on $\{0,1\}$. As shown in Appendix~\ref{app:proof:scalar-margin}, generator~1 has
smaller risk and $b^2=\Delta^{2t/(1+t)}$. Since $0<\Delta<1$,
\eqref{eq:lower_bound_rate} holds with $A=1$ for every
$0\leq\gamma\leq 2t/(1+t)$. As $t$ increases from $0$ to $1$,
the largest such exponent increases continuously from $0$ to $1$.
\end{remark}

Under \eqref{eq:lower_bound_rate}, Lemma~\ref{lem:scalar-variance}
bounds the standard error of $\widehat\Delta$ by
$C\{\Delta^{\gamma/2}/\sqrt n+(nM)^{-1/2}\}$. Under the moment
condition of Theorem~\ref{thm:scalar-power}, the paired test is
therefore consistent whenever
\begin{equation}\label{eq:scalar-rate}
{\Delta}/{\rho_{n,M}^{(\gamma)}}\to\infty,\quad \text{ where } \;\;
\rho_{n,M}^{(\gamma)}
:=\max\{n^{-1/(2-\gamma)},(nM)^{-1/2}\}.
\end{equation}
See Appendix~\ref{app:proof:scalar-margin} for the derivation.
The term $(nM)^{-1/2}$ reflects the finite number of generator
draws, while the term $n^{-1/(2-\gamma)}$ reflects uncertainty from the evaluation sample.
The next subsection establishes rate optimality.

\subsection{Minimax optimality under a generation budget}
\label{sec:scalar-minimax}
We now establish the minimax rate in the ECMMD risk difference $\Delta$, allowing procedures to choose their generation \emph{allocation} and \emph{locations}. For an integer $M\geq2$, define the total generation budget by $\cQ:=2nM$.

In general, procedures may allocate this budget freely across both generators and arbitrary covariates. Specifically, before its first query, an admissible procedure observes all $n$ evaluation pairs $D_n=((X_i,Y_i))_{i=1}^n$. Its initial history $H_0$ consists of $D_n$ and the independent randomization $V_0$. At each query $t=1,\ldots,\cQ$, the procedure chooses one of the two candidate generators and a covariate vector, and then receives a fresh response:
\[
A_t=(J_t,Z_t)=\pi_t(H_{t-1})\in\{1,2\}\times\cX,
\qquad
U_t\mid H_{t-1},A_t\sim Q_{J_t}(\cdot\mid Z_t).
\]
Set $H_t=(H_{t-1},A_t,U_t)$ and write $\pi=(\pi_1,\ldots,\pi_{\cQ})$ for the query strategy. After  $\cQ$ queries, a measurable test $\varphi(H_{\cQ})\in[0,1]$ specifies the rejection probability. We denote the class of these strategy--test pairs $(\pi,\varphi)$ by $\mathcal A_{n,\cQ}$.
Thus,  queries may use the entire evaluation sample and previous generated responses, revisit covariates, and allocate the budget unequally. The final test may pool all responses.

In this subsection, we fix $K$ and $P_X$, and denote by $\theta=(P,Q_1,Q_2)$ the population parameter, which consists of the three conditional laws. We  write $\bP_\theta^\pi$  and $\E_\theta^\pi$ for the probability and expectation under population $\theta$ and query strategy $\pi$. The procedure observes $P$ only through the evaluation pairs and accesses $Q_1$ and $Q_2$ only through the draws it requests.
For each population parameter $\theta$,
write $\Delta_\theta,\delta_{\theta}, b_\theta,a_{\ell,\theta},m_{\ell,\theta}$, $\ell\in\{0,1,2\}$, for the quantities defined in \eqref{eq:target}, \eqref{eq:scalar-ideal}, \eqref{eq:lower_bound_rate}, \eqref{eq:second_moments} and \eqref{eq:scalar-component-moments}, respectively. For a fixed $R\geq1$, define
\begin{equation}\label{eq:scalar-class}
\cF_R:=\left\{\theta:\;\;
\sum_{\ell=0}^2a_{\ell,\theta}>0,
\quad m_{\ell,\theta}\leq R a_{\ell,\theta}^{3/2},\quad \ell\in\{0,1,2\}\right\}.
\end{equation}
The class is fixed independently of $n$ and $M$. The positivity condition ensures $\sigma_{M,\theta}^2>0$ for every $M\geq2$. The relative moment bounds (see also \eqref{eq:scalar-relative-moments}) control the standardized contrast uniformly over $M\geq2$ while allowing any variance component to vanish. Appendix~\ref{app:scalar-primitive} gives sufficient conditions and examples.

For $r>0$ and $0\leq\gamma\leq1$, define
\begin{equation}\label{eq:scalar-alternatives}
\begin{aligned}
\cF_{0,R}
=\{\theta\in\cF_R:\Delta_\theta\leq0\},\qquad
\cF_{1,R}^{(\gamma)}(r)
=\{\theta\in\cF_R:\Delta_\theta\geq r,\
b_\theta^2\leq R\Delta_\theta^\gamma\}.
\end{aligned}
\end{equation}
Here $r$ is the minimum improvement in ECMMD risk at which we
assess power. See the discussion following \eqref{eq:lower_bound_rate} for the role of $\gamma$.
Recall $\rho_{n,M}^{(\gamma)}$ in \eqref{eq:scalar-rate}.

\begin{theorem}[Minimax rate under a generation budget]\label{thm:scalar-minimax-correct-main} Suppose that $P_X$ is nonatomic and that there exist $y_0,y_1\in\cY$
such that $\|\phi(y_0)-\phi(y_1)\|_{\cH}>0$. Fix $0<\alpha<1$,
$0\leq\gamma\leq1$ and $R\geq\max\{3/2,4C_K\}$. For any
deterministic sequence $M=M_n\geq2$, set $\cQ=2nM$. Let
$(\pi_{n,\cQ},\varphi_{n,\cQ})\in\mathcal A_{n,\cQ}$ have uniform
asymptotic level at most $\alpha$ over $\cF_{0,R}$, that is,
$\limsup_{n\to\infty}\sup_{\theta\in\cF_{0,R}}
\E_\theta^{\pi_{n,\cQ}}\varphi_{n,\cQ}\leq\alpha$. Then
\[
\limsup_{n\to\infty}\inf_{\theta\in\cF_{1,R}^{(\gamma)}(r_n)}
\E_\theta^{\pi_{n,\cQ}}\varphi_{n,\cQ}\leq\alpha, \text{ whenever } 0<r_n=o(\rho_{n,M}^{(\gamma)}).
\]
Moreover, for local separations $r_n>0$ with $r_n\to0$, if $(\pi_{n,\cQ},\varphi_{n,\cQ})$ is uniformly consistent over $\cF_{1,R}^{(\gamma)}(r_n)$, that is, if
$\inf_{\theta\in\cF_{1,R}^{(\gamma)}(r_n)}
 \E_\theta^{\pi_{n,\cQ}}(\varphi_{n,\cQ})\to 1$,
then we must have $r_n/\rho_{n,M}^{(\gamma)}\to\infty$.

Conversely, the paired test
in \eqref{eq:scalar-test} has uniform asymptotic level at most
$\alpha$ over $\cF_{0,R}$ and is uniformly consistent over
$\cF_{1,R}^{(\gamma)}(r_n)$ whenever
$r_n/\rho_{n,M}^{(\gamma)}\to\infty$.
\end{theorem}

The proof is given in Appendix~\ref{app:scalar-binary-lower}.  Fix $\gamma$ and consider local separation rates $r_n\to0$.  By Theorem \ref{thm:scalar-minimax-correct-main}, among
procedures with uniform asymptotic level at most $\alpha$, uniform consistency is possible if and only if
$r_n/\rho_{n,M}^{(\gamma)}\to\infty$. The paired test attains this rate without knowing $\gamma$. If $r_n=o(\rho_{n,M}^{(\gamma)})$, every such procedure has worst-case power at most $\alpha+o(1)$, even if it chooses the generator and covariate for each draw adaptively.

For a given evaluation sample size $n$ and a fixed $\gamma$,
increasing $M$ reduces the generation term $(nM)^{-1/2}$ in
\eqref{eq:scalar-rate}. For $\gamma>0$, the two terms have the
same order when $M\asymp n^{\gamma/(2-\gamma)}$. Below this scale, $\rho_{n,M}^{(\gamma)}$ is of order $(nM)^{-1/2}$. Once $M$ reaches this scale, the evaluation term $n^{-1/(2-\gamma)}$ determines the rate $\rho_{n,M}^{(\gamma)}$. At $\gamma=0$, the rate is $n^{-1/2}$ for every $M\geq2$.

To compare the classes, take $0\leq\gamma_2<\gamma_1\leq1$.
For $R\geq4C_K$, Appendix~\ref{app:scalar-binary-lower} shows that $\cF_{1,R}^{(\gamma_1)}(r)\subseteq\cF_{1,R}^{(\gamma_2)}(r)$ for every $r>0$. A larger $\gamma$ requires generators with nearly equal risks to be closer in ECMMD. If $M$ stays fixed, all these classes have the same rate of order $n^{-1/2}$. With $M\asymp n$, the rate is of order $n^{-1/(2-\gamma)}$, improving from $n^{-1/2}$ at $\gamma=0$ to $n^{-1}$ at $\gamma=1$.

\begin{remark}\label{remark:lowerbound}
Appendix~\ref{app:scalar-binary-lower} proves both lower bounds
using binary responses. For the generation bound $(nM)^{-1/2}$,
either $P=Q_1$ or $P=Q_2$. In this construction, $Q_1$ can have the higher success probability in some covariate regions and $Q_2$ in others. An observed response and a draw from
$Q_1$ at the same covariate are slightly more likely to agree
when $P=Q_1$ than when $P=Q_2$. The bound limits how well this
difference can be detected, even when the generator and covariate
are chosen adaptively at each draw.

For the evaluation bound $n^{-1/(2-\gamma)}$, take
$Q_j(\cdot\mid x)=\operatorname{Bernoulli}(q_j)$ for $j=1,2$ and
$P(\cdot\mid x)=\operatorname{Bernoulli}(p)$ at every covariate $x$.
Under the null, $p=(q_1+q_2)/2$, so the two generators have equal
risk. Under the alternative, $p$ is closer to $q_1$ than to $q_2$,
so $Q_1$ has lower risk. Since $q_1$ and $q_2$ are the same under
both hypotheses, increasing $M$ provides no additional information
about $p$. The bound therefore holds for every $M$, even if both
generator probabilities are known exactly.
\end{remark}

\subsection{Marginal-score projection (MSP)}\label{sec:m1-main}
As a benchmark for the paired test, we use the individual generator scores of \citet{huang2022} to construct jointly calibrated intervals for the two expected scores. We project these intervals to an interval for their difference and refer to this procedure as marginal-score projection (MSP).

Specifically, write
$\overline S_j=n^{-1}\sum_{i=1}^{n} S_{ij}$ and $\widehat v_j=n^{-1} \sum_{i=1}^{n}(S_{ij}-\overline S_j)^2$ for $j=1,2$.
For $0<\alpha<1/2$, let $c_{2\alpha}^{\rm MSP}$ be the
conditional $(1-2\alpha)$ quantile of
$\max_{j\in[2]}|G_j^\#|$, where
$G_j^\#:={\sum_{i=1}^{n} \mathcal{E}_i(S_{ij}-\overline S_j)}/{\sqrt{n\widehat v_j}}$ and $\mathcal{E}_1,\ldots,\mathcal{E}_n\stackrel{\rm iid}{\sim}N(0,1)$; note that we set $0/0 = 0$. The multipliers $\{\mathcal{E}_i\}$ are independent of the scores and shared between candidates. For the one-sided test in \eqref{eq:scalar-hypothesis}, form the score intervals
$J_j=\left[\overline S_j\ \pm\
c_{2\alpha}^{\rm MSP}\sqrt{\widehat v_j/n}\right]$, for $j=1,2$. The lower endpoint of $J_1-J_2$ is positive exactly when
\begin{equation}\label{eq:m1-rejection}
\sqrt n\,\widehat\Delta >
c_{2\alpha}^{\rm MSP}
\bigl(\sqrt{\widehat v_1}+\sqrt{\widehat v_2}\bigr).
\end{equation}
MSP rejects on this event. Under $H_0$, if $\sigma_M>0$
and $\beta_{3,M}/\sqrt n\to0$, its rejection probability
is at most $\alpha+o(1)$
(see Appendix~\ref{app:proof:scalar-m1}).

\begin{lemma}[Suboptimality of MSP]\label{lem:scalar-m1}
Fix $0<\alpha<1/2$, a covariate law $P_X$, and $R\geq3$.
Suppose $\|\phi(y_0)-\phi(y_1)\|_{\cH}>0$ for some $y_0,y_1\in\cY$. For any sequence $M_n\geq2$ and any positive sequence $r_n=o(n^{-1/2})$, there exist alternatives $\theta_n\in\cF_{1,R}^{(1)}(r_n)$ with
$\Delta_{\theta_n}=r_n$ such that, under $\theta_n$, the MSP test in \eqref{eq:m1-rejection} with critical value $c_{2\alpha}^{\rm MSP}$ rejects with probability at most $\alpha+o(1)$. If $M_n\to\infty$, this rejection probability tends to zero.
\end{lemma}

See Appendix~\ref{app:proof:scalar-m1} for the proof and the details of the comparison below. Lemma~\ref{lem:scalar-m1} shows that MSP does not attain the minimax rate on the class with
$\gamma=1$ when $M_n\to\infty$. In particular, when $M_n\asymp n$, the paired boundary is $n^{-1}$, while MSP's boundary is $n^{-1/2}$ on the examples used in the proof. For ECMMD risk differences $n^{-1}\ll\Delta_\theta\ll n^{-1/2}$ in these examples, paired power tends to one and MSP power tends to zero. Specifically,  as $\Delta_{\theta_n}\to0$ and $M_n\to\infty$, both marginal score variances and their covariance converge to the same positive constant, while the variance of their difference satisfies
$\sigma_{M_n,\theta_n}^2
\asymp \Delta_{\theta_n}+M_n^{-1}$.
Thus the paired standard error is of order $(\Delta_{\theta_n}+M_n^{-1})^{1/2}n^{-1/2}$, while MSP's projected half-width remains of order $n^{-1/2}$.  This distinction allows pairing to detect smaller ECMMD risk differences as $M_n$ increases.

\section{Simultaneous inference for multiple generators}
\label{sec:method}
Under the sampling scheme of Section~\ref{sec:scalar}, we compare $L=L_n\geq2$ conditional generators using the same evaluation sample and $M=M_n\geq2$ generated responses per generator at each $X_i$. The generators are constructed independently of the evaluation sample.
Given $X_i$, the generated responses are mutually independent across generators and draws, and their collection is independent of $Y_i$.

Let $S_{i\ell}$ be the score in \eqref{eq:score}, and write $d_\ell=\E\|\mu_P(X)-\mu_\ell(X)\|_{\cH}^2$ and $\Delta_{\ell k}=d_k-d_\ell$. For $1\leq\ell,k\leq L$ with $\ell\ne k$, define
\begin{equation}
Z_i^{(\ell k)}=S_{i\ell}-S_{ik},\qquad
\widehat\Delta_{\ell k}=\frac1n\sum_i Z_i^{(\ell k)},\qquad
\widehat v_{\ell k}=\frac1n\sum_i(Z_i^{(\ell k)}-\widehat\Delta_{\ell k})^2.
\end{equation}
As before, $\widehat\Delta_{\ell k}$ is unbiased for $\Delta_{\ell k}$, and a positive population difference $\Delta_{\ell k}$ means that generator $\ell$ has lower ECMMD risk than generator $k$.  Using these estimated differences, we test whether one generator has smaller ECMMD than another, with simultaneous error control over all pairwise comparisons (Section~\ref{sec:ordinary}). In the redshift application (Section~\ref{sec:sdss}), for example, one such comparison asks whether additional sampling steps improve conditional fit for the same fitted network. To describe how well each generator ranks among all candidates, we give simultaneous rank sets that allow for ties (Section~\ref{sec:ranks}). When the aim is to select a generator, we assess which candidates remain plausible choices by constructing a confidence set for all generators attaining the smallest ECMMD
(Section~\ref{sec:selection}).
Since the comparisons share evaluation observations and generator scores, we calibrate them jointly.

\begin{remark}
Appendix~\ref{sec:intervals} gives simultaneous confidence intervals
for all pairwise ECMMD risk differences. Computational details are given
in Appendix~\ref{app:sec:implementation}.
\end{remark}

Fix $0<\alpha<1$ and an integer $B\geq2$. Independently of the data, draw $\mathcal E_i^{(b)}\sim N(0,1)$, independently over $i\in[n]$ and $b\in[B]$. For $\widehat v_{\ell k}>0$, define
\begin{equation}\label{eq:bootstrap}
T_{\ell k}:=\frac{\sqrt n\widehat\Delta_{\ell k}}{\sqrt{\widehat v_{\ell k}}},
\qquad
T_{\ell k}^{\#,b}
:=\frac{\sum_i\mathcal E_i^{(b)}(Z_i^{(\ell k)}-\widehat\Delta_{\ell k})}
{\sqrt{n\widehat v_{\ell k}}}.
\end{equation}
The same multipliers are used for every comparison and every stepdown stage.  This preserves the empirical dependence among the paired contrasts.    For $0<u<1$, we use the empirical-CDF quantile $\operatorname{Quantile}_u\{w_b:b\in[B]\}=w_{(\lceil Bu\rceil)}$,
where $w_{(1)}\leq\cdots\leq w_{(B)}$ are the ordered bootstrap draws.

\subsection{Simultaneous pairwise orderings}
\label{sec:ordinary}

For each ordered pair, consider the null
\begin{equation}\label{eq:hypotheses}
H_{\ell k}:\Delta_{\ell k}\leq0,
\qquad
(\ell,k)\in\cI
:=\{(\ell,k):1\leq\ell,k\leq L,\ \ell\ne k\}.
\end{equation}
A reported comparison $\ell\to k$ supports $d_\ell<d_k$.
Let $\mathcal R_1$ be the final reported set and
$V_1:=\sum_{(\ell,k)\in\mathcal R_1}
\ind\{\Delta_{\ell k}\leq0\}$
be the number of false reported orderings. Our goal is to control the probability of reporting any false ordering.

We use the Romano--Wolf stepdown procedure \citep{romano2005}. Write $h=(\ell,k)\in\cI$ and use $T_h,\Delta_h,\widehat v_h$ accordingly. For a nonempty $A\subseteq\cI$ with $\widehat v_h>0$ for every $h\in A$, define
\begin{equation}\label{eq:direction-cutoff}
c_B(A):=\operatorname{Quantile}_{1-\alpha}
\left\{\max_{h\in A}T_h^{\#,b}:b\in[B]\right\};\qquad c_B(\varnothing)=-\infty.
\end{equation}
The cutoff $c_B(A)$ is the sample $(1-\alpha)$ quantile of the $B$ bootstrap maxima over $A$.

\begin{algorithm}\label{alg:ordinary}
\normalfont
Consider the statistics in \eqref{eq:bootstrap} and cutoffs in \eqref{eq:direction-cutoff}.
\begin{enumerate}[topsep=2pt,itemsep=2pt,parsep=0pt,partopsep=0pt]
\item Initialize the active family $A=\{h\in\cI:\widehat v_h>0\}$ and the rejected set $R=\varnothing$. If $A$ is empty, return $\mathcal R_1=\varnothing$.

\item Let $D=\{h\in A:T_h>\max\{0,c_B(A)\}\}$ be the hypotheses rejected at this stage. If $D$ is empty, go to Step 3. Otherwise,
set $R\leftarrow R\cup D$ and $A\leftarrow A\setminus D$. If $A$ is nonempty, return to Step 2; otherwise, go to Step 3.

\item Return $\mathcal R_1=R$.
\end{enumerate}
\end{algorithm}

At the first step, we include both directions of each pair with
positive empirical variance. Since the two bootstrap statistics
differ only in sign, the maximum over both directions gives the
same cutoff as the maximum of the absolute bootstrap statistics
used for the simultaneous intervals in Appendix~\ref{sec:intervals}.
Thus, the first step reports $\ell\to k$ if and only if the interval for $\Delta_{\ell k}$ has a positive lower endpoint. Since the bootstrap statistics remain fixed, $c_B(A')\leq c_B(A)$ whenever $A'\subseteq A$, so later stages can report additional pairwise
orderings. In Theorem~\ref{thm:simultaneous-summary}, we establish the error guarantee for the final reported set, allowing $L$ to diverge.

\begin{remark}
For a fixed integer $q>1$, one may instead control the
probability of reporting at least $q$ false orderings.
This weaker error criterion can allow more comparisons
to be reported; generalized stepdown procedures are
developed by \citet{romano2007}.
\end{remark}

\subsection{Simultaneous rank sets}
\label{sec:ranks}

Next, we rank generators by increasing ECMMD, so rank one is
best. We allow for ties, and thus generator $\ell$ can occupy
any position in $\{r_\ell^-,\ldots,r_\ell^+\}$, where
\begin{equation}\label{eq:ties}
r_\ell^-:=1+\#\{k:d_k<d_\ell\},\quad \text{ and } \quad
r_\ell^+:=L-\#\{k:d_k>d_\ell\}.
\end{equation}
This range reduces to a single rank when no other
generator has the same ECMMD. Our goal is to construct
rank sets that simultaneously cover these population
rank ranges.

Using the final reported set $\mathcal R_1$ from
Algorithm~\ref{alg:ordinary}, let
$\widehat P_\ell=\{k:(k,\ell)\in\mathcal R_1\}$ and
$\widehat S_\ell=\{k:(\ell,k)\in\mathcal R_1\}$
be the generators reported as better and worse than
$\ell$, respectively. Define the rank set
\begin{equation}\label{eq:ranks}
\widehat C_\ell
:=\{1+|\widehat P_\ell|,\ldots,L-|\widehat S_\ell|\}.
\end{equation}
If no comparison is reported, all rank
sets are $\{1,\ldots,L\}$. This construction follows \citet{mogstad2024}, who obtain simultaneous rank sets from pairwise comparisons.

When Algorithm \ref{alg:ordinary} reports no false ordering, i.e., when $V_1=0$, at
least $|\widehat P_\ell|$ generators are better than
$\ell$ and at least $|\widehat S_\ell|$ are worse.
Hence $\widehat C_\ell$ contains
$\{r_\ell^-,\ldots,r_\ell^+\}$ for every generator. Thus,
Theorem~\ref{thm:simultaneous-summary}  establishes
simultaneous rank coverage without requiring distinct
ECMMD values.

\subsection{Plausible minimizers}
\label{sec:selection}

Let $\cB^\star$ be the set of population minimizers, that is,
$\cB^\star
:=\left\{\ell\in[L]:
d_\ell=\min_{1\leq k\leq L}d_k\right\}$.
Our goal is to construct a set containing \emph{all}
population minimizers with high probability while
excluding generators with larger ECMMD.
For each generator $\ell$, consider the null
\begin{equation}\label{eq:optimality-null}
H_\ell^{\rm opt}:\ell\in\cB^\star
\quad\Longleftrightarrow\quad
\Delta_{k\ell}\leq0\text{ for every }k\ne\ell.
\end{equation}
The alternative is that at least one competitor has
smaller ECMMD than $\ell$. We exclude generator $\ell$
when $H_\ell^{\rm opt}$ is rejected and report the
remaining generators. Thus, simultaneous coverage of
$\cB^\star$ requires controlling the probability of
rejecting any true null in this family.

For each generator $\ell$, define
\begin{equation}\label{eq:optimality-blocks}
\widehat{\cJ}_\ell
:=\{(k,\ell):k\ne\ell,\ \widehat v_{k\ell}>0\},
\qquad
T_\ell^{\rm opt}:=\max_{h\in\widehat{\cJ}_\ell}T_h,
\end{equation}
where we set $T_\ell^{\rm opt}=-\infty$ if
$\widehat{\cJ}_\ell=\varnothing$.
The comparison set $\widehat{\cJ}_\ell$ contains
the pairs $(k,\ell)$ with positive empirical variance.
Since $\Delta_{k\ell}=d_\ell-d_k$, a large value of
$T_\ell^{\rm opt}$ provides evidence against
$H_\ell^{\rm opt}$.  This maximum over competitors follows the mean-loss comparison used in the sample-split procedure of \citet{lei2020}, which provides an inclusion guarantee for each fixed population minimizer. To cover all population minimizers simultaneously, including when ECMMD values are tied, we calibrate the tests jointly
and apply the Romano--Wolf stepdown procedure
\citep{romano2005}.

For a set $\cA\subseteq[L]$ of generators, define
\begin{equation}\label{eq:optimality-cutoff}
\widehat{\cJ}(\cA):=\bigcup_{\ell\in\cA}\widehat{\cJ}_\ell,
\qquad
c_B^{\rm opt}(\cA):=c_B\{\widehat{\cJ}(\cA)\},
\end{equation}
where $c_B(\cdot)$ is given in
\eqref{eq:direction-cutoff}.
The cutoff uses the bootstrap maximum over all
comparisons in $\widehat{\cJ}(\cA)$ and is applied
to each $T_\ell^{\rm opt}$ with $\ell\in\cA$.

\begin{algorithm}\label{alg:optimality}
\normalfont
Consider the statistics in \eqref{eq:optimality-blocks} and cutoffs in \eqref{eq:optimality-cutoff}.
Initialize $\cA=[L]$.
\begin{enumerate}[topsep=2pt,itemsep=2pt,parsep=0pt,partopsep=0pt]
\item If $\widehat{\cJ}(\cA)$ is empty, go to Step 2. Otherwise, let
$\cD=\{\ell\in\cA:\widehat{\cJ}_\ell\ne\varnothing,\ T_\ell^{\rm opt}>c_B^{\rm opt}(\cA)\}$
be the generators excluded at this stage.  If $\cD$ is empty, go to Step 2; otherwise, set $\cA\leftarrow\cA\setminus\cD$ and return to Step 1.

\item Return $\widehat{\cB}_{\rm opt}=\cA$.
\end{enumerate}
\end{algorithm}

Note that a generator with $\widehat{\cJ}_\ell=\varnothing$
is always included in $\widehat{\cB}_{\rm opt}$.
In Theorem~\ref{thm:simultaneous-summary}, we show
that $\widehat{\cB}_{\rm opt}$ contains all population
minimizers with high probability, allowing $L$ to diverge.

\begin{remark}\label{rem:minimizers-ranks}
With the same multiplier draws and level $\alpha$, the confidence set
$\widehat{\cB}_{\rm opt}$ is always contained in the set of generators
whose rank sets in \eqref{eq:ranks} include one. Algorithm~\ref{alg:optimality} can give
a smaller set because, once it excludes a generator, it drops all
comparisons used to test that generator's optimality from subsequent
cutoffs. This can lower the cutoff for the remaining generators.
See Appendix~\ref{app:proof:simultaneous} for the proof.
\end{remark}

\begin{remark}
The procedures of \citet{hansen2011} and \citet{kimramdas2025}
start from losses for the candidate models. In our setting, the loss
for generator $\ell$ is $-S_{i\ell}$, computed from the observed
response $Y_i$ and $M$ draws from that generator at $X_i$. Since
$\E(-S_{i\ell})=d_\ell-C_0$, minimizing expected loss is equivalent to minimizing ECMMD.

Algorithm~\ref{alg:optimality} uses the full evaluation sample for each comparison and keeps each candidate's competitor set fixed across stepdown stages. Appendix~\ref{app:sec:literature} compares
this construction with the procedures of \citet{hansen2011} and \citet{kimramdas2025}.
\end{remark}

\subsection{Guarantees for simultaneous inference}
\label{sec:theory}
We establish error control for the pairwise orderings, simultaneous coverage of the population rank ranges and simultaneous coverage of all population minimizers, allowing $L=L_n \geq 2$ and $M=M_n \geq 2$ to increase with $n$. We also give sufficient conditions for detecting pairwise ECMMD risk differences and excluding generators with larger ECMMD.

Recall the ordered hypothesis family $\cI$ in \eqref{eq:hypotheses} and write $\sigma_h^2=\Var(Z_i^{(h)})$. For simplicity, we assume $\sigma_h^2>0$ for every $h\in\cI$. We write
\begin{equation}\label{eq:standardized}
p_n:=L_n(L_n-1),\quad \text{ and} \quad
\xi_{ih}:=\frac{Z_i^{(h)}-\Delta_h}{\sigma_h},
\end{equation}
where $p_n$ is the number of ordered comparisons and each $\xi_{ih}$ has mean zero and variance one. For $r \geq 1$, let
$\|W\|_{\psi_r}=\inf\{t>0:\E\exp((|W|/t)^r)\leq2\}$
denote the $\psi_r$-Orlicz norm.

\begin{assumption}\label{ass:tails}
At least \emph{one} of the following conditions holds uniformly
over $h\in\cI$:
\begin{enumerate}
\item[(a)] $|\xi_{ih}|\leq\Lambda_n$ almost surely for a deterministic $\Lambda_n\geq1$, and $\Lambda_n^2\log^5(p_n n)/n\to0$.
\item[(b)] $\|\xi_{1h}\|_{\psi_1}\leq C_\xi$ for a fixed $C_\xi<\infty$, and $\log^5(p_n n)/n\to0$.
\end{enumerate}
\end{assumption}

These conditions control the standardized contrasts and do not impose a fixed lower bound on their  variances $\{\sigma_h^2\}$, which may shrink as the generators approach one another or $M$ increases. Since the kernel $K$ is bounded, we have $|Z_i^{(h)}-\Delta_h|\leq12C_K$, and thus a sufficient condition for part (a) is
${\log^5(p_n n)}/\{n\min_{h\in\cI}\sigma_h^2\}\to 0$.
Part (b) also allows shrinking variances when the standardized tails remain controlled. In Appendix~\ref{app:sec:tails}, we provide sufficient conditions in terms of the evaluation and generation components, including conditions that allow arbitrary growth of $M$.

To state the error bounds, define
\begin{align}
\omega_n:=
\begin{cases}
(\Lambda_n^2\log^5(p_n n)/n)^{1/4},&\text{under  (a)}\\
(\log^5(p_n n)/n)^{1/4},&\text{under (b)}
\end{cases},\;  \text{ and } \;
\varepsilon_{n,B}:=\omega_n+{(B+1)^{-1}}+(p_n n)^{-4}.
\label{eq:approximation-rate}
\end{align}

\begin{theorem}[Simultaneous error guarantees]\label{thm:simultaneous-summary}
Suppose Assumption~\ref{ass:tails} holds. There is a constant $C>0$, depending only on $C_\xi$ under condition (b), such that for $B\geq2$ and $0<\alpha<1$, the procedures in Section~\ref{sec:method} satisfy
\begin{align*}
&\bP\!\left(V_1=0,\;
  \{r_\ell^-,\ldots,r_\ell^+\}\subseteq\widehat C_\ell
  \text{ for all }\ell\in[L]\right)
  \geq 1-\alpha-C\varepsilon_{n,B},\\
&\bP\!\left(\cB^\star\subseteq\widehat{\cB}_{\rm opt}\right)
  \geq 1-\alpha-C\varepsilon_{n,B}.
\end{align*}
\end{theorem}

The proof is given in Appendix~\ref{app:proof:simultaneous}. With probability at least $1-\alpha-C\varepsilon_{n,B}$, all orderings
reported by Algorithm~\ref{alg:ordinary} are correct and every rank set contains its full population rank range. The same lower bound applies to the probability that Algorithm~\ref{alg:optimality} retains all
population minimizers.
For fixed $B$, the error bounds include a term $(B+1)^{-1}$ due to the finite number of multiplier draws. Under Assumption~\ref{ass:tails}, $\varepsilon_{n,B_n}\to0$ for any $B_n\to\infty$, giving asymptotic error control at level $\alpha$.

\begin{remark}
    Our argument uses the Gaussian approximation and comparison results of \citet{cckk2022} for the standardized contrasts, together with the stepdown principle of \citet{romano2005}.
\end{remark}

\subsection{Power analysis}
The power of a simultaneous comparison depends on its ECMMD risk difference relative to its standard error and the number of comparisons. The following result gives sufficient conditions for reporting true pairwise orderings and excluding generators with larger ECMMD.

\begin{theorem}[Power of simultaneous comparisons]\label{prop:simultaneous-power}
Suppose Assumption~\ref{ass:tails} holds, and fix $0<\alpha<1$. Let $\mathcal S_n \subseteq \{h \in \cI: \Delta_h > 0\}$ be a non-empty deterministic set of ordered pairs for which the alternative in \eqref{eq:hypotheses} holds. Let $\mathcal A_n \subseteq [L]\setminus \cB^{*}$ be a non-empty deterministic set of non-minimizers, and $k\in\cB^\star$ be a deterministic index.
Consider the following conditions:
\begin{equation}\label{eq:main-direction-exclusion-power}
\text{(i).}\;\;\frac{\min_{h\in\mathcal S_n}\Delta_h/\sigma_h}
{\sqrt{\log(p_n)/n}}\longrightarrow\infty,\qquad\qquad
\text{(ii).}\;\; \frac{\min_{\ell\in\mathcal A_n} \Delta_{k\ell}/\sigma_{k\ell}}
{\sqrt{\log(p_n)/n}}\longrightarrow\infty.
\end{equation}
Under condition (i),  $\bP\{\mathcal S_n\subseteq\mathcal R_1\}\to1$ for Algorithm~\ref{alg:ordinary}.
Under condition (ii), $\bP\{\widehat{\cB}_{\rm opt}\cap\mathcal A_n=\varnothing\}\to1$ for Algorithm~\ref{alg:optimality}. Both conclusions hold uniformly over sequences $B=B_n\geq2$.
\end{theorem}

See Appendix~\ref{app:proof:power} for the proof. For both reporting orderings and excluding inferior generators, it
suffices that the smallest standardized risk difference under
consideration exceed $\sqrt{\log(p_n)/n}$ by a factor tending to
infinity. For fixed $L$, the two-generator condition in
Theorem~\ref{thm:scalar-power} suffices for simultaneous comparisons when it holds for each relevant pair. In part (ii), each generator
$\ell\in\mathcal A_n$ may be compared with a different population
minimizer $k_\ell$.

\begin{remark}\label{remark:sim_inf_rate}
When the ECMMD values are distinct, each population rank range consists of a single rank. If part (i) of \eqref{eq:main-direction-exclusion-power} holds with
$\mathcal S_n=\{h\in\cI:\Delta_h>0\}$, then all rank sets in \eqref{eq:ranks} reduce to these population ranks with probability tending to one.
If $k$ is the unique population minimizer and part (ii) of
\eqref{eq:main-direction-exclusion-power} holds with
$\mathcal A_n=[L]\setminus\{k\}$, then Algorithm~\ref{alg:optimality}
returns $\{k\}$ with probability tending to one, even if some of the
other generators tie (Appendix~\ref{app:proof:power}).
\end{remark}

To express part (i) of \eqref{eq:main-direction-exclusion-power}
in terms of ECMMD risk differences, suppose that, for some fixed
$0\leq\gamma\leq1$ and $A>0$,
$b_{\ell j}^2\leq A\Delta_{\ell j}^\gamma$ for every
$(\ell,j)\in\mathcal S_n$, where
$b_{\ell j}^2=\E\|\mu_\ell(X)-\mu_j(X)\|_{\cH}^2$.
Under the assumptions of Theorem~\ref{prop:simultaneous-power},
a sufficient condition for reporting all orderings in $\mathcal S_n$
with probability tending to one is
\begin{equation}\label{eq:main-simultaneous-rate}
\frac{\min_{h\in\mathcal S_n}\Delta_h}
{\rho_{n,M,L}^{(\gamma)}}
\longrightarrow\infty,\quad \text{ where }\;
\rho_{n,M,L}^{(\gamma)}:= \max\left\{\left(\frac{\log L}{n}\right)^{1/(2-\gamma)},\;\;\sqrt{\frac{\log L}{(nM)}}\right\}.
\end{equation}
For part (ii), suppose the same risk-gap condition holds for
$(k,\ell)$, $\ell\in\mathcal A_n$, where $k$ is the minimizer
in the theorem. Then
$\min_{\ell\in\mathcal A_n}\Delta_{k\ell}/\rho_{n,M,L}^{(\gamma)} \to \infty$  suffices
to exclude all generators in $\mathcal A_n$ with probability
tending to one. See Appendix~\ref{app:simultaneous-separation}.
For fixed $L$, this rate has the same order as the two-generator
rate in \eqref{eq:scalar-rate}. The two terms in $\rho_{n,M,L}^{(\gamma)} $ have the same order when
$M\asymp(n/\log L)^{\gamma/(2-\gamma)}$. Beyond this scale,
additional draws do not improve the sufficient separation rate.

\section{Numerical studies}
  \label{sec:simulations}

We first study how the evaluation sample size $n$ and the number of draws $M$ per generator at each covariate affect power to detect a difference in fit between two generators (Section~\ref{sec:num-two-generator-budgets}). We then assess simultaneous orderings and rank sets (Section~\ref{sec:num-directions}) and retention of all risk minimizers (Section~\ref{sec:num-minimizers}). We follow the sampling scheme of Section~\ref{sec:scalar}. Unless stated otherwise, we use Laplace response kernels and set
$\alpha=0.05$.  We fix the bandwidths before evaluation
(Appendices~\ref{app:two-generator-design} and~\ref{app:designs}).

Next, we discuss  data-generating processes (DGPs). For the Gaussian two-generator experiment and for DGP1 and DGP2, the evaluation pair $(X,Y)$ has the following law:
\begin{equation}\label{eq:num-gaussian-data}
X\sim N(0,I_{100}),\qquad m(X)=X_1+X_2,\qquad
Y\mid X\sim N\{m(X),0.5^2\},
\end{equation}
where $N(\mu,\Sigma)$ denotes a normal law with mean $\mu$ and
covariance $\Sigma$, and $I_d$ is the $d\times d$ identity matrix. In DGP3 the response has dimension $p=30$. We take
\begin{equation}
    \label{eq:DGP3_XY}
    X\sim N(0,I_{10}),\qquad Y=\mu_p(X)+a(X)S u_3+s(X) \left(R_p(0.5)\right)^{1/2}\varepsilon,
\end{equation}
where $S$ takes values $\pm 1$ with equal probability,
$\varepsilon$ has a centered multivariate $t_5$ law with covariance
$I_p$, and $X,S,\varepsilon$ are mutually independent.  We specify $\mu_p,a,s,R_p$ and $u_3$ in Appendix~\ref{app:dgp3-settings}.
In DGP4, we use the same $m(\cdot)$ as in \eqref{eq:num-gaussian-data}, and take
\begin{equation}
    \label{def:DGP4_XY}
X\sim N(0,I_{100}),\qquad Y=m(X)+\{0.5+(X_3^2+X_4^2)/4\}\varepsilon,\qquad
\varepsilon\sim t_3/\sqrt{3},
\end{equation}
where $\varepsilon$ is independent of $X$.

We write $d_\ell$ for the ECMMD risk of generator $G_\ell$ in
\eqref{eq:target}. As described in Appendix~\ref{app:designs}, DGP1--DGP3 use specified conditional laws, while DGP4 uses fitted generators. We summarize in
Table~\ref{tab:comparison-methods} the competing procedures.

\subsection{Two-generator power and generation budgets}
  \label{sec:num-two-generator-budgets}
We compare $Q_1=P$ with $Q_{2,a_n}(\cdot\mid X)=N\{(1+a_n)m(X),0.5^2\}$ under the Gaussian evaluation law in \eqref{eq:num-gaussian-data}. At each $n$, for each risk
difference $\Delta_n=d_2-d_1\in\{n^{-2/3},n^{-1}\}$,
we use \eqref{eq:num-l2-distance} to choose $a_n$  and hold it
fixed as we vary $M=\lceil n^\kappa\rceil$. We consider the Paired and MSP for testing $H_0:d_1\geq d_2$ against $H_1:d_1<d_2$ using \eqref{eq:scalar-test} and \eqref{eq:m1-rejection}, respectively.
Under $Q_1=Q_2=P$, Paired
rejects in 4.69--5.26\% of repetitions at nominal level 0.05
(Table~\ref{tab:num-l2-size}).

In this setup, we have $Q_1=P$, so $b^2=\Delta_n$ and the risk-gap condition
in \eqref{eq:lower_bound_rate} holds with $\gamma=1$ and $A=1$.
In addition, Paired is consistent at $\Delta_n=n^{-2/3}$
exactly when $\kappa>1/3$. At $\Delta_n=n^{-1}$, the one-sided power tends to $\alpha$ for
$0<\kappa<1$ and has a limit strictly between $\alpha$ and one for each $\kappa\ge1$ (see Theorem~\ref{thm:scalar-power} and Appendix~\ref{app:two-generator-design}).

From Table~\ref{tab:num-main-gaussian}, at $\Delta_n=n^{-2/3}$, Paired's power rises from 89\% to 99\%
at $\kappa=1/2$ as $n$ increases from $500$ to $8000$. At $\kappa=1/3$, power has a
limit strictly between $\alpha$ and one. At $\kappa=1/4$, it stays
near 50\% over this range and approaches $\alpha$ slowly.
At $M=n$ and $\Delta_n=n^{-2/3}$, Paired has at least 99\% power; in contrast,
MSP rejects in 27 of 10,000 repetitions at $n=500$ and in none at
the four larger sample sizes. At $\Delta_n=n^{-1}$, Paired's power
stays near 34\% at $M=n$.

For the Gaussian alternative with $\Delta_n=n^{-2/3}$, we also examine the choice of $M$ from an independent pilot sample (Appendix~\ref{app:gaussian-pilot-M}). In a Bernoulli experiment at $\Delta_n=2n^{-2/3}$, Paired's power falls with $n$ at $M=10$
and rises at $M=n$ (Table~\ref{tab:app-bernoulli-local-power}).

  \begin{table}[!tb]
  \centering\footnotesize
  \caption{Power (\%) of the one-sided Paired test in the two-generator Gaussian experiment at $M=\lceil n^\kappa\rceil$ based on 10,000 repetitions.
 Monte Carlo standard errors are at most 0.5$\%$.}
  \label{tab:num-main-gaussian}
  \setlength{\tabcolsep}{3.5pt}
  \begin{tabular*}{\linewidth}{@{\extracolsep{\fill}}r*{10}{r}@{}}
  \toprule
  & \multicolumn{5}{c}{$\Delta_n=n^{-2/3}$} & \multicolumn{5}{c}{$\Delta_n=n^{-1}$}\\
  \cmidrule(lr){2-6}\cmidrule(lr){7-11}
  $\kappa$ & $n=500$ & $1000$ & $2000$ & $4000$ & $8000$ & $n=500$ & $1000$ & $2000$ & $4000$ & $8000$\\
  \midrule
  $1/4$ & 51.13 & 50.72 & 49.69 & 49.15 & 49.53 & 7.51 & 6.64 & 6.67 & 6.28 & 5.88\\
  $1/3$ & 65.28 & 66.98 & 70.45 & 72.61 & 73.95 & 8.41 & 7.61 & 7.48 & 7.12 & 6.15\\
  $1/2$ & 89.37 & 92.92 & 95.99 & 98.25 & 99.19 & 12.04 & 11.39 & 9.56 & 9.01 & 7.94\\
  $3/4$ & 97.97 & 99.40 & 99.85 & 99.98 & 100.00 & 22.10 & 19.77 & 18.82 & 18.47 & 17.23\\
  $1$ & 99.01 & 99.76 & 99.94 & 99.99 & 100.00 & 33.82 & 34.11 & 33.60 & 33.51 & 34.01\\
  \bottomrule
  \end{tabular*}
  \end{table}

\subsection{Pairwise comparisons and simultaneous rank sets}
\label{sec:num-directions}

We compare five procedures for pairwise orderings and simultaneous rank sets (Sections~\ref{sec:ordinary} and~\ref{sec:ranks}) using the same observed and generated responses. Paired stepdown follows Algorithm~\ref{alg:ordinary}, and Paired single-step uses its initial cutoff. Paired Holm and Paired Bonferroni adjust one-sided normal tests of the same score differences. MSP projects jointly calibrated marginal-score intervals to intervals for their differences. See
Appendix~\ref{app:sec:m1-algebra} for more details. Given each procedure's reported orderings, we obtain rank sets through \eqref{eq:ranks}. For calibration, we consider two designs in which all 18 risks are equal, so any reported ordering is false. At $M=50$, over
$n=500,1000,2000$, the frequency of at least one Paired stepdown
ordering ranges from 5.20\% to 5.32\% when all generators have
the true conditional law (DGP1) and from 5.08\% to 5.56\% when
their conditional laws are distinct (Table~\ref{tab:app-results-dgp1}(a)).

\begin{table}[!tb]
\centering\footnotesize
\caption{Pairwise orderings and simultaneous rank sets in DGP2,
and recovery of reference-certified orderings in DGP4, at $n=2000$ and $M=200$. Parentheses give Monte Carlo SEs in ranks per set (DGP2) and percentage points (DGP4).}
\label{tab:num-main-directions}
\setlength{\tabcolsep}{4pt}
\begin{fitwidth}\begin{tabular}{@{}lrrrrrr@{}}
\toprule
& \multicolumn{3}{c}{DGP2 comparisons}
& \multicolumn{2}{c}{DGP2 rank sets} & DGP4\\
\cmidrule(lr){2-4}\cmidrule(lr){5-6}\cmidrule(l){7-7}
Method & \shortstack{Any false\\ordering (\%)}
& \shortstack{Strict-pair\\recovery (\%)}
& \shortstack{Close-pair\\recovery (\%)}
& \shortstack{Joint\\coverage (\%)} & \shortstack{Mean\\cardinality}
& \shortstack{Certified-pair\\recovery (\%)}\\
\midrule
Paired stepdown    & 1.16 & 99.09 & 96.98 & 98.84 & 1.48 (0.0011) & 87.90 (0.015)\\
Paired single-step & 0.58 & 98.75 & 95.65 & 99.42 & 1.51 (0.0013) & 87.30 (0.015)\\
Paired Holm        & 0.26 & 98.15 & 92.51 & 99.74 & 1.56 (0.0014) & 86.79 (0.015)\\
Paired Bonferroni  & 0.12 & 97.69 & 89.85 & 99.88 & 1.60 (0.0013) & 86.13 (0.014)\\
MSP                & 0.03 & 84.92 &  0.00 & 99.97 & 2.70 (0.0016) & 74.45 (0.017)\\
\bottomrule
\end{tabular}\end{fitwidth}
\end{table}

In DGP2, the ten generators have conditional laws
$N\{(1+v_\ell n^{-1/4})m(X),0.5^2\}$, with $m(\cdot)$ as in
\eqref{eq:num-gaussian-data} and $\{v_{\ell}\}$ given in
Appendix~\ref{app:dgp2-design}. The risk $d_{\ell}$ increases with $|v_\ell|$, and there are 43 strict
orderings and two ties ($d_3=d_4$ and $d_9=d_{10}$).
We test both directions for all 45 pairs.
In each of 10,000 repetitions, we record the fraction of the 43
strict orderings recovered and whether the procedure reports the
close pair $d_6<d_7$ ($v_6=2$, $v_7=2.05$).

From Table~\ref{tab:num-main-directions}, for each procedure, fewer than 5\% of repetitions report at least one false ordering among 90 hypotheses, and over 95\% give rank sets
covering all ten population rank ranges in \eqref{eq:ties}. For the close pair $d_6<d_7$, Paired stepdown reports the correct
ordering in 96.98\% of repetitions and Paired single-step in 95.65\%, a difference of 1.33 percentage points (paired 95\% Monte Carlo interval $[1.11,1.55]$).
MSP recovers this pair in none of the 10,000 repetitions.
Paired stepdown also improves on Paired Holm and Paired Bonferroni, with larger gains for the
close pair than on average over the 43 strict orderings.
Mean rank-set cardinality is 1.48 for Paired stepdown and 2.70 for
MSP, compared with 1.40 for the population rank ranges.

In each of 20 independent DGP4 training cohorts from
\eqref{def:DGP4_XY}, we construct three variants from each of six
generator families (Table~\ref{tab:app-dgp4-training}). We hold
the 18 fitted generators fixed for 500 evaluations per cohort.
Using draws from the true and fitted laws at $10^6$ independent
reference covariates, we estimate all 153 pairwise risk differences. Within each cohort, the Bonferroni intervals at familywise level $0.001$ exclude zero for 147--153 pairs. We use the directions of these differences as the reference-certified orderings (Appendix~\ref{app:dgp4-reference}).  From Table~\ref{tab:num-main-directions}, at $M=200$, the four paired procedures recover 11.68--13.45 percentage points more of the reference-certified orderings than MSP, averaging equally over cohorts.  The Monte Carlo SEs for recovery and mean number retained in DGP4 condition on the fitted generators and reference labels.
Across the 10,000 evaluations, eight Paired stepdown declarations
reverse a certified ordering and 19 concern a pair unresolved by
the reference (Table~\ref{tab:app-results-dgp4}(a)).

\subsection{Joint minimizer retention}
\label{sec:num-minimizers}
We compare six procedures by how often they retain all risk minimizers and how many generators they retain (Section~\ref{sec:selection}).
All six use the same evaluation samples and kernel scores.
Optimality stepdown follows Algorithm~\ref{alg:optimality}.
Candidate Holm uses the same maximum over competitors
in \eqref{eq:optimality-blocks} and applies Holm's adjustment to the $L$ multiplier $p$-values for the hypotheses in \eqref{eq:optimality-null}. Pairwise rank-one retains generators whose Paired stepdown rank set in \eqref{eq:ranks} includes one. With the same multiplier draws and level $\alpha$, Optimality stepdown retains a subset of these
generators (Remark~\ref{rem:minimizers-ranks}). MSP retains a generator if no projected interval identifies a
competitor with smaller risk  (Appendix~\ref{app:sec:m1-algebra}).
Kim--Ramdas refers to the two-step plug-in procedure~\citep{kimramdas2025}; for each generator, it selects the competitor with the smallest mean loss on one half-sample and tests the comparison on the other.
Screened CVC (cross-validation with confidence) calibrates each
generator separately~\citep{lei2020}. We provide more details in
Table~\ref{tab:comparison-methods}.%

\begin{table}[!tb]
\centering\footnotesize
\caption{Minimizer retention at $n=2000$. Exclusion is the percentage
of evaluations omitting at least one population minimizer (DGP1 and
DGP3, $M=200$) or the generator with the smallest estimated reference
risk in its cohort (DGP4, $M=2000$). Mean retained is the average
number of generators per set. Parentheses give evaluation Monte Carlo
SEs.}
\label{tab:num-main-minimizers}
\setlength{\tabcolsep}{5pt}
\renewcommand{\arraystretch}{1.08}
\begin{fitwidth}\begin{tabular*}{\linewidth}{@{\extracolsep{\fill}}lrrrrr@{}}
\toprule
& \multicolumn{1}{c}{DGP1}
& \multicolumn{2}{c}{DGP3 ($p=30$)}
& \multicolumn{2}{c}{Fitted DGP4}\\
\cmidrule(lr){2-2}\cmidrule(lr){3-4}\cmidrule(lr){5-6}
Method & Exclusion (\%) & Exclusion (\%) & Mean retained
       & Exclusion (\%) & Mean retained\\
\midrule
Optimality stepdown & 5.35 & 0.57 & 6.27 (0.01) & 0.00 & 2.17 (0.006)\\
Candidate Holm      & 4.85 & 0.43 & 6.34 (0.01) & 0.00 & 2.24 (0.006)\\
Pairwise rank-one   & 5.35 & 0.42 & 6.31 (0.01) & 0.00 & 2.40 (0.006)\\
MSP                 & 0.00 & 0.00 & 10.00 (0.00) & 0.00 & 4.89 (0.006)\\
Kim--Ramdas           & 3.95 & 0.96 & 7.17 (0.01) & 0.20 & 2.41 (0.008)\\
Screened CVC        & 36.45 & 2.19 & 5.72 (0.01) & 0.08 & 1.89 (0.005)\\
\bottomrule
\end{tabular*}\end{fitwidth}
\end{table}

In DGP1 (Table~\ref{tab:num-main-minimizers}), all 18 generators
have the true conditional law, so all are risk minimizers. Over
2000 repetitions, the frequency of excluding at least one minimizer is close to the nominal 5\% level for Optimality stepdown, Candidate Holm and Pairwise rank-one. Kim--Ramdas and MSP are more conservative in this design. Screened CVC targets retention of each fixed minimizer, and it excludes at least one of the 18 in 36.45\% of repetitions.

In DGP3 at $p=30$, generators $G_1$ and $G_2$ have the true conditional law in \eqref{eq:DGP3_XY}. The other eight generators
change its mean, scale, correlation or noise distribution
(Appendix~\ref{app:dgp3-settings}). From Table \ref{tab:num-main-minimizers} and Table~\ref{tab:app-results-dgp3}, each procedure retains both minimizers in at least 97.81\% of the 10,000 evaluations.  Optimality stepdown retains slightly fewer generators on average
than Pairwise rank-one and Candidate Holm. The reductions are
larger relative to Kim--Ramdas (0.90 generators) and MSP (3.73).

In DGP4, we evaluate retention of the generator with
the smallest estimated reference risk in each cohort. In two of
the 20 cohorts, a second generator also has no competitor that the reference certifies as having smaller risk (Appendix~\ref{app:dgp4-reference}). From Table \ref{tab:num-main-minimizers} and Table~\ref{tab:app-results-dgp4}(c),
at $M=2000$, each of the six procedures retains the generator with the smallest estimated reference risk in at least 99.8\% of the 10,000 evaluations. Optimality stepdown and Pairwise rank-one retain it in every evaluation, with mean retained counts of 2.17 and 2.40, respectively. As in DGP3, Screened CVC
gives the smallest mean set overall and Optimality stepdown the
smallest among the five procedures targeting \emph{joint} retention.

In a six-generator experiment in Appendix \ref{app:frozen-minimizers}, we  use the same Gaussian family as DGP2, and fix $n=2000$. Optimality stepdown excludes the generator with the second-smallest risk, in 1.60\% of evaluations at $M=2$ and 99.45\% at $M=1000$ (Table~\ref{tab:app-results-dgp2}(c)).

\section{Real data}
\label{sec:real-data}\label{sec:sdss}

We compare generators for the conditional distribution of spectroscopic redshift given SDSS photometry or GalaxiesML images. We use the pairwise orderings reported by Paired stepdown to form the simultaneous rank sets in \eqref{eq:ranks}. Optimality stepdown retains
generators whose null hypothesis of minimum ECMMD risk is not rejected (Algorithm~\ref{alg:optimality}). Both procedures use the score in \eqref{eq:score}, with separate calibration at level $0.05$ for each SDSS input dimension and each GalaxiesML generator family (Appendix~\ref{app:real-data}).

\smallskip\noindent\textbf{SDSS photometric redshifts.}
For Sloan Digital Sky Survey Data Release 18 (SDSS DR18)~\citep{almeida2023},
we use 60 photometric covariates and an expanded set of 100.
At each dimension, we fit eight networks and evaluate ten generators by
running the conditional flow matching (CFM) and diffusion samplers at two
step counts each
(Table~\ref{tab:sdss-generator-families}). At both dimensions, we compare the generators on the same sample of $20{,}000$ galaxies held out from training and validation, using $M=500$ draws per generator per galaxy.

\begin{table}[!tb]
\centering\spacingset{1}\footnotesize
\setlength{\tabcolsep}{3pt}
\begin{minipage}[t]{.4\linewidth}
\setcaptiontype{table}
\caption{SDSS. Nominal 95\% simultaneous rank sets from Paired stepdown.}
\label{tab:sdss-fullpool}
\end{minipage}\hfill%
\begin{minipage}[t]{.55\linewidth}
\setcaptiontype{table}
\caption{GalaxiesML. Nominal 95\% simultaneous rank sets from Paired stepdown, calibrated by galaxy within each family.}
\label{tab:galaxiesml-encoder-ranks-main}
\end{minipage}\par\nointerlineskip
\begin{minipage}[t]{.425\linewidth}
\begin{tabular*}{\linewidth}{@{\extracolsep{\fill}}lcc@{}}
\toprule
Generator & $d_X=60$ & $d_X=100$\\
\midrule
MDN-K5         & $[2,3]$ & $\mathbf{[1,6]}$\\
MDN-K20        & $\mathbf{\{1\}}$ & $\mathbf{[1,4]}$\\
NSF-b8         & $[5,8]$ & $[1,7]$\\
NSF-b32        & $[2,4]$ & $\mathbf{[1,4]}$\\
Engression-z4  & $[4,7]$ & $[5,8]$\\
Engression-z16 & $[6,8]$ & $[4,8]$\\
CFM-s10        & $[5,8]$ & $[3,8]$\\
CFM-s100       & $[3,5]$ & $[3,8]$\\
Diffusion-s20  & $\{10\}$ & $\{10\}$\\
Diffusion-s100 & $\{9\}$ & $\{9\}$\\
\bottomrule
\end{tabular*}
\end{minipage}\hfill%
\begin{minipage}[t]{.535\linewidth}
\begin{tabular*}{\linewidth}{@{\extracolsep{\fill}}lcc@{}}
\toprule
Image encoder & MDN & NSF\\
\midrule
CLIP ViT-L/14            & $\mathbf{\{1,2\}}$ & $\mathbf{\{1\}}$\\
MAE ViT-B/16             & $\mathbf{\{1,2\}}$ & $\{2\}$\\
CLIP ViT-B/32            & $\{3,4,5\}$ & $\{3,4,5\}$\\
CLIP ViT-B/16            & $\{3,4,5\}$ & $\{3,4,5\}$\\
Supervised Swin-T (V1)   & $\{3,4,5\}$ & $\{3,4,5\}$\\
ConvNeXt V2-Tiny FCMAE   & $\{6\}$     & $\{6\}$\\
Supervised ViT-B/16 (V1) & $\{7\}$     & $\{7\}$\\
DINOv2 ViT-B/14          & $\{8\}$     & $\{8\}$\\
DINOv2 ViT-S/14          & $\{9\}$     & $\{9\}$\\
Supervised ResNet-18 (V1) & $\{10\}$   & $\{10\}$\\
\bottomrule
\end{tabular*}
\end{minipage}
\par\smallskip{\footnotesize \textbf{Bold entries} in both tables mark generators retained by Optimality stepdown.\par}
\end{table}

Among the 45 pairs, Paired stepdown resolves 37 at $d_X=60$ and 28 at $d_X=100$, compared with 37 and 27 for Paired single-step and 18 and 13 for marginal-score projection (MSP). For the two samplers based on the same fitted CFM network, Paired stepdown favors 100 over 10 Euler steps per draw at $d_X=60$ and does not determine their ordering at
$d_X=100$ (Appendix~\ref{sec:sdss-full-pool-scores}). From Table~\ref{tab:sdss-fullpool}, at $d_X=60$, Paired stepdown places the 20-component mixture density network (MDN-K20) ahead of all nine competitors. At $d_X=60$, Optimality stepdown retains only MDN-K20. At $d_X=100$, Pairwise rank-one retains MDN-K5, MDN-K20 and the two neural spline flows (NSF-b8 and NSF-b32); in comparison, Optimality stepdown excludes NSF-b8,
whose rank set is $[1,7]$, and retains the other three.
On a
disjoint reference sample of $80{,}000$ galaxies ($M_{\rm ref}=1{,}000$), it gives the same result at $d_X=60$ and retains only MDN-K20 and
NSF-b32 at $d_X=100$ (Appendix~\ref{sec:sdss-reference}).

\smallskip\noindent\textbf{GalaxiesML image encoders.}
We compare ten pretrained image encoders using GalaxiesML images from Hyper Suprime-Cam~\citep{do2024galaxiesml,do2024release}.
For each encoder $e$, we fit an MDN and an NSF to its features $f_e(X)$ and evaluate both against the conditional distribution of spectroscopic redshift given the image $X$. We compare the ten MDN fits and the ten NSF fits \emph{separately} on the same $76{,}400$ held-out galaxies, using
$M=10{,}000$ draws per fit per galaxy (Appendix~\ref{app:galaxiesml-settings}).

The encoder rankings are similar under MDN and NSF. Paired stepdown resolves 41 of the 45 encoder pairs under MDN and
42 under NSF. All 41 orderings reported under MDN are also reported in the same direction under NSF (Figure~\ref{fig:galaxiesml-directions}). From Table~\ref{tab:galaxiesml-encoder-ranks-main}, under MDN, CLIP ViT-L/14 and MAE ViT-B/16 each have rank set $\{1,2\}$. In the primary NSF analysis, Paired stepdown ranks CLIP ViT-L/14 first and MAE ViT-B/16 second. Optimality stepdown retains CLIP ViT-L/14 and MAE ViT-B/16 as possible risk minimizers under MDN and only CLIP ViT-L/14 under NSF. Appendix~\ref{app:galaxiesml} gives the complete results and sensitivity analyses.

\section{Discussion}
\label{sec:discussion}

We develop paired inference for comparing conditional generators by their ECMMD risks using kernel scores computed on the same evaluation observations. For two generators, we characterize the power of the paired test and establish its minimax optimality under a common generation budget. The resulting rate shows that the gain from additional draws depends on how close the generator laws are when their risks are nearly equal. For a growing family of generators, we use the same paired scores to obtain simultaneous pairwise comparisons, rank sets and a confidence set for all ECMMD minimizers.

One direction for future work is to update these comparisons as new generators are added. If a new generator is chosen and fitted independently of the evaluation sample, we can evaluate it on the same observations and reuse the existing scores to recalibrate comparisons for the enlarged family. Whether we can reuse the sample when earlier findings guide that choice remains open. A second question is when adaptive allocation improves on equal allocation under a fixed generation budget. For a given pair, initial draws could guide allocation toward covariates where generation contributes most to the variance of the paired difference. Finally, repeated fits would allow us to compare training procedures and assess whether the orderings persist across training samples and random initializations.

\medskip \noindent\textbf{Declaration of Generative AI Use.}
We developed the proof of Theorem~\ref{thm:scalar-minimax-correct-main}
from an approach suggested by GPT-6.2 Astra (OpenAI). It also helped us polish the writing, check the other proofs, develop rules for choosing $M$, and write some code. We verified the
manuscript's originality and accuracy, confirmed that OpenAI's terms
permit these uses for publication, and take full responsibility for
the manuscript, including the accuracy of its references.

\clearpage
\appendix
\AtBeginEnvironment{table}{\spacingset{1}}
\AtBeginEnvironment{figure}{\spacingset{1}}
\setcounter{equation}{0}
\setcounter{table}{0}
\setcounter{figure}{0}
\setcounter{theorem}{0}
\setcounter{remark}{0}
\renewcommand{\theequation}{S.\arabic{equation}}
\renewcommand{\thetable}{S.\arabic{table}}
\renewcommand{\thefigure}{S.\arabic{figure}}
\renewcommand{\thetheorem}{S.\arabic{theorem}}
\renewcommand{\thelemma}{S.\arabic{theorem}}
\renewcommand{\theproposition}{S.\arabic{theorem}}
\renewcommand{\theremark}{S.\arabic{remark}}
\renewcommand{\theHequation}{supp.\arabic{equation}}
\renewcommand{\theHtable}{supp.\arabic{table}}
\renewcommand{\theHfigure}{supp.\arabic{figure}}
\renewcommand{\theHtheorem}{supp.\arabic{theorem}}
\renewcommand{\theHremark}{supp.\arabic{remark}}
\renewcommand{\theHsection}{appendix.\Alph{section}}

\section*{Appendices}

We develop simultaneous confidence intervals for ECMMD risk differences and give the proofs of the main results. We also describe the study designs and computations and report additional results for the numerical studies and the two redshift applications.

For the paired evaluation design, we omit the index $i$ when working
with a single evaluation pair and its generated responses. Specifically, let
\[
  \bigl(X,Y,(\widetilde Y_{jm})_{j,m}\bigr)
  \stackrel{d}{=}
  \bigl(X_i,Y_i,(\widetilde Y_{ijm})_{j,m}\bigr),
\]
where $j=1,\ldots,L$ indexes the generators and $m=1,\ldots,M$ indexes
the draws from each generator at $X$. We write $S_j$
for the score in \eqref{eq:score} computed from $Y$ and
$\widetilde Y_{j1},\ldots,\widetilde Y_{jM}$. Thus $Z^{(\ell k)}=S_\ell-S_k$
corresponds to $Z_i^{(\ell k)}=S_{i\ell}-S_{ik}$. In the two-generator
case, $Z_M=Z^{(12)}=S_1-S_2$ has the same law as $Z_{i,M}$ in
\eqref{eq:contrast}.

For inference on fitted generators, we treat the generators and the choices made
before evaluation as fixed. Recall that the response kernel $K$ is fixed,
nonnegative and positive definite, with
$\|\phi(y)\|_{\cH}^2=K(y,y)\leq C_K<\infty$ for every $y\in\cY$.
We omit the subscript $\cH$ from inner products and norms of RKHS elements.

\section{Scores and variance calculations}
\label{app:sec:variance}

\begin{proposition}[Score identity]\label{prop:scores}
For every candidate $j$ and every $M\geq2$,
\begin{equation}\label{eq:unbiased}
\E S_{ij}=C_0-d_j,\qquad C_0=\E\|\mu_P(X)\|^2.
\end{equation}
In particular, $\E(S_{i\ell}-S_{ik})=d_k-d_\ell=\Delta_{\ell k}$ for
any two candidates. If $K$ is characteristic, $d_j=0$ if and only if
$Q_j(\cdot\mid X)=P(\cdot\mid X)$ almost surely.
\end{proposition}

\begin{proof}
Conditional on $(X,Y)$, the draws $\widetilde Y_{jm}$ are independent with
common law $Q_j(\cdot\mid X)$. By the reproducing property, for $m\ne m'$,
\begin{align*}
\E\{K(Y,\widetilde Y_{jm})\mid X,Y\}
  =\langle\phi(Y),\mu_j(X)\rangle,\quad
\E\{K(\widetilde Y_{jm},\widetilde Y_{jm'})\mid X,Y\}
  =\|\mu_j(X)\|^2 .
\end{align*}
Substituting in \eqref{eq:score} and then taking the expectation over $Y$
given $X$, we have
\[
\E(S_j\mid X)
=2\langle\mu_P(X),\mu_j(X)\rangle-\|\mu_j(X)\|^2
=\|\mu_P(X)\|^2-\|\mu_P(X)-\mu_j(X)\|^2.
\]
Taking expectations proves \eqref{eq:unbiased}. Subtracting the identity
for $k$ from that for $\ell$ proves the claim for their contrast. Finally,
$d_j=0$ precisely when the two embeddings agree $P_X$-almost surely.
For a characteristic kernel the mean embedding is injective on probability
laws, which proves the last assertion.
\end{proof}

Fix distinct candidates $\ell,k$. Write $Z^{(\ell k)}=S_\ell-S_k$,
$\delta(X)=\mu_\ell(X)-\mu_k(X)$,
$\overline\mu(X)=\{\mu_\ell(X)+\mu_k(X)\}/2$ and
$b_{\ell k}^2=\E\|\delta(X)\|^2$. Averaging each score over the generated
draws as in the proof of Proposition~\ref{prop:scores} gives
\begin{equation}\label{eq:idealcontrast}
\overline Z_{\ell k} = \E[Z^{(\ell k)} \vert X,Y]
=2\langle\phi(Y)-\overline\mu(X),\delta(X)\rangle,
\quad \text{ and } \quad v_{\ell k}=\Var(\overline Z_{\ell k}).
\end{equation}
Note that $\overline Z_{\ell k}$ is also the almost sure limit of the contrast as $M\to\infty$ for
a fixed pair of generators, by the conditional strong law for the sample
mean and the bounded order-two $U$-statistic in \eqref{eq:score}.

For $j\in\{\ell,k\}$, define
$\zeta_{jm}=\phi(\widetilde Y_{jm})-\mu_j(X)$, and
\begin{equation}
    \label{aux:def_WH}
W_{jm}=\langle\phi(Y)-\mu_j(X),\zeta_{jm}\rangle,\qquad
H_{j,mm'}=\langle\zeta_{jm},\zeta_{jm'}\rangle,\quad m\ne m'.
\end{equation}
The two coefficients of generation variation are
\begin{equation}\label{eq:coefficients}
a_{\ell k}=4\sum_{j\in\{\ell,k\}}\E W_{j1}^2,\qquad
c_{\ell k}=2\sum_{j\in\{\ell,k\}}\E H_{j,12}^2 .
\end{equation}
For $(\ell,k)=(1,2)$, the quantities $v_{12}$, $a_{12}$ and $c_{12}$
are $a_0$, $a_1$ and $a_2$ in \eqref{eq:second_moments}.

\begin{proposition}[Variance and upper bounds]\label{prop:variance}
Let
$\sigma_{\ell k}^2=\Var(Z^{(\ell k)})$. For every $M\geq2$,
\begin{align}
\sigma_{\ell k}^2
=v_{\ell k}+\frac{a_{\ell k}}{M}
                +\frac{c_{\ell k}}{M(M-1)},\quad
\text{ and } \quad \sigma_{\ell k}^2
\leq16 C_K b_{\ell k}^2+\frac{32C_K^2}{M}.\label{eq:varU}
\end{align}
All three components in \eqref{eq:varU} are nonnegative. In addition,
\begin{equation}\label{eq:ideal}
v_{\ell k}
=4\E\!\left[\langle\phi(Y)-\mu_P(X),\delta(X)\rangle^2\right]
 +4\Var\left(\langle\mu_P(X)-\overline\mu(X),\delta(X)\rangle\right).
\end{equation}
\end{proposition}

\begin{proof}[Proof of Lemma~\ref{lem:scalar-variance} and
Proposition~\ref{prop:variance}]
By the definition in \eqref{eq:score}, for $j \in \{\ell,k\}$,
$$
S_{j} = \frac2M\sum_{m=1}^M \langle \phi(Y),\phi(\widetilde Y_{jm})\rangle
-\binom M2^{-1}\sum_{1\leq m<m' \leq M} \langle \phi(\widetilde Y_{jm}),\phi(\widetilde Y_{jm'}) \rangle.
$$
Substitute $\phi(\widetilde Y_{jm})=\mu_j(X)+\zeta_{jm}$ in
\eqref{eq:score}. Each $\zeta_{jm}$ occurs in $M-1$ terms of the
off-diagonal sum. Collecting the linear and quadratic terms and
subtracting the two scores gives
\begin{equation}\label{app:eq:hoeffding}
\begin{split}
Z^{(\ell k)}-\overline Z_{\ell k}
=\frac{2}{M}\sum_{m=1}^M(W_{\ell m}-W_{km})
 -\binom{M}{2}^{-1}\sum_{1\leq m<m' \leq M}(H_{\ell,mm'}-H_{k,mm'}).
\end{split}
\end{equation}
Due to conditional independence, for $j \in \{\ell,k\}$ and $m \neq m'$, almost surely,
\begin{equation}
    \label{aux:prop_WH}
\E\left[W_{jm}\mid X,Y\right] = 0, \quad
\E\left[H_{j,mm'}\mid X,Y,\widetilde Y_{jm} \right]=0,\quad
\E\left[H_{j,mm'}\mid X,Y,\widetilde Y_{jm'} \right]=0.
\end{equation}
It follows that for $m < m'$, almost surely,
\begin{align*}
    &\Cov(W_{\ell \tilde{m}} - W_{k \tilde{m}}, H_{\ell,mm'}-H_{k,mm'}\vert X,Y) = 0 \quad \text{ for each } \tilde{m} \in [M],\\
   & \Cov(W_{\ell \tilde{m}} - W_{k \tilde{m}}, W_{\ell \tilde{m}'} - W_{k \tilde{m}'}\vert X,Y) = 0, \quad \text{ for each } \tilde{m} \neq \tilde{m}'\\
    & \Cov( H_{\ell,mm'}-H_{k,mm'}, H_{\ell,\tilde{m}\tilde{m}'}-H_{k,\tilde{m}\tilde{m}'}\vert X,Y) = 0,\\*
    &\qquad \text{ for each } \tilde{m} <\tilde{m}' \text{ and } (m,m') \neq (\tilde{m},\tilde{m}'),
\end{align*}
and, as a result, that almost surely,
\begin{equation}
    \label{aux:var}
\Var(Z^{(\ell k)}\mid X,Y)=
\sum_{j\in\{\ell,k\}}\left\{
\frac{4}{M}\E(W_{j1}^2\mid X,Y)
+\frac{2}{M(M-1)}\E(H_{j,12}^2\mid X)\right\}.
\end{equation}
The conditional second moment of $H_{j,12}$ depends only on $X$.
By the law of total variance and \eqref{eq:idealcontrast},
\[
 \Var(Z^{(\ell k)})
 =v_{\ell k}+\E\{\Var(Z^{(\ell k)}\mid X,Y)\}.
\]
Taking expectations in \eqref{aux:var} and using \eqref{eq:coefficients}
proves the variance identity in \eqref{eq:varU}. To obtain
\eqref{eq:ideal}, write
\[
 \overline Z_{\ell k}
 =2\langle\phi(Y)-\mu_P(X),\delta(X)\rangle
  +2\langle\mu_P(X)-\overline\mu(X),\delta(X)\rangle .
\]
The first term has mean zero given $X$, and the second is a function
of $X$. Their covariance is therefore zero, which gives \eqref{eq:ideal}.

It remains to prove the upper bound in \eqref{eq:varU}. Since
$\|\phi(Y)\|$ and $\|\overline\mu(X)\|$ are at most $\sqrt{C_K}$,
Cauchy--Schwarz and \eqref{eq:idealcontrast} give
$v_{\ell k}\leq\E\overline Z_{\ell k}^2\leq16C_K b_{\ell k}^2$.
For the other two terms,
\[
\E(\|\zeta_{j1}\|^2\mid X)
=\E\{K(\widetilde Y_{j1},\widetilde Y_{j1})\mid X\}-\|\mu_j(X)\|^2
\leq C_K .
\]
Also $\|\phi(Y)-\mu_j(X)\|^2\leq2C_K$, since $K$ is nonnegative.
By Cauchy--Schwarz, $\E(W_{j1}^2\mid X,Y)\leq2C_K^2$. By conditional
independence,
$\E(H_{j,12}^2\mid X)\leq\{\E(\|\zeta_{j1}\|^2\mid X)\}^2\leq C_K^2$.
Consequently $a_{\ell k}\leq16C_K^2$ and $c_{\ell k}\leq4C_K^2$.
Since $M\geq2$, the two generation terms together are at most $20C_K^2/M$. This proves the stated bound in \eqref{eq:varU}.
Taking $(\ell,k)=(1,2)$ gives Lemma~\ref{lem:scalar-variance}.
\end{proof}

\subsection{Choice of $M$ and computational cost}
\label{app:pilot-choice-M}
For fixed $n$, increasing $M$ reduces the variance due to finite
generation. We estimate $\{a_j\}$ from an independent pilot sample and use these estimates to choose $M$ so that the contribution from finite generation is small relative to that from the evaluation sample.

Let $(X_i,Y_i)$, $i=1,\ldots,n_{\rm p}$, be independent pairs from the evaluation population, drawn independently of the final evaluation sample, with $n_{\rm p}\geq2$. At each $X_i$, draw $2k$ responses from each of the two generators, with $k\geq2$.
Write $\widetilde Y_{ij\iota}$ for draw $\iota$ from generator $j$. All draws are independent conditional on $X_i$
and are generated independently of $Y_i$ given $X_i$.
Let $I_1=\{1,\ldots,k\}$ and $I_2=\{k+1,\ldots,2k\}$.
For a set $I$ of draw indices, the score for generator $j$ at
$(X_i,Y_i)$ is
\[
S_{ij}(I)=\frac{2}{|I|}\sum_{\iota\in I}K(Y_i,\widetilde Y_{ij\iota})
 -\binom{|I|}{2}^{-1}
  \sum_{\substack{\iota,\iota'\in I\\ \iota<\iota'}}K(\widetilde Y_{ij\iota},\widetilde Y_{ij\iota'}).
\]
Define the three paired differences by
\[
\begin{aligned}
A_i = S_{i1}(I_1)-S_{i2}(I_1),\quad
B_i = S_{i1}(I_2)-S_{i2}(I_2),\quad
C_i = S_{i1}(I_1\cup I_2)-S_{i2}(I_1\cup I_2).
\end{aligned}
\]
Thus $A_i$ compares the two generators using the first $k$ draws from
each, and $B_i$ makes the same comparison using the last $k$ draws.
For $C_i$ we recompute each generator's score using all $2k$ draws,
including the kernel terms between draws in different halves.

Write $D_i=C_i-(A_i+B_i)/2$, and let $\bar A$ and $\bar B$ denote
the means over the pilot sample. We estimate the variance components by
\begin{align*}
\widehat a_0
  &=\frac{1}{n_{\rm p}-1}\sum_{i=1}^{n_{\rm p}}
       (A_i-\bar A)(B_i-\bar B),\qquad
\widehat a_2
  =\frac{2(k-1)(2k-1)}{n_{\rm p}}\sum_{i=1}^{n_{\rm p}}D_i^2,\\
\widehat a_1
  &=\frac{k}{2n_{\rm p}}\sum_{i=1}^{n_{\rm p}}(A_i-B_i)^2
       -\frac{\widehat a_2}{k-1}.
\end{align*}

To see why these estimates are unbiased, write
$g(m)=a_1/m+a_2/\{m(m-1)\}$. Conditional on $(X_i,Y_i)$, $A_i$
and $B_i$ are independent with common mean $Z_{i,\infty}$; see \eqref{eq:scalar-ideal}. Their conditional covariance is zero, so by the law of total covariance,
$\Cov(A_i,B_i)=\Var(Z_{i,\infty})=a_0$. Thus, $\E[\widehat a_0] = a_0$.

In addition, since $A_i$ and $B_i$ have the same mean and each has variance $a_0+g(k)$ by  Lemma~\ref{lem:scalar-variance}, we have
\[
\frac{1}{2}\E[(A_i-B_i)^2]
=\Var(A_i)-\Cov(A_i,B_i)=g(k).
\]
Averaging
$(A_i+B_i)/2$ over all splits into two halves gives $C_i$, since
each pair of draws from the same generator receives the same weight.
It follows that
\[
\E[D_i^2]=\Var\{(A_i+B_i)/2\}-\Var(C_i)
          =g(k)/2-g(2k)=\frac{a_2}{2(k-1)(2k-1)}.
\]
Thus, $\E[\widehat a_j] = a_j$ for $j = 1,2$.

For a specified tolerance $\eta>0$ and maximum budget $M_{\max}$,
choose the smallest integer $2\leq M\leq M_{\max}$ for which
\[
\frac{\max\{0,\widehat a_1\}}{M}
  +\frac{\widehat a_2}{M(M-1)}\leq\eta\widehat a_0.
\]
This targets a standard error at most $\sqrt{1+\eta}$ times that with
infinitely many draws. If $\widehat a_0\leq0$ or no such $M$ is
available, we may use $M_{\max}$.

\begin{remark}
Based on the Gaussian experiment in Appendix~\ref{app:gaussian-pilot-M}, we suggest starting with $k=20$, or 40 draws from each generator at each pilot covariate.
\end{remark}

\noindent \smallskip \textbf{Computational cost of comparing two generators.} The choice of $M$ also depends on the cost of the comparison. For $n$ evaluation pairs, in general, direct computation of the paired score differences uses
\begin{equation*}%
2nM \text{ generator draws} \qquad\text{and}\qquad
O(nM^2) \text{ kernel evaluations}.
\end{equation*}
For a scalar response and a Laplace kernel, we can compute the scores exactly in $O(nM\log M)$ time by sorting the draws from each generator at each covariate.

\section{Proofs and additional results for two-generator comparisons}
We omit the population subscript $\theta$ when the law is clear. A constant denoted by $C$ may change from line to line.

\subsection{Size control}
\label{app:proof:scalar-size}
\begin{proof}[Proof of Theorem~\ref{thm:scalar-size}]
Let $\xi_i=(Z_{i,M}-\Delta)/\sigma_M$. The $\xi_i$ are i.i.d.\ with mean zero, variance one and third absolute moment $\beta_{3,M}$. For the self-normalized sum $U_n=\sum_i\xi_i/(\sum_i\xi_i^2)^{1/2}$, with $0/0=0$, by the Berry--Esseen inequality of \citet{bentkus1996berry}, we have
\begin{equation}\label{app:eq:scalar-selfnorm}
 \sup_{x\in\R}|\bP(U_n\leq x)-\Phi(x)|
 \leq C\beta_{3,M}/\sqrt n=:d_{n,M}.
\end{equation}
Write $V_n=\sqrt n(\widehat\Delta-\Delta)/\widehat\sigma$, with the same zero-variance convention as in \eqref{eq:scalar-test}, and let $z=z_{1-\alpha}$. Whenever $\widehat\sigma>0$,
\[
 V_n=\frac{U_n}{\sqrt{1-U_n^2/n}},\qquad
 \{V_n>z\}=\{U_n>u_n\},\qquad u_n=\frac{z}{\sqrt{1+z^2/n}}.
\]
It remains to compare $\{V_n>z\}$ and $\{U_n>u_n\}$ when
$\widehat\sigma=0$, that is, when all
$\xi_i$ equal a common value $c$. If $c=0$, then $U_n=0$ as well,
so the two events agree.
If $c\ne0$, then $U_n=nc/\sqrt{nc^2}=\operatorname{sign}(c)\sqrt n$.
Thus we always have
$$\big|\bP(V_n>z)-\bP(U_n>u_n)\big|
 \le \bP\bigl(|U_n|=\sqrt n\bigr).$$
To bound the right-hand side, let $F_n$ denote the distribution
function of $U_n$. By \eqref{app:eq:scalar-selfnorm} and continuity
of $\Phi$, both $F_n(a)$ and $F_n(a^-)$ are within $d_{n,M}$ of
$\Phi(a)$. Hence each atom has mass
$F_n(a)-F_n(a^-)\le 2d_{n,M}$, so the two points $\pm\sqrt n$
have total probability at most $4d_{n,M}$. Applying
\eqref{app:eq:scalar-selfnorm} once more to compare $\bP(U_n>u_n)$
with $1-\Phi(u_n)$ gives
\[
 |\bP(V_n>z)-\alpha|
 \leq 5d_{n,M}+|\Phi(u_n)-\Phi(z)|
 \leq 5d_{n,M}+C_\alpha/n .
\]
Under the null, $\Delta\leq0$ implies $T_{n,M}\leq V_n$, with equality at the boundary $\Delta=0$. Both claims follow since $\beta_{3,M}\geq1$.
\end{proof}

\subsubsection{Dependence of the third moment on $M$}\label{app:proof:scalar-moment-checks}
Fix $j\in\{1,2\}$ and recall the definitions and properties of $W_{jm}$ and $H_{j,rs}$ in \eqref{aux:def_WH} and \eqref{aux:prop_WH}.
First, we show that
\begin{align}
 \E\left|\frac{2}{M}\sum_{m=1}^{M}W_{jm}\right|^3
 &\leq CM^{-3/2}\E|W_{j1}|^3.\label{app:eq:scalar-linear-third}
\end{align}
Recall that, conditional on
$(X,Y)$, $\{W_{jm}:m\in[M]\}$ are i.i.d., with mean zero by
\eqref{aux:prop_WH}. Thus, applying the Marcinkiewicz--Zygmund
inequality \citep[Chapter~3, Corollary~8.2]{gut2013} conditionally on
$(X,Y)$ with $p=3$, we have
\[
 \E\left(\left|\sum_{m=1}^M W_{jm}\right|^3 \,\middle|\, X,Y\right)
 \leq CM^{3/2}\E\left(|W_{j1}|^3\mid X,Y\right).
\]
Then \eqref{app:eq:scalar-linear-third} follows by multiplying both sides by $(2/M)^3$ and taking expectations.

Next, we show that
\begin{equation}
 \E\left|\binom M2^{-1}\sum_{r<s}H_{j,rs}\right|^3
 \leq CM^{-3}\E|H_{j,12}|^3. \label{app:eq:scalar-quadratic-third}
\end{equation}
Recall that, conditional on
$(X,Y)$, the generated responses $\{\widetilde Y_{jm}:m\in[M]\}$ are
i.i.d. By \eqref{aux:def_WH}, $H_{j,rs}$ is symmetric in $r$ and $s$,
and by \eqref{aux:prop_WH}, it has conditional mean zero given either
generated response. Thus, applying the moment inequality for degenerate
$U$-statistics of order two in \citet[Lemma~5.5]{robins2016quadratic}
conditionally on $(X,Y)$ with $q=3$, we obtain
\[
 \E\left(\left|\binom{M}{2}^{-1}\sum_{r<s}H_{j,rs}\right|^3
          \,\middle|\, X,Y\right)
 \leq CM^{-3}\E\left(|H_{j,12}|^3\mid X,Y\right).
\]
Then \eqref{app:eq:scalar-quadratic-third} follows by taking expectations.

Applying \eqref{app:eq:scalar-linear-third} and
\eqref{app:eq:scalar-quadratic-third} in \eqref{app:eq:hoeffding}
and adding and subtracting $Z_\infty-\Delta$ gives
\begin{equation}\label{app:eq:scalar-third-decomposition}
 \E|Z_M-\Delta|^3\leq C\{m_0+M^{-3/2}m_1+M^{-3}m_2\},
\end{equation}
where we recall the definitions of $m_0,m_1,m_2$ in \eqref{eq:scalar-component-moments}.
Divide by $\sqrt n\,\sigma_M^3$ and use \eqref{eq:scalar-variance} and $M^{-3}\leq\{M(M-1)\}^{-3/2}$ to obtain \eqref{eq:scalar-explicit-moment}. Under \eqref{eq:scalar-relative-moments}, the right-hand side of \eqref{app:eq:scalar-third-decomposition} is at most
\[
 CC'\left[a_0^{3/2}+(a_1/M)^{3/2}+
 \{a_2/[M(M-1)]\}^{3/2}\right]\leq CC'\sigma_M^3.
\]
For fixed laws, the kernel bound makes all three $m_\ell$ finite. Also, $a_\ell=0$ implies $m_\ell=0$ by their definitions. Hence one finite $C'$ works for every $M\geq2$.

Finally, by \eqref{eq:score} and the kernel bound, $|S_j|\leq 3C_K$
for $j=1,2$, so $|Z_M|\leq 6C_K$. Since $\Delta=\E Z_M$, we have
$|Z_M-\Delta|\leq 12C_K$. Thus,
$\E|Z_M-\Delta|^3\leq 12C_K\sigma_M^2$, and hence
\begin{equation}
 \frac{\beta_{3,M}}{\sqrt n}
 \leq \frac{12C_K}{\sqrt{n\sigma_M^2}}.
\end{equation}
As a result, under the condition
\begin{equation}
n\left(a_0+\frac{a_1}{M}+\frac{a_2}{M(M-1)}\right)\longrightarrow\infty,
\end{equation}
we have $n\sigma_M^2\to\infty$ by
\eqref{eq:scalar-variance}, so $\beta_{3,M}/\sqrt n\to0$.

\subsubsection{Limit of $a_1$}
\label{app:proof:scalar-generation-limit}

Recall $\zeta_{jm}$ from Lemma~\ref{lem:scalar-variance} and write
$h=\phi(Y)-\mu_P(X)$ and $b_j=\mu_P(X)-\mu_j(X)$. By
\eqref{aux:def_WH},
$W_{j1}=\langle h,\zeta_{j1}\rangle+\langle b_j,\zeta_{j1}\rangle$.
Conditional on $X$, $h$ has mean zero and is independent of
$\zeta_{j1}$. Hence the cross term in $W_{j1}^2$ has mean zero, and by
\eqref{eq:second_moments} we have
\begin{equation}\label{app:eq:scalar-generation-covariance}
 a_1=4\sum_{j=1}^2
 \left\{\E\langle h,\zeta_{j1}\rangle^2
       +\E\langle b_j,\zeta_{j1}\rangle^2\right\}.
\end{equation}

Let $e_j(x)=d_{\rm TV}\{Q_j(\cdot\mid x),P(\cdot\mid x)\}$.
For the first term in \eqref{app:eq:scalar-generation-covariance}, due to the
conditional independence of the two draws from $Q_j(\cdot\mid X)$
given $(X,Y)$, we have
\[
 \E\langle h,\zeta_{j1}\rangle^2
 =\frac12\E\big\langle h,
   \phi(\widetilde Y_{j1})-\phi(\widetilde Y_{j2})\big\rangle^2.
\]
With two draws from $P(\cdot\mid X)$, the right-hand side equals
$\E\langle h,\phi(Y')-\mu_P(X)\rangle^2=\kappa_*/8$, where $Y'$
is an independent copy of $Y$ given $X$.
Since $K$ is nonnegative and $K(y,y)\leq C_K$, both $\|h\|^2$ and
$\|\phi(u)-\phi(v)\|^2$ are at most $2C_K$. The integrand, including
the factor $1/2$, therefore lies in $[0,2C_K^2]$. Conditional on
$(X,Y)$, replacing the law of one draw by $P(\cdot\mid X)$ changes
the expectation by at most $2C_K^2 e_j(X)$. By applying this bound to
each draw and taking expectations, we have
\[
 \left|\E\langle h,\zeta_{j1}\rangle^2-\frac{\kappa_*}{8}\right|
 \leq 4C_K^2\E_X e_j(X).
\]

For the second term, $\|b_j\|\leq 2\sqrt{C_K}\,e_j(X)$ by the
definition of total variation distance, and
$\E(\|\zeta_{j1}\|^2\mid X)\leq C_K$ as in the proof of
Lemma~\ref{lem:scalar-variance}. Hence
$\E\langle b_j,\zeta_{j1}\rangle^2\leq 4C_K^2\E_X\{e_j(X)^2\}$.
Combining the two bounds in \eqref{app:eq:scalar-generation-covariance}
and using $e_j(X)\leq 1$, we obtain
\begin{equation}
 |a_1-\kappa_*|\leq 32C_K^2\sum_{j=1}^2\E_X e_j(X).
\end{equation}
Thus, for fixed $P_X$ and $P$, $a_1\to\kappa_*$ whenever
$\E_X e_j(X)\to0$ for $j=1,2$. In particular, if $\kappa_*>0$, then
$a_1\geq\kappa_*/2$ for all sufficiently large $n$.

\subsection{Power Analysis}
\label{app:proof:scalar-power}
\begin{proof}[Proof of Theorem~\ref{thm:scalar-power}]
Put $\xi_i=(Z_{i,M}-\Delta)/\sigma_M$, $\bar\xi=n^{-1}\sum_i\xi_i$, $H_n=\sqrt n\,\bar\xi$ and $s_n=\widehat\sigma/\sigma_M$. We first bound the two errors incurred by replacing $H_n$ with a standard normal variable and $s_n$ with one. By the classical Berry--Esseen
inequality \citep[Chapter~7, Theorem~6.1]{gut2013},
\[
 \sup_x|\bP(H_n\leq x)-\Phi(x)|\leq C\beta_{3,M}/\sqrt n.
\]
Also $s_n^2=n^{-1}\sum_i\xi_i^2-\bar\xi^2$. Since $\E|\xi_i^2-1|^{3/2}\leq C\beta_{3,M}$, the von Bahr--Esseen inequality \citep{vonBahrEsseen1965} gives $\E|n^{-1}\sum_i(\xi_i^2-1)|^{3/2}\leq C\beta_{3,M}/\sqrt n$. By Markov's inequality and $\E\bar\xi^2=1/n$, for $0<\varepsilon<1$,
\[
 \bP(|s_n^2-1|>\varepsilon)
 \leq\frac{C\beta_{3,M}}{\sqrt n\,\varepsilon^{3/2}}+\frac{2}{n\varepsilon}
 =:d_{n,M}(\varepsilon).
\]
Write $z=z_{1-\alpha}$ and $\vartheta=\vartheta_{n,M}$. On $|s_n^2-1|\leq\varepsilon$ the denominator is positive and rejection is equivalent to $H_n>zs_n-\vartheta$. Since $|zs_n-z|\leq|z|\varepsilon$ there, the preceding bounds give
\[
\begin{split}
 \bP(\psi_{n,M}=1)&\geq1-\Phi(z-\vartheta+|z|\varepsilon)
                  -C d_{n,M}(\varepsilon),\\
 \bP(\psi_{n,M}=1)&\leq1-\Phi(z-\vartheta-|z|\varepsilon)
                  +C d_{n,M}(\varepsilon).
\end{split}
\]
The normal distribution function is Lipschitz uniformly in its argument. Taking $n\to\infty$ and then $\varepsilon\downarrow0$ proves \eqref{eq:scalar-power-approx}, including the stated uniform version. The characterization of consistency and the limit under a finite local signal follow from this approximation.
\end{proof}

\begin{remark}
Taking $\varepsilon=1/2$ in the lower bound in the proof of
Theorem~\ref{thm:scalar-power} gives
\begin{equation}\label{app:eq:scalar-power-lower}
 \bP(\psi_{n,M}=1)
 \geq 1-\Phi\bigl(z_{1-\alpha}+|z_{1-\alpha}|/2-\vartheta_{n,M}\bigr)
      -C\beta_{3,M}/\sqrt n,
\end{equation}
where we use $d_{n,M}(1/2)\leq C\beta_{3,M}/\sqrt n$ since
$\beta_{3,M}\geq1$.
\end{remark}

\subsubsection{ECMMD risk difference and separation rate}
\label{app:proof:scalar-margin}

\noindent\textbf{More details on Remark~\ref{rem:scalar-margin}.}
Recall that $\delta(X)=\mu_1(X)-\mu_2(X)$ and
$b^2=\E\|\delta(X)\|^2$ by \eqref{eq:scalar-ideal} and
\eqref{eq:lower_bound_rate}. By expanding $d_2-d_1$ in \eqref{eq:target}, we have
\[
 \Delta=b^2+2\E\langle\mu_P(X)-\mu_1(X),\delta(X)\rangle.
\]
By Cauchy--Schwarz, $\Delta\geq b^2-2b\sqrt{d_1}$. Thus, if
$d_1\leq\eta^2b^2$ with $0\leq\eta<1/2$, then
$\Delta\geq(1-2\eta)b^2$. If $d_1\leq\lambda d_2$ with $0\leq\lambda<1$, Minkowski's
inequality gives $b\leq\sqrt{d_1}+\sqrt{d_2}
\leq(1+\sqrt\lambda)\sqrt{d_2}$. Since
$\Delta=d_2-d_1\geq(1-\lambda)d_2$, it follows that
\[
\Delta\geq\frac{1-\sqrt\lambda}{1+\sqrt\lambda}\,b^2.
\]
This proves the two bounds in Remark~\ref{rem:scalar-margin}.

\medskip\noindent\textbf{More details on Remark~\ref{rem:binary-gamma}.} For the Bernoulli laws in Remark~\ref{rem:binary-gamma},
since $K(y,y')=yy'$,
\begin{align*}
    d_j=(p-q_j)^2 \text{ for } j = 1,2, \quad \text{ and } \quad b^2=(q_2-q_1)^2=h^{2t}.
\end{align*}
Furthermore, by definition,
\begin{align*}
    \Delta=d_2 - d_1 = (q_2-q_1)(q_1+q_2-2p)=h^{1+t}.
\end{align*}
As a result,  $b^2=\Delta^{2t/(1+t)}$.

\medskip\noindent\textbf{More details on \eqref{eq:scalar-rate}.}
Under \eqref{eq:lower_bound_rate}, the variance bound in
\eqref{eq:scalar-variance} gives $\sigma_M^2\leq C(\Delta^\gamma+M^{-1})$,
where $C$ depends only on $A$ and $C_K$. Hence, for $\sigma_M>0$,
\begin{equation}\label{eq:scalar-signal-lower}
\vartheta_{n,M}=\frac{\sqrt n\,\Delta}{\sigma_M}
\geq c\min\{\sqrt{n\Delta^{2-\gamma}},\,\sqrt{nM}\,\Delta\}.
\end{equation}
If $\Delta/\rho_{n,M}^{(\gamma)}\to\infty$, both terms diverge
by \eqref{eq:scalar-rate}. Thus $\vartheta_{n,M}\to\infty$, and
Theorem~\ref{thm:scalar-power} gives $\bP(\psi_{n,M}=1)\to1$
when $\beta_{3,M}/\sqrt n\to0$.

\subsection{Primitive sufficient conditions for the regular class}
\label{app:scalar-primitive}

We first give sufficient conditions for $\theta=(P,Q_1,Q_2)\in\cF_R$,
where $\cF_R$ is defined in \eqref{eq:scalar-class}. We omit $\theta$
in subscripts for simplicity. Recall that $b^2=\E\|\delta(X)\|^2$ by
\eqref{eq:lower_bound_rate}, and that $\{a_\ell\}$ and $\{m_\ell\}$
are defined in \eqref{eq:second_moments} and
\eqref{eq:scalar-component-moments}. Suppose that, for some fixed
$\tilde{C} \geq1$,
\begin{equation}\label{aux:primitive_to_show}
 \E\|\delta(X)\|^3\leq \tilde{C} b^3,\qquad
 a_0\geq b^2/\tilde{C},\qquad a_1\geq 1/\tilde{C}.
\end{equation}
Under \eqref{aux:primitive_to_show}, we have $\theta\in\cF_R$ for
some $R$ depending only on $K$ and $\tilde{C}$. To bound $m_0$, note that
$|Z_\infty|\leq4\sqrt{C_K}\|\delta(X)\|$ by \eqref{eq:scalar-ideal}.
Since $\E Z_\infty=\Delta$, the first two inequalities in
\eqref{aux:primitive_to_show} give
\[
 m_0\leq 8\E|Z_\infty|^3
 \leq C(K)\tilde{C} b^3
 \leq C(K)\tilde{C}^{5/2}a_0^{3/2}.
\]

For $m_1$ and $m_2$, we first show that the lower bound on $a_1$
also gives a lower bound on $a_2$. Fix $j\in\{1,2\}$. Recall
$\zeta_{jm}$ from Lemma~\ref{lem:scalar-variance} and $W_{jm},H_{j,12}$
from \eqref{aux:def_WH}. Write $\E_*=\E(\,\cdot\mid X,Y)$ and
$u=\E_*(W_{j1}\zeta_{j1})$. Since the two generated draws are i.i.d.\
given $(X,Y)$, we have
\begin{align*}
 \|u\|^2
 =\E_*\langle W_{j1}\zeta_{j1},W_{j2}\zeta_{j2}\rangle
 =\E_*(W_{j1}W_{j2}H_{j,12})
 \leq \E_*(W_{j1}^2)\{\E_*(H_{j,12}^2)\}^{1/2},
\end{align*}
where the inequality follows from Cauchy--Schwarz and
$\E_*(W_{j1}^2W_{j2}^2)=\{\E_*(W_{j1}^2)\}^2$.
By \eqref{aux:def_WH},
$\E_*(W_{j1}^2)=\langle\phi(Y)-\mu_j(X),u\rangle$.
Since $K$ is nonnegative and $K(y,y)\leq C_K$, we have
$\|\phi(y)-\mu_j(X)\|^2\leq 2C_K$ for every $y$. Thus
$\{\E_*(W_{j1}^2)\}^2\leq 2C_K\|u\|^2$, and by the preceding bound
on $\|u\|^2$, we have
\[
 \E_*(W_{j1}^2)\leq 2C_K\{\E_*(H_{j,12}^2)\}^{1/2}.
\]
Taking expectations and using \eqref{eq:second_moments} and
Cauchy--Schwarz, we obtain
\[
 a_1\leq 8C_K\sum_{j=1}^2\{\E H_{j,12}^2\}^{1/2}
 \leq 8C_K\left\{2\sum_{j=1}^2\E H_{j,12}^2\right\}^{1/2}
 =8C_K\sqrt{a_2}.
\]
Since $a_1\geq 1/\tilde{C}$, it follows that $a_2\geq(8C_K \tilde{C})^{-2}$.

Now, since $\|\phi(y)-\mu_j(X)\|^2\leq 2C_K$ for every $y$, this
bound applies both to $\phi(Y)-\mu_j(X)$ and to
$\zeta_{jm}=\phi(\widetilde Y_{jm})-\mu_j(X)$. Thus, by
\eqref{aux:def_WH} and Cauchy--Schwarz,
\[
 |W_{j1}|\leq\|\phi(Y)-\mu_j(X)\|\,\|\zeta_{j1}\|\leq 2C_K,
 \qquad
 |H_{j,12}|\leq\|\zeta_{j1}\|\,\|\zeta_{j2}\|\leq 2C_K.
\]
Thus, $m_1\leq C_K a_1/2$ and $m_2\leq C_K a_2$. The lower bounds
on $a_1$ and $a_2$ now give $m_\ell\leq R a_\ell^{3/2}$ for
$\ell=1,2$. Since $a_1>0$, the positivity condition in
\eqref{eq:scalar-class} also holds.

We next verify the conditions in \eqref{aux:primitive_to_show} for
two regression families. For the first condition, it suffices to show
that $\|\delta(X)\|\leq \tilde{C} b$ almost surely, since
$\E\|\delta(X)\|^2=b^2$. Due to
\eqref{eq:ideal},
\begin{equation}\label{app:eq:scalar-ideal-variance}
 a_0\geq 4\E\langle\phi(Y)-\mu_P(X),\delta(X)\rangle^2.
\end{equation}
To bound $a_1$, given $X$, draw $Y'\sim P(\cdot\mid X)$ independently
of $Y$ and the generated responses. For $j=1,2$, define
\begin{equation}\label{eq:scalar-primitive}
 D_j=K(Y,\widetilde Y_{j1})-K(Y,\widetilde Y_{j2})
    -K(Y',\widetilde Y_{j1})+K(Y',\widetilde Y_{j2}).
\end{equation}
By the definition of $\zeta_{jm}$,
$D_j=\langle\phi(Y)-\phi(Y'),\zeta_{j1}-\zeta_{j2}\rangle$.
Conditional on $(X,\widetilde Y_{j1},\widetilde Y_{j2})$, the second
argument is fixed and $Y,Y'$ are i.i.d.\ with law $P(\cdot\mid X)$.
Thus
\[
 \E D_j^2
 =2\E\langle\phi(Y)-\mu_P(X),\zeta_{j1}-\zeta_{j2}\rangle^2.
\]
Conditional on $(X,Y)$, $\zeta_{j1}$ and $\zeta_{j2}$ are i.i.d.\
with mean zero. Thus, when we expand the square, the cross term has
conditional mean zero and the two squared terms have the same
conditional expectation. In view of \eqref{app:eq:scalar-generation-covariance}, it follows that
\begin{equation}\label{app:eq:scalar-a-primitive}
 \E D_j^2=4\E\langle\phi(Y)-\mu_P(X),\zeta_{j1}\rangle^2, \quad \text{ and } \quad
  a_1\geq\sum_{j=1}^2\E D_j^2.
\end{equation}

In both examples below, $w(x)\in\R^d$ is a regressor vector with
$\|w(X)\|\leq L$ almost surely and
$\E\{w(X)w(X)^\top\}\succeq\lambda I_d$ for some $\lambda>0$.
We assume $\|\beta_j\|\leq B$ for $j=1,2$.

\smallskip
\noindent\textbf{Logistic regression.}
Take $K(y,y')=\ind\{y=y'\}$ on $\{0,1\}$ and let
$q_j(x)=s\{\beta_j^\top w(x)\}$ be the success probability under
$Q_j(\cdot\mid x)$, where $s(z)=(1+e^{-z})^{-1}$. Suppose the true
success probability $p(X)=\bP(Y=1\mid X)$ lies in
$[\varepsilon,1-\varepsilon]$ almost surely for some fixed
$0<\varepsilon<1/2$. Write $u=\beta_1-\beta_2$. Since
$\|\beta_j\|\leq B$ and $\|w(X)\|\leq L$, we have
$|\beta_j^\top w(X)|\leq BL$ for $j=1,2$. On $[-BL,BL]$, the
derivative $s'(z)=s(z)\{1-s(z)\}$ is bounded below by
$m:=s(BL)\{1-s(BL)\}$ and above by $1/4$. Thus the mean value
theorem gives
\[
 m|u^\top w(X)|\leq |q_1(X)-q_2(X)|\leq |u^\top w(X)|/4.
\]
With $g=\phi(1)-\phi(0)$, we have $\|g\|^2=2$ and
$\delta(X)=\{q_1(X)-q_2(X)\}g$. Hence
$b^2\geq 2m^2\lambda\|u\|^2$ and
$\|\delta(X)\|\leq\sqrt{2}L\|u\|/4$. Combining these inequalities
gives $\|\delta(X)\|\leq Lb/(4m\sqrt{\lambda})$, which proves the
first condition in \eqref{aux:primitive_to_show}.

To bound $a_0$ and $a_1$, note that
$\phi(Y)-\mu_P(X)=\{Y-p(X)\}g$ and
$\zeta_{j1}=\{\widetilde Y_{j1}-q_j(X)\}g$. Since $\|g\|^2=2$,
\eqref{app:eq:scalar-ideal-variance} and \eqref{app:eq:scalar-a-primitive}
give
\begin{align*}
 a_0&\geq 16\E_X\big[p(X)\{1-p(X)\}\{q_1(X)-q_2(X)\}^2\big],\\
 \E D_j^2&=16\E_X\big[p(X)\{1-p(X)\}q_j(X)\{1-q_j(X)\}\big].
\end{align*}
Recall that $b^2=2\E_X\{q_1(X)-q_2(X)\}^2$. Using
$p(X)\{1-p(X)\}\geq\varepsilon(1-\varepsilon)$,
$q_j(X)\{1-q_j(X)\}\geq m$ and \eqref{app:eq:scalar-a-primitive},
we obtain
\[
 a_0\geq8\varepsilon(1-\varepsilon)b^2,\quad \text{ and } \quad
 a_1\geq32\varepsilon(1-\varepsilon)m.
\]
This verifies the second and third conditions in
\eqref{aux:primitive_to_show}.

\smallskip
\noindent\textbf{Gaussian regression.}
Take $K(y,y')=\exp\{-(y-y')^2/(2\ell^2)\}$ and suppose that
$P(\cdot\mid x)=N(m_P(x),\sigma^2)$ and
$Q_j(\cdot\mid x)=N(\beta_j^\top w(x),\sigma^2)$, where
$\ell,\sigma>0$ are fixed and $|m_P(X)|\leq H$ almost surely for a
fixed $H\geq BL$. Put $d(x)=(\beta_1-\beta_2)^\top w(x)$,
$T^2=\ell^2+2\sigma^2$ and $c=\ell/T$. By integrating the kernel
against two independent normal draws, we have
\[
 \|\delta(X)\|^2=2c\{1-\exp[-d(X)^2/(2T^2)]\}.
\]
Since $|d(X)|\leq2H$,
\[
 (c/T^2)e^{-2H^2/T^2}d(X)^2
 \leq \|\delta(X)\|^2\leq(c/T^2)d(X)^2.
\]
Taking expectations in the lower bound gives
$b^2\geq(c/T^2)e^{-2H^2/T^2}\lambda\|\beta_1-\beta_2\|^2$.
Using the upper bound and $\|w(X)\|\leq L$, we obtain
$\|\delta(X)\|\leq Le^{H^2/T^2}b/\sqrt{\lambda}$. This verifies the
first condition of \eqref{aux:primitive_to_show} for the Gaussian
family.

We next bound $a_0$ using \eqref{app:eq:scalar-ideal-variance}. Let
$f_m(y)=\E_{U\sim N(m,\sigma^2)}K(y,U)$. Then
\[
 f_m(y)=\frac{\ell}{\sqrt{\ell^2+\sigma^2}}
         \exp\left\{-\frac{(y-m)^2}{2(\ell^2+\sigma^2)}\right\}.
\]
Given $X=x$, write $u=\beta_1^\top w(x)$ and $v=\beta_2^\top w(x)$.
Then $\langle\phi(Y),\delta(x)\rangle=f_u(Y)-f_v(Y)$ and $d(x)=u-v$.
To obtain a bound that also holds as $u-v\to0$, put
$g_{u,v}(y)=\int_0^1\dot f_{v+t(u-v)}(y)\,dt$,
where the dot denotes differentiation in the mean parameter. Thus
$f_u-f_v=(u-v)g_{u,v}$ and $g_{u,u}=\dot f_u$. Each $g_{u,v}$ is
continuous, is nonzero at some $y$, and tends to zero as $|y|\to\infty$.
It therefore has positive variance under any $N(m,\sigma^2)$. Also,
$g_{u,v}(y)$ is bounded and continuous in $(u,v,y)$, so by dominated
convergence this variance is continuous in $(m,u,v)$. Its minimum
$\kappa_0$ on $[-H,H]^3$ is positive. The conditional variance of
$\langle\phi(Y),\delta(x)\rangle$ given $X=x$ is thus at least
$\kappa_0 d(x)^2$. By \eqref{app:eq:scalar-ideal-variance},
$a_0\geq4\kappa_0\E_X d(X)^2\geq(4\kappa_0T^2/c)b^2$.

Finally, to bound $a_1$, consider $D_j$ in \eqref{eq:scalar-primitive}.
At $(Y,Y',\widetilde Y_{j1},\widetilde Y_{j2})=(0,1,0,1)$, the
kernel difference in \eqref{eq:scalar-primitive} equals
$2\{1-\exp[-1/(2\ell^2)]\}>0$. By continuity, it is positive on
a neighborhood of this point. Given $X=x$, the four independent
Gaussian draws assign positive probability to this neighborhood for
every pair of means $m_P(x),\beta_j^\top w(x)$. Thus
$\E(D_j^2\mid X=x)>0$. This expectation is continuous in the two
means by boundedness and continuity of $K$. Its minimum $\kappa_1$
on $[-H,H]^2$ is therefore positive, and
\eqref{app:eq:scalar-a-primitive} gives $a_1\geq2\kappa_1$.

This verifies the second and third conditions in
\eqref{aux:primitive_to_show}. Hence $\theta\in\cF_R$ for a common
$R$ depending only on $B,L,\lambda,H,\ell$ and $\sigma$.

\subsection{Adaptive minimax lower bounds}
\label{app:scalar-binary-lower}
Recall that $P_X$ is nonatomic, and fix $y_0,y_1\in\cY$ such that
\begin{equation}
    \label{aux:g_kappa}
    g=\phi(y_1)-\phi(y_0),\quad \text{ and } \quad
    \kappa:=\|g\|^2>0.
\end{equation}
We first verify the nesting of the classes in
\eqref{eq:scalar-alternatives}. Since $b_\theta^2\leq4C_K\leq R$,
the class at $\gamma=0$ contains every $\theta\in\cF_R$ with
$\Delta_\theta\geq r$. For $0<\Delta_\theta<1$, increasing $\gamma$
tightens the bound $b_\theta^2\leq R\Delta_\theta^\gamma$.
For $\Delta_\theta\geq1$, the bound holds for every $\gamma$.
Thus, for every $r>0$ and $0\leq\gamma_1<\gamma_2\leq1$,
$\cF_{1,R}^{(\gamma_2)}(r)
\subseteq \cF_{1,R}^{(\gamma_1)}(r)$.

We prove the lower bound in Theorem~\ref{thm:scalar-minimax-correct-main} using the two binary constructions described in
Remark~\ref{remark:lowerbound}. For the generation term
$(nM)^{-1/2}$, we consider the problem of determining which of
the two generators has the true conditional law
(Theorem~\ref{thm:scalar-lower-binary}). For the evaluation term
$n^{-1/(2-\gamma)}$, we keep both generator laws fixed and vary
the true law so that the risks are equal under the null and differ
by $r$ under the alternative (Lemma~\ref{lem:scalar-fixed-generators}).

\begin{theorem}[Finite-sample adaptive lower bound]
\label{thm:scalar-lower-binary}
Let $R\geq3/2$, $n,M\geq2$, $\cQ=2nM$, and
$(\pi,\varphi)\in\mathcal A_{n,\cQ}$. Define
\[
\begin{split}
 s_0&=\sup\{\E_\theta^\pi\varphi:\theta\in\cF_{0,R},\
              P=Q_j\ \ P_X\text{-a.e. for some }j\in\{1,2\}\},\\
 \mathcal G_R(r)&=\{\theta\in\cF_R:P=Q_1\ \ P_X\text{-a.e.},\
                              \Delta_\theta=r\}.
\end{split}
\]
For $0<r\leq\kappa/4$, write
\begin{equation}\label{eq:scalar-correct-information}
 D_{n,\cQ}(r)=\min\left\{\frac{8nr}{3\kappa},\,
                             \frac{16\cQ r^2}{3\kappa^2}\right\}.
\end{equation}
Then
\begin{equation}\label{eq:scalar-correct-power-bound}
 \inf_{\theta\in\mathcal G_R(r)}\E_\theta^\pi\varphi
 \leq s_0+\sqrt{D_{n,\cQ}(r)/2}.
\end{equation}
If $s_0<1$, the type II error also satisfies
\begin{equation}\label{eq:scalar-correct-error-bound}
 \sup_{\theta\in\mathcal G_R(r)}\E_\theta^\pi(1-\varphi)
 \geq\exp\left\{-\frac{D_{n,\cQ}(r)+\log2}{1-s_0}\right\}.
\end{equation}
\end{theorem}

\begin{proof}
\noindent\textbf{Step 1. Construction of the nulls and alternatives.}
Fix $0<r\leq\kappa/4$ and set $t=\sqrt{r/(4\kappa)}\leq1/4$. For
each $N\geq n$, since $P_X$ is non-atomic, there exists a measurable partition
$A_1,\ldots,A_N$ of $\cX$ with $P_X(A_i)=1/N$ for $i \in [N]$. Let $h(x)$ denote
the index of the region containing $x$. As in
Subsection~\ref{sec:scalar-minimax},  $\operatorname{Bernoulli}(p)$ denotes the law assigning probabilities $p$ and $1-p$ to $y_1$ and $y_0$,
respectively. For a sign vector $s\in\{-1,1\}^N$, define
\begin{equation}\label{app:eq:scalar-correct-family}
 Q_{1,s}(\cdot\mid x)=\operatorname{Bernoulli}(1/2+t s_{h(x)}),
 \qquad Q_{2,s}(\cdot\mid x)=\operatorname{Bernoulli}(1/2-t s_{h(x)}).
\end{equation}
Let $\theta_{+,s}=(Q_{1,s},Q_{1,s},Q_{2,s})$ be the alternative and
$\theta_{-,s}=(Q_{2,s},Q_{1,s},Q_{2,s})$ the null.
Then, under both $\theta_{+,s}$ and $\theta_{-,s}$, we have
\begin{align*}
    \mu_1(x) = \phi(y_0)+(1/2+t s_{h(x)})g, \quad \text{ and } \quad \mu_2(x) = \phi(y_0)+(1/2-t s_{h(x)})g,
\end{align*}
which implies that $\delta(x)=2ts_{h(x)}g$ and $b^2=4\kappa t^2=r$. In addition,
$\Delta_{\theta_{\pm,s}}=\pm r$ by \eqref{eq:target}.

We next check the moment conditions in \eqref{eq:scalar-class}
for both $\theta_{+,s}$ and $\theta_{-,s}$.
Given $X$, write $q_j=Q_{j,s}(\{y_1\}\mid X)$, $A=\ind\{Y=y_1\}$,
and $\widetilde A_{jm}=\ind\{\widetilde Y_{jm}=y_1\}$. The two
probabilities satisfy $q_1+q_2=1$ and $q_1q_2=w:=1/4-t^2$.
By \eqref{eq:scalar-ideal} and \eqref{aux:def_WH},
\[
\begin{split}
 &Z_\infty=4\kappa t s_{h(X)}(A-1/2),\qquad
 W_{jm}=\kappa(A-q_j)(\widetilde A_{jm}-q_j),\\
& H_{j,12}=\kappa(\widetilde A_{j1}-q_j)(\widetilde A_{j2}-q_j).
\end{split}
\]
Under $\theta_{\pm,s}$, $\E(Z_\infty\mid X)=\pm r$. Also, for either
value of $A$, we have $\sum_j(A-q_j)^2=q_1^2+q_2^2=1-2w$. By
conditional independence of the observed and generated responses given
$X$, and the definitions in \eqref{eq:second_moments}, we have
\begin{equation}\label{eq:scalar-correct-coefficients}
 a_0=4\kappa b^2w,\qquad
 a_1=4\kappa^2w(1-2w),\qquad a_2=4\kappa^2w^2 .
\end{equation}
For the third moments, $\sum_j|A-q_j|^3=q_1^3+q_2^3=1-3w$.
Then by \eqref{eq:scalar-component-moments}, we
obtain
\[
 \frac{m_0}{a_0^{3/2}}=\frac{1-2w}{\sqrt w},\qquad
 \frac{m_1}{a_1^{3/2}}=\frac{1-3w}{8\sqrt{w(1-2w)}},\qquad
 \frac{m_2}{a_2^{3/2}}=\frac{(1-2w)^2}{4w}.
\]
Since $3/16\leq w<1/4$, the first ratio is at most
$5/(2\sqrt3)<3/2$, and each of the other two is less than one.
Also $a_1>0$. Hence $\theta_{+,s}\in\mathcal G_R(r)$ and
$\theta_{-,s}$ belongs to the class defining $s_0$.

\smallskip\noindent\textbf{Step 2. Divergence between the mixtures.}
Recall the query history $H_{\cQ}$ from
Subsection~\ref{sec:scalar-minimax}. Under each hypothesis, draw the
sign vector uniformly and keep it fixed for all observations and
queries. The resulting mixture laws of $H_{\cQ}$ are
\begin{equation}\label{eq:scalar-mixture-laws}
 \overline{\bP}_\pm^\pi=2^{-N}\sum_{s\in\{-1,1\}^N}\bP_{\theta_{\pm,s}}^\pi .
\end{equation}
Let $D_N$ denote the Kullback--Leibler divergence between the two mixture laws, that is,
\[
 D_N:=\operatorname{KL}(\overline{\bP}_-^\pi\Vert\overline{\bP}_+^\pi)
 =\int \log\!\left(\frac{d\overline{\bP}_-^\pi}{d\overline{\bP}_+^\pi}\right)
 \,d\overline{\bP}_-^\pi.
\]
We show that
$\limsup_{N\to\infty}D_N\leq D_{n,\cQ}(r)$. Let $\mathcal C_N$
be the event that $X_1,\ldots,X_n$ occupy distinct regions. Each pair
of covariates falls in the same region with probability $1/N$ under
either mixture. Thus $e_N:=\bP(\mathcal C_N^c)\leq\binom n2/N$.

For $B\in\{\mathcal C_N,\mathcal C_N^c\}$, define
\begin{equation}
    \label{aux:D_N_B_def}
 D_N(B):=\operatorname{KL}\bigl(
 \overline{\bP}_-^\pi(\cdot\mid B)\,\Vert\,
 \overline{\bP}_+^\pi(\cdot\mid B)\bigr),
 \qquad
 \overline{\bP}_\pm^\pi(A\mid B)
 :=\frac{\overline{\bP}_\pm^\pi(A\cap B)}
         {\overline{\bP}_\pm^\pi(B)}
\end{equation}
for every event $A\in\sigma(H_{\cQ})$. By Lemma~\ref{lem:scalar-evaluation-kl} below, the divergence
conditional on $\mathcal C_N$ or $\mathcal C_N^c$ is at most
$(32/3)nt^2$. Conditional on $\mathcal C_N$,
Lemma~\ref{lem:scalar-generation-kl} also bounds it by
$(256/3)\cQ t^4$. Since $\mathcal C_N$ is determined by $H_{\cQ}$, the divergence
between the two joint laws of $(\ind\{\mathcal C_N\},H_{\cQ})$
equals $D_N$.  Since $\mathcal C_N$ has the same probability
under both mixtures, the chain rule for relative entropy \citep[Theorem~2.15]{polyanskiywu2025} gives
\[
 D_N\leq (1-e_N)\min\{(32/3)nt^2,\; (256/3)\cQ t^4\}+e_N (32/3)nt^2.
\]
For fixed $n,\cQ,r$, we have $e_N\to0$ as $N\to\infty$. Since $t^2=r/(4\kappa)$,
$\limsup_{N\to\infty}D_N\leq D_{n,\cQ}(r)$.

\smallskip\noindent\textbf{Step 3. Power and type II error.}
Let $a_N=\E_{\overline{\bP}_-^\pi}\varphi$ and
$\beta_N=\E_{\overline{\bP}_+^\pi}(1-\varphi)$. By Step 1, every
null in the mixture belongs to the class defining $s_0$, so
$a_N\leq s_0$. Since $0\leq\varphi\leq1$, by Pinsker's inequality \citep[Exercise~8.2(b)]{samworthshah2026}, we have
\[
 \inf_{\theta\in\mathcal G_R(r)}\E_\theta^\pi\varphi
 \leq 1-\beta_N
 \leq a_N+\sqrt{D_N/2}.
\]
where the first inequality holds since $1-\beta_N$ is the average power
over the alternatives in the mixture. Taking $N\to\infty$ and using
Step 2, we prove \eqref{eq:scalar-correct-power-bound}.

For \eqref{eq:scalar-correct-error-bound}, suppose $s_0<1$ and let $U$ be independent of $H_{\cQ}$ and uniform on $[0,1]$. The decision $\ind\{U<\varphi(H_{\cQ})\}$
has rejection probabilities $a_N$ and $1-\beta_N$ under the two
mixtures. Since $U$ is independent of $H_{\cQ}$ and has the same law under both
mixtures, the KL divergence between the two laws of $(H_{\cQ},U)$
equals $D_N$. Applying the data-processing inequality
\citep[Lemma~8.10]{samworthshah2026} to the map
$(h,u)\mapsto\ind\{u<\varphi(h)\}$ shows that the KL divergence
between the two laws of the rejection decision is at most $D_N$, and thus
\[
\begin{split}
 D_N\geq a_N\log\frac{a_N}{1-\beta_N}
             +(1-a_N)\log\frac{1-a_N}{\beta_N}
    \geq(1-a_N)\log(1/\beta_N)-\log2,
\end{split}
\]
where a term with zero numerator in the binary divergence is taken
to be zero, and the second inequality uses the upper bound $\log 2$
on binary entropy. Since $a_N\leq s_0<1$, we have
$\beta_N\geq\exp\{-(D_N+\log2)/(1-s_0)\}$. The supremum of the
type II error over $\mathcal G_R(r)$ is at least $\beta_N$ for every
$N$. By the bound on $\limsup_N D_N$ in Step 2, we prove  \eqref{eq:scalar-correct-error-bound}.
\end{proof}

\begin{lemma}[KL bound from observed responses]\label{lem:scalar-evaluation-kl}
Consider the mixtures in \eqref{eq:scalar-mixture-laws}, with
$0<t\leq1/4$. For any admissible $\pi$ and any event
$\mathcal B\in\sigma(X_1,\ldots,X_n)$ of positive probability,
\[
 \operatorname{KL}\{\overline{\bP}_-^\pi(\cdot\mid\mathcal B)
                 \Vert\overline{\bP}_+^\pi(\cdot\mid\mathcal B)\}
 \leq nd(t)\leq (32/3)nt^2,
\]
where $d(t)=2t\log\{(1+2t)/(1-2t)\}$, and we recall the definitions in \eqref{aux:D_N_B_def}.
\end{lemma}
\begin{proof}
First, we include the sign vector $S$ in the history. Its joint law
with $H_{\cQ}$ is
\begin{equation}
 \widetilde{\bP}_\pm^\pi(S=s,H_{\cQ}\in B)
   =2^{-N}\bP_{\theta_{\pm,s}}^\pi(H_{\cQ}\in B).
\end{equation}
Recall from Section \ref{sec:scalar-minimax} that $U_q$ is the response returned by generator $J_q$ at covariate $Z_q$ on query $q$.
Define
\begin{equation}
    \label{aux:B_C}
    \begin{split}
    &B_i=2\ind\{Y_i=y_1\}-1,\quad C_q=2\ind\{U_q=y_1\}-1, \quad \epsilon_1=1, \quad \epsilon_2=-1\\
    &X^n=(X_1,\ldots,X_n), \quad Y^n=(Y_1,\ldots,Y_n),
        \end{split}
\end{equation}
Given $X^n=x^n$ and the strategy's independent randomization $V_0=v$,
the joint mass of $(S,B_1,\ldots,B_n,C_1,\ldots,C_m)$ at
$(s,b^n,c^m)$ after $m$ queries is
\begin{equation}\label{eq:scalar-correct-likelihood}
 f_{\pm,m}(s,b^n,c^m\mid x^n,v)
 =2^{-N}\prod_{i=1}^n(1/2\pm t s_{h(x_i)}b_i)
          \prod_{q=1}^m(1/2+t\epsilon_{j_q}s_{h(z_q)}c_q).
\end{equation}
Evaluate both masses at the same $(s,b^n,c^{\cQ},x^n,v)$. At query
$q$, the common values $(x^n,v,b^n,c^{q-1})$ determine the same
history $H_{q-1}$ and hence the same action
$(j_q,z_q)=\pi_q(H_{q-1})$. Given $S=s$ and this action, the
generated response has the same law under both hypotheses.
The query factors therefore cancel, and we have
\[
 \frac{f_{-,\cQ}(s,b^n,c^{\cQ}\mid x^n,v)}
      {f_{+,\cQ}(s,b^n,c^{\cQ}\mid x^n,v)}
 =\prod_{i=1}^n
   \frac{1/2-t s_{h(x_i)}b_i}{1/2+t s_{h(x_i)}b_i}.
\]

Given $(S,X^n,V_0)$, the success probabilities for $Y_i$ under the
two hypotheses are $1/2-t$ and $1/2+t$, with their order determined
by $S_{h(X_i)}$. In either order, the divergence between these
Bernoulli laws is $2t\log\{(1+2t)/(1-2t)\}=d(t)$. Thus the
conditional expectation of the log likelihood ratio under the null
is $nd(t)$. Since $\mathcal B\in\sigma(X^n)$ and $(S,X^n,V_0)$
has the same law under both hypotheses, we have
$ \operatorname{KL}(
   \widetilde{\bP}_-^\pi(\cdot\mid\mathcal B)
   \Vert\widetilde{\bP}_+^\pi(\cdot\mid\mathcal B))
 =nd(t)$.

The projection $(s,h)\mapsto h$ sends
$\widetilde{\bP}_\pm^\pi(\cdot\mid\mathcal B)$ to
$\overline{\bP}_\pm^\pi(\cdot\mid\mathcal B)$. Applying the
data-processing inequality \citep[Lemma~8.10]{samworthshah2026}
to this projection gives
\[
 \operatorname{KL}\bigl(
   \overline{\bP}_-^\pi(\cdot\mid\mathcal B)
   \Vert\overline{\bP}_+^\pi(\cdot\mid\mathcal B)\bigr)
 \leq
 \operatorname{KL}\bigl(
   \widetilde{\bP}_-^\pi(\cdot\mid\mathcal B)
   \Vert\widetilde{\bP}_+^\pi(\cdot\mid\mathcal B)\bigr)
 =nd(t).
\]
Finally, for $t\leq1/4$,
\begin{equation}
 d(t)=2t\int_0^{2t}\frac{2}{1-u^2}\,du
 \leq\frac{8t^2}{1-4t^2}\leq\frac{32}{3}t^2.
\end{equation}
\end{proof}

\begin{lemma}[KL bound from generated responses]\label{lem:scalar-generation-kl}
Let $\mathcal C_N$ be the event that the evaluation covariates
occupy distinct regions in \eqref{app:eq:scalar-correct-family}.
For $N\geq n$, $0<t\leq1/4$ and any admissible strategy $\pi$,
\begin{equation}\label{eq:scalar-correct-generation-kl}
 \operatorname{KL}\{\overline{\bP}_-^\pi(\cdot\mid\mathcal C_N)
         \Vert\overline{\bP}_+^\pi(\cdot\mid\mathcal C_N)\}
 \leq (256/3)\cQ t^4 .
\end{equation}
\end{lemma}
\begin{proof}
On $\mathcal C_N$, $h(X_i) \neq h(X_j)$ for $i \neq j$, that is, each observed response depends on a different sign. Recall the definitions  in \eqref{aux:B_C}. Due to \eqref{eq:scalar-correct-likelihood} at $m=0$, given $X^n$,  $B_1,\ldots,B_n$ are independent and uniform on
$\{-1,1\}$. Thus $H_0=(X^n,Y^n,V_0)$ has the same
conditional law under both mixtures $\overline{\bP}_{\pm}^\pi$.

It remains to bound the conditional divergence for each query. Recall the definition of $(j_q,z_q)$ following \eqref{eq:scalar-correct-likelihood}. Fix $m\in\{0,\ldots,\cQ-1\}$ and consider the history $H_m$ after
$m$ queries, on the event $\mathcal C_N$. For region $h \in [N]$ and  $a\in\{-1,1\}$,  define
\[
 w_h(a)=\prod_{\substack{q\leq m\\h(z_q)=h}}
                (1/2+t\epsilon_{j_q}a c_q),\qquad
 u_h=\frac{w_h(1)-w_h(-1)}{w_h(1)+w_h(-1)},
\]
where the convention is that an empty product equals one. Grouping the factors in \eqref{eq:scalar-correct-likelihood} by region gives
\[
 f_{\pm,m}(s,b^n,c^m\mid x^n,v)
 =2^{-N}\prod_{k=1}^N
 \left[
   w_k(s_k)\prod_{i \in [n]:\,x_i\in A_k}
   \bigl(1/2\pm t s_k b_i\bigr)
 \right].
\]
On $\mathcal C_N$, the product over $i$ equals one if $A_k$ contains
no \textit{evaluation} covariate and equals $1/2\pm t s_k b_i$ if $x_i$ is
the unique \textit{evaluation} covariate in $A_k$.

We work under the joint laws $\widetilde{\bP}_\pm^\pi(\cdot\mid\mathcal C_N)$
of the signs and the history. Let
\[
 L_{h,\pm}(a):=w_h(a)\prod_{i:\,X_i\in A_h}(1/2\pm taB_i), \qquad a \in \{-1,1\}.
\]
Since $\mathcal C_N$ is determined by $H_m$, due to the preceding
factorization, we have
\[
 m_{h,\pm}
 :=\E_{\widetilde{\bP}_\pm^\pi(\cdot\mid\mathcal C_N)}[S_h\mid H_m]
 =\frac{L_{h,\pm}(1)-L_{h,\pm}(-1)}
        {L_{h,\pm}(1)+L_{h,\pm}(-1)}.
\]
If $A_h$ contains no evaluation covariate, then $L_{h,\pm}(a)=w_h(a)$
and $m_{h,+}=m_{h,-}=u_h$. Otherwise, let $b = 2\ind\{Y_i=y_1\}-1$, where $Y_i$ is the unique observed response whose covariate $X_i$ is in $A_h$. Since
$L_{h,\pm}(a)=w_h(a)(1/2\pm tab)$, $|u_h| \leq 1$ and $t \leq 1/4$, we have
\[
 m_{h,\pm}=\frac{u_h\pm2tb}{1\pm2tbu_h},\quad \text{ and thus } \;\;
 |m_{h,+}-m_{h,-}|
 =\frac{4t(1-u_h^2)}{1-4t^2u_h^2}\leq4t.
\]
Let $(j,z)=\pi_{m+1}(H_m)$ be the generator index and covariate selected for query $m+1$. Given $H_m$, the probability that $U_{m+1}=y_1$ under each mixture is
$p_\pm=1/2+t\epsilon_j m_{h(z),\pm}$.  In either
case, $|p_+-p_-|\leq4t^2$ and $p_\pm\in[1/4,3/4]$. By
$\log x\leq x-1$,
\[
 \operatorname{KL}\{\operatorname{Bernoulli}(p)
              \Vert\operatorname{Bernoulli}(q)\}
 \leq\frac{(p-q)^2}{q(1-q)} .
\]
Since $p_\pm(1-p_\pm)\geq3/16$, the conditional divergence is at
most $(256/3)t^4$ in either direction.

Thus,
for $0\leq m<\cQ$, let $K_{m,\pm}(\cdot\mid H_m)$ denote the
conditional law of $(A_{m+1},U_{m+1})$ given $H_m$ under $\overline{\bP}_\pm^\pi(\cdot\mid\mathcal C_N)$.
Since $A_{m+1}=\pi_{m+1}(H_m)$ is fixed given $H_m$, only the
response contributes to the conditional divergence. Thus, $\overline{\bP}_{-}^\pi(\cdot\mid\mathcal C_N)$-almost surely,
\[
 \operatorname{KL}\{K_{m,-}(\cdot\mid H_m)\Vert K_{m,+}(\cdot\mid H_m)\}
 =\operatorname{KL}\{\operatorname{Bernoulli}(p_-)
                \Vert\operatorname{Bernoulli}(p_+)\}
 \leq (256/3)t^4.
\]
Since $H_0$ has the same law under $\overline{\bP}_-^\pi(\cdot\mid\mathcal C_N)$ and $\overline{\bP}_+^\pi(\cdot\mid\mathcal C_N)$, by the chain rule
\citep[Theorem~2.16(c)]{polyanskiywu2025}, we have
\[
 \operatorname{KL}(\overline{\bP}_-^\pi(\cdot\mid\mathcal C_N) \Vert \overline{\bP}_+^\pi(\cdot\mid\mathcal C_N))
 =\sum_{m=0}^{\cQ-1}\E_{\overline{\bP}_-^\pi(\cdot\mid\mathcal C_N)}\!\left[
   \operatorname{KL}\{K_{m,-}(\cdot\mid H_m)\Vert K_{m,+}(\cdot\mid H_m)\}
 \right],
\]
which proves \eqref{eq:scalar-correct-generation-kl} in view of the preceding bound.
\end{proof}

Theorem~\ref{thm:scalar-lower-binary} gives the generation bound
using a construction in which one generator has the true conditional
law. We now keep both generator laws fixed and vary the true law
to obtain the evaluation bound for each $\gamma$.

\begin{lemma}[Binary comparison with fixed generators]
\label{lem:scalar-fixed-generators}
Let $0\leq\gamma\leq1$, $R\geq\max\{3/2,4C_K\}$ and
$0<r\leq\min\{1,\kappa/4,\kappa^2/16\}$. There exist
$\theta_0\in\cF_{0,R}$ and $\theta_1\in\cF_{1,R}^{(\gamma)}(r)$
with the same two generator laws at every covariate and with risk
gaps $\Delta_{\theta_0}=0$ and $\Delta_{\theta_1}=r$. For every
$n,M\geq2$ and every admissible query strategy $\pi$ with
$\cQ=2nM$,
\[
 \operatorname{KL}(\bP_{\theta_0}^{\pi}\Vert\bP_{\theta_1}^{\pi})
 \leq (4/\kappa^2)nr^{2-\gamma}.
\]
\end{lemma}
\begin{proof}
Set $h=r^{\gamma/2}/2$. At each covariate $x$, take the true law
$P(\cdot\mid x)$ and both generator laws to be supported on
$\{y_0,y_1\}$. Write $p=P(\{y_1\}\mid x)$ and set
\[
 Q_1(\{y_1\}\mid x)=q_1:=\frac{1-h}{2},\qquad
 Q_2(\{y_1\}\mid x)=q_2:=\frac{1+h}{2}.
\]
All three success probabilities are constant in $x$. Since
$\mu_P(x)-\mu_j(x)=(p-q_j)g$ with $g$ as in \eqref{aux:g_kappa},
the risk of generator $j$ is $d_j=\kappa(p-q_j)^2$. The risk gap is
\[
 \Delta=d_2-d_1
 =\kappa\{(p-q_2)^2-(p-q_1)^2\}=2\kappa h(1/2-p).
\]

Under $\theta_0$, take $p_0=1/2$, so the two risks are equal.
Under $\theta_1$, take $p_1=1/2-r/(2\kappa h)$, which gives
$\Delta_{\theta_1}=r$. All four probabilities lie in $[1/4,3/4]$
since $h\leq1/2$ and
$r/(\kappa h)=2r^{1-\gamma/2}/\kappa\leq2\sqrt r/\kappa\leq1/2$.
The squared ECMMD between the generators is
$b^2=\kappa h^2=(\kappa/4)r^\gamma$. Since $\kappa\leq4C_K\leq R$,
the alternative satisfies $b^2\leq Rr^\gamma$.

We next verify the moment conditions in \eqref{eq:scalar-class}
for both laws. Write $A=\ind\{Y=y_1\}$ and $v=p(1-p)$, where
$p=p_0$ or $p=p_1$. By \eqref{eq:scalar-ideal}, the ideal contrast
is $Z_\infty=2\kappa h(1/2-A)$, so $Z_\infty-\Delta=-2\kappa h(A-p)$.
Since $\E(A-p)^2=v$ and $\E|A-p|^3=v(1-2v)$,
\[
 a_0=4\kappa^2h^2v,\qquad
 \frac{m_0}{a_0^{3/2}}=\frac{1-2v}{\sqrt v}.
\]
For the generated responses, put $w=q_1q_2$. Since $q_1+q_2=1$,
each generator has Bernoulli variance $w$ and third absolute
centered moment $w(1-2w)$. For either value of $A$, the numbers
$|A-q_1|$ and $|A-q_2|$ equal $q_1$ and $q_2$ in some order. Thus
\[
 \sum_{j=1}^2(A-q_j)^2=1-2w,\qquad
 \sum_{j=1}^2|A-q_j|^3=1-3w.
\]
Using the binary expressions for $W_{jm}$ and $H_{j,12}$ in
Step~1 of the proof of Theorem~\ref{thm:scalar-lower-binary},
we substitute these identities into \eqref{eq:second_moments}
and \eqref{eq:scalar-component-moments} to obtain
\[
\begin{aligned}
 a_1&=4\kappa^2w(1-2w), &m_1&=\kappa^3w(1-2w)(1-3w),\\
 a_2&=4\kappa^2w^2,     &m_2&=2\kappa^3w^2(1-2w)^2.
\end{aligned}
\]
Here $v,w\in[3/16,1/4]$. Thus $m_0/a_0^{3/2}\leq5/(2\sqrt3)<3/2$.
The bounds following \eqref{eq:scalar-correct-coefficients} give
$m_j/a_j^{3/2}<1$ for $j=1,2$. Since $a_0>0$ and $R\geq3/2$, the two laws belong to $\cF_R$. The risk calculations above then give $\theta_0\in\cF_{0,R}$ and $\theta_1\in\cF_{1,R}^{(\gamma)}(r)$.

It remains to compare the laws of the full query history under
$\theta_0$ and $\theta_1$. Fix an admissible query strategy $\pi$.
The evaluation covariates and the independent randomization $V_0$
have the same law under both hypotheses. Given the same history,
$\pi$ chooses the same generator and covariate under either law.
The conditional distribution of the next generated response also
agrees because $Q_1$ and $Q_2$ are the same under both hypotheses.
Hence each query contributes zero conditional KL divergence.

The $n$ observed responses are independent and have success
probability $p_0$ or $p_1$ at every covariate. By the chain rule
for relative entropy \citep[Theorem~2.16(c)]{polyanskiywu2025},
\[
\begin{aligned}
 \operatorname{KL}(\bP_{\theta_0}^{\pi}\Vert\bP_{\theta_1}^{\pi})
 &=n\operatorname{KL}\{\operatorname{Bernoulli}(p_0)
                  \Vert\operatorname{Bernoulli}(p_1)\}\\
 &=\frac n2\log\frac{1/2}{p_1}
   +\frac n2\log\frac{1/2}{1-p_1}
 =-\frac n2\log\!\left(1-\frac{r^2}{\kappa^2h^2}\right).
\end{aligned}
\]
The last two equalities use $p_0=1/2$ and
$p_1=1/2-r/(2\kappa h)$. Since $r/(\kappa h)\leq1/2$ and
$-\log(1-u)\leq2u$ for $0\leq u\leq1/4$, we obtain
\[
 \operatorname{KL}(\bP_{\theta_0}^{\pi}\Vert\bP_{\theta_1}^{\pi})
 \leq \frac{nr^2}{\kappa^2h^2}
 =\frac{4}{\kappa^2}nr^{2-\gamma},
\]
where the last equality uses $h=r^{\gamma/2}/2$.
\end{proof}

\begin{proof}[Proof of the lower bound in
Theorem~\ref{thm:scalar-minimax-correct-main}]
Fix $0\leq\gamma\leq1$, a procedure $(\pi,\varphi)\in
\mathcal A_{n,\cQ}$ with $\cQ=2nM$, and
$0<r\leq\min\{1,\kappa/4,\kappa^2/16\}$. Write
\[
 s=\sup_{\theta\in\cF_{0,R}}\E_\theta^\pi\varphi,\qquad
 e=\sup_{\theta\in\cF_{1,R}^{(\gamma)}(r)}\E_\theta^\pi(1-\varphi).
\]
For the two laws in Lemma~\ref{lem:scalar-fixed-generators},
the null rejection probability is at most $s$ and the alternative
type II error is at most $e$. The lemma bounds the divergence by
$D=(4/\kappa^2)nr^{2-\gamma}$. By Pinsker's inequality
\citep[Theorem~7.10]{polyanskiywu2025}, $1-e\leq s+\sqrt{D/2}$.
Applying data processing to the randomized rejection decision,
as in Step~3 of the proof of Theorem~\ref{thm:scalar-lower-binary},
gives $e\geq\exp\{-(D+\log2)/(1-s)\}$ for $s<1$.

For the generation bound, every $\theta\in\mathcal G_R(r)$ in
Theorem~\ref{thm:scalar-lower-binary} satisfies $b_\theta^2=
\Delta_\theta=r$. Since $r\leq1$ and $R\geq1$, we have
$r\leq Rr^\gamma$ and hence
$\mathcal G_R(r)\subseteq\cF_{1,R}^{(\gamma)}(r)$. The size $s_0$
in that theorem is at most $s$. By \eqref{eq:scalar-correct-information},
$D_{n,\cQ}(r)\leq32nMr^2/(3\kappa^2)$. Thus
\eqref{eq:scalar-correct-power-bound} and
\eqref{eq:scalar-correct-error-bound} give the same bounds on
$1-e$ and $e$ with $D=32nMr^2/(3\kappa^2)$.

Both constructions bound the same worst-case errors, so we may take
$D=\min\{(4/\kappa^2)nr^{2-\gamma},\,32nMr^2/(3\kappa^2)\}$
in the bounds
\begin{equation}\label{eq:scalar-minimax-testing-errors}
1-e\leq s+\sqrt{D/2},\qquad
e\geq\exp\{-(D+\log2)/(1-s)\}\quad(s<1).
\end{equation}

We apply these inequalities with $r=r_n\to0$ and $M=M_n$.
For all sufficiently large $n$, $r_n$ satisfies the restriction
above. Write $s_n,e_n,D_n$ for the resulting quantities and let
$u_n=r_n/\rho_{n,M}^{(\gamma)}$. By the level assumption,
$\limsup_{n\to\infty}s_n\leq\alpha$.

By \eqref{eq:scalar-rate},
\[
u_n=\min\bigl\{(nr_n^{2-\gamma})^{1/(2-\gamma)},\,
(nMr_n^2)^{1/2}\bigr\}.
\]
If $u_n\to0$, then $\min\{nr_n^{2-\gamma},nMr_n^2\}\to0$,
since both powers in the display are fixed and positive. Hence
$D_n\to0$, and the first inequality in
\eqref{eq:scalar-minimax-testing-errors} gives
\[
\limsup_{n\to\infty}\inf_{\theta\in\cF_{1,R}^{(\gamma)}(r_n)}
\E_\theta^{\pi_{n,\cQ}}\varphi_{n,\cQ}
=\limsup_{n\to\infty}(1-e_n)\leq\alpha.
\]

For the second assertion, suppose the procedure is uniformly
consistent, so $e_n\to0$. Since $\limsup_{n\to\infty}s_n\leq
\alpha<1$, the second inequality in
\eqref{eq:scalar-minimax-testing-errors} gives, for all
sufficiently large $n$,
$D_n\geq(1-s_n)\log(1/e_n)-\log2$.
The right-hand side tends to infinity. By the definition of $D_n$,
both $nr_n^{2-\gamma}$ and $nMr_n^2$ must therefore tend to
infinity. The display for $u_n$ now gives
$r_n/\rho_{n,M}^{(\gamma)}\to\infty$, as required.
\end{proof}

We turn to the paired test in the converse part of
Theorem~\ref{thm:scalar-minimax-correct-main}. It uses exactly
$\cQ=2nM$ queries and is admissible. By \eqref{eq:scalar-class}
and \eqref{eq:scalar-explicit-moment}, $\beta_{3,M}\leq CR$
uniformly over $\cF_R$ and $M\geq2$. Theorem~\ref{thm:scalar-size} therefore gives uniform asymptotic level at most $\alpha$ over $\cF_{0,R}$. It remains to show that the paired test attains the separation rate on each alternative class $\cF_{1,R}^{(\gamma)}$.

\begin{theorem}[Uniform power]\label{thm:scalar-upper}
Fix the kernel $K$, the constant $R\geq1$ in \eqref{eq:scalar-class}, $0\leq\gamma\leq1$ and $0<\alpha<1$.
For every $\beta\in(0,1-\alpha)$ there exists a constant
$\tilde C=\tilde C(K,R,\alpha,\beta)$ such that, for any
deterministic sequence $M=M_n\geq2$,
\[
\bP_\theta(\psi_{n,M}=1)\geq 1-\beta-CR/\sqrt n
\quad\text{for every }\theta\in\cF_{1,R}^{(\gamma)}
(\tilde C\rho_{n,M}^{(\gamma)}),
\]
where $C$ is a universal constant. If
$r_n/\rho_{n,M}^{(\gamma)}\to\infty$, the type II error tends
to zero uniformly over $\cF_{1,R}^{(\gamma)}(r_n)$.
\end{theorem}
\begin{proof}
Fix $r>0$ and $\theta\in\cF_{1,R}^{(\gamma)}(r)$. By
\eqref{eq:scalar-alternatives}, $\Delta\geq r$ and
$b^2\leq R\Delta^\gamma$. Thus \eqref{eq:scalar-signal-lower}
applies with $A=R$. Both terms in that bound increase with
$\Delta$, so
\[
\vartheta_{n,M}\geq c(K,R)
\min\{\sqrt{nr^{2-\gamma}},\,\sqrt{nM}\,r\}.
\]
The constant depends only on $K$ and $R$. Also, $\theta\in\cF_R$
gives $m_\ell\leq R a_\ell^{3/2}$ for $\ell=0,1,2$.
By \eqref{eq:scalar-explicit-moment}, $\beta_{3,M}\leq CR$
uniformly over the class and over $M\geq2$.
Substituting these two bounds in \eqref{app:eq:scalar-power-lower},
with $z=z_{1-\alpha}$, gives
\[
\bP_\theta(\psi_{n,M}=0)
\leq \Phi\!\left(z+|z|/2-c(K,R)
\min\{\sqrt{nr^{2-\gamma}},\,\sqrt{nM}\,r\}\right)
+CR/\sqrt n.
\]

For the first assertion, take $r=\tilde C\rho_{n,M}^{(\gamma)}$
with $\tilde C\geq1$. By \eqref{eq:scalar-rate},
$r\geq\tilde C n^{-1/(2-\gamma)}$ and
$r\geq\tilde C(nM)^{-1/2}$. The two terms in the signal bound
therefore satisfy
$\sqrt{nr^{2-\gamma}}\geq\tilde C^{1-\gamma/2}$ and $ \sqrt{nM}\,r\geq\tilde C$.
Since $0\leq\gamma\leq1$, their minimum is at least
$\sqrt{\tilde C}$. Choose $\tilde C$ large enough that
$z+|z|/2-c(K,R)\sqrt{\tilde C}\leq\Phi^{-1}(\beta)$.
The preceding bound on the type II error is then at most
$\beta+CR/\sqrt n$, proving the first assertion.

For the second assertion, fix $\beta\in(0,1-\alpha)$ and take
$\tilde C$ from the first assertion. Since
$r_n/\rho_{n,M}^{(\gamma)}\to\infty$, eventually
$r_n\geq\tilde C\rho_{n,M}^{(\gamma)}$. For those $n$,
\[
\cF_{1,R}^{(\gamma)}(r_n)
\subseteq\cF_{1,R}^{(\gamma)}(\tilde C\rho_{n,M}^{(\gamma)}).
\]
The first assertion therefore gives
\[
\limsup_{n\to\infty}\sup_{\theta\in\cF_{1,R}^{(\gamma)}(r_n)}
\bP_\theta(\psi_{n,M}=0)\leq\beta.
\]
Taking $\beta\downarrow0$ proves uniform consistency.
\end{proof}

\subsection{Marginal-score projection proof}
\label{app:proof:scalar-m1}

\smallskip \noindent \textbf{Size of the one-sided MSP test.}
Recall from \eqref{eq:contrast} that $\widehat\sigma$ is the empirical standard deviation of the paired score differences $Z_{i,M}=S_{i1}-S_{i2}$. When $\widehat\sigma>0$, at least one marginal variance $\widehat v_j$
is positive. For such a $j$, $G_j^\#$ is standard normal conditional on
the scores. Write $\bP^\#$ for this conditional probability. By the definition of $c_{2\alpha}^{\rm MSP}$,
\[
  1-2\alpha
  \leq \bP^\#\!\left(\max_{k\in[2]}|G_k^\#|\leq c_{2\alpha}^{\rm MSP}\right)
  \leq \bP^\#\!\left(|G_j^\#|\leq c_{2\alpha}^{\rm MSP}\right)
  = 2\Phi(c_{2\alpha}^{\rm MSP})-1.
\]
It follows that $c_{2\alpha}^{\rm MSP}\geq z_{1-\alpha}$. Since $\widehat\sigma\leq
\sqrt{\widehat v_1}+\sqrt{\widehat v_2}$, rejection by
MSP on this event implies $T_{n,M}>z_{1-\alpha}$.
On $\{\widehat\sigma=0\}$, the self-normalized sum $U_n$
in Appendix~\ref{app:proof:scalar-size} belongs to
$\{0,\pm\sqrt n\}$. The atom bound there gives
$\bP(\widehat\sigma=0)=O(\beta_{3,M}/\sqrt n)$.
Theorem~\ref{thm:scalar-size} now gives the claimed
bound under $H_0$.

\begin{proof}[Proof of Lemma~\ref{lem:scalar-m1}]
\noindent\textbf{Step 1. Construction of the alternatives.}
Let $P_X$ be fixed and we use $g,\kappa$ from \eqref{aux:g_kappa}.
For $p_0\in(0,1)$ and $0<t<\min\{p_0,1-p_0\}$, take $P=Q_1$ and,
at every covariate $x$, let
\[
 Q_1(\{y_1\}\mid x)=q_1:=p_0+t,\qquad
 Q_2(\{y_1\}\mid x)=q_2:=p_0-t.
\]
Each generator assigns its remaining probability to $y_0$.
Since $P=Q_1$,
\begin{align}\label{aux:MSP_mus}
    \mu_P(x) = \mu_1(x) = \phi(y_0) + (p_0+t)g, \quad \mu_2(x) =  \phi(y_0) + (p_0-t)g, \quad
    \delta(x) = 2tg,
\end{align}
and thus $\Delta=b^2=4\kappa t^2$. We use the moment calculation in Step~1 of the proof of
Theorem~\ref{thm:scalar-lower-binary}. With its notation
$A=\ind\{Y=y_1\}$, by \eqref{eq:scalar-ideal}, we have
\[
Z_\infty-\Delta=4\kappa t(A-q_1),\quad a_0 =16\kappa^2 t^2 q_1(1-q_1), \quad \text{ and } \quad
 \frac{m_0}{a_0^{3/2}}
 =\frac{q_1^2+(1-q_1)^2}{\sqrt{q_1(1-q_1)}}.
\]
As $(p_0,t)\to(1/2,0)$, $m_0/a_0^{3/2}$ tends to $1$.

For the other two ratios, Step~1 of the proof of
Theorem~\ref{thm:scalar-lower-binary} gives
$W_{jm}=\kappa(A-q_j)(\widetilde A_{jm}-q_j)$ and $
 H_{j,12}=\kappa(\widetilde A_{j1}-q_j)(\widetilde A_{j2}-q_j)$.
Their second and absolute third moments are continuous in $(q_1,q_2)$.
At $q_1=q_2=1/2$, both products have absolute value $\kappa/4$.
Thus $a_1=\kappa^2/2$, $a_2=\kappa^2/4$, and $m_1=m_2=\kappa^3/32$. Thus,
\[
m_1/a_1^{3/2}\to1/(8\sqrt2)\quad \text{ and } \quad m_2/a_2^{3/2}\to1/4,\quad \text{ as } \;\;(p_0,t)\to(1/2,0).
\]
When $p_0=1/2$ and $0<t\leq1/4$, our laws coincide with
\eqref{app:eq:scalar-correct-family} for $s_h=1$ in every region.
The bounds following \eqref{eq:scalar-correct-coefficients}
therefore give $m_\ell/a_\ell^{3/2}\leq3/2$ for $\ell=0,1,2$. Thus, there exists $\eta>0$ such that, whenever
$|p_0-1/2|<\eta$ and $0<t<\eta$, we have
$m_\ell/a_\ell^{3/2}<3$ for $\ell=0,1,2$ and $a_1\geq\kappa^2/4$.

To keep the limiting marginal score variance positive, fix $p_0$
such that $|p_0-1/2|<\eta$ and $\langle g,\phi(y_0)+p_0g\rangle\ne0$.
Such a choice exists since $p\mapsto\langle g,\phi(y_0)+pg\rangle$
is affine with slope $\kappa>0$ and hence has at most one zero.
Take $t=\sqrt{r_n/(4\kappa)}$. Since $r_n\to0$, eventually $0<t<\eta$.
The preceding moment bounds on $\{m_{\ell}/a_\ell^{3/2}\}$ and $\Delta=b^2=4\kappa t^2=r_n$ then give
$\theta_n\in\cF_{1,R}^{(1)}(r_n)$ for every $R\geq3$.

\smallskip
\noindent\textbf{Step 2. Variances in the MSP rejection rule.}
In \eqref{eq:m1-rejection}, the variance of $\sqrt n\,\widehat\Delta$
is $\sigma_{M_n}^2=\Var_{\theta_n}(S_{i1}-S_{i2})$, and the rejection
threshold uses the two estimated marginal standard deviations.
Step~1 gives $a_0=4\kappa q_1(1-q_1)r_n\asymp r_n$ and $a_1$
bounded away from zero. Here $u_n\asymp v_n$ means that $u_n/v_n$ stays between two
positive constants as $n\to\infty$. Since $b^2=r_n$, the decomposition and
upper bound in \eqref{eq:scalar-variance} give
$\sigma_{M_n}^2\asymp r_n+M_n^{-1}$.

Since $P=Q_1$, due to \eqref{eq:score} and \eqref{aux:MSP_mus},  centering the conditional mean from the proof of
Proposition~\ref{prop:scores} and using $\phi(Y)-\mu_1=(A-q_1)g$
from Step~1 gives
\[
 \E_{\theta_n}(S_{ij}\mid X_i,Y_i)-\E_{\theta_n}S_{ij}
 =2\langle\phi(Y_i)-\mu_1,\mu_j\rangle
 =2(A_i-q_1)\langle g,\mu_j\rangle, \text{ with } A_i = \ind\{Y_i=y_1\}.
\]
Since $\Var_{\theta_n}(A_i)=q_1(1-q_1)$, we obtain as $t \to 0$,
\begin{equation}
    \label{aux:limit_MSP}
 4q_1(1-q_1)\langle g,\mu_j\rangle^2
 \longrightarrow
 4p_0(1-p_0)\langle g,\phi(y_0)+p_0g\rangle^2 := v_*>0 .
\end{equation}
By the law of total variance,
 due to the nonnegativity of the conditional variance,
\begin{equation}
        \label{aux:lowerbound_MSP}
\liminf_n\Var_{\theta_n}(S_{ij}) \geq \liminf_n\Var\{\E(S_{ij}\mid X_i,Y_i)\} = v_*, \quad \text{ for } j = 1,2.
\end{equation}

\smallskip\noindent\textbf{Step 3. Rejection probability.}
Write $\widehat s=\sqrt{\widehat v_1}+\sqrt{\widehat v_2}$ for the sum
in \eqref{eq:m1-rejection}. For each $j=1,2$, the scores $S_{1j},\ldots,S_{nj}$ are independent
and uniformly bounded, so $\widehat v_j-\Var_{\theta_n}(S_{ij})\to_P0$.
By \eqref{aux:lowerbound_MSP} and consistency of \(\widehat v_j\),  $\bP_{\theta_n}\!\left(G\right) \to 1$, where $G:= \{\min_{j=1,2}\widehat v_j\geq v_*/2\}$. On the event $G$, we have
$\widehat s=\sqrt{\widehat v_1}+\sqrt{\widehat v_2}\geq\sqrt{2v_*}$.

On $G$, $G_1^\#$ is standard normal conditional on the observed scores.
Since $2\Phi(z_{1-\alpha})-1=1-2\alpha$, the conditional $(1-2\alpha)$
quantile of $|G_1^\#|$ is $z_{1-\alpha}$. As
$\max_{j=1,2}|G_j^\#|\geq |G_1^\#|$, its conditional $(1-2\alpha)$
quantile satisfies $c_{2\alpha}^{\rm MSP}\geq z_{1-\alpha}$.
Combining this with $\widehat s\geq\sqrt{2v_*}$ on $G$, we have
\[
  \bP_{\theta_n}\!\left(
    c_{2\alpha}^{\rm MSP}\widehat s
    \geq z_{1-\alpha}\sqrt{2v_*}
  \right)
  \geq \bP_{\theta_n}(G)\to1.
\]

By Step~1 and Appendix~\ref{app:proof:scalar-moment-checks},
$\beta_{3,M_n}\leq CR$. By the normal approximation and variance
consistency in Appendix~\ref{app:proof:scalar-power}, we have
\begin{equation}\label{app:eq:scalar-m1-numerator}
 \frac{\sqrt n(\widehat\Delta-r_n)}{\sigma_{M_n}}\Rightarrow N(0,1),
 \qquad \frac{\widehat\sigma}{\sigma_{M_n}}\to_P1.
\end{equation}
Write $z=z_{1-\alpha}$ and fix $0<\varepsilon<z$. On the event G, we have
 $\widehat s\geq\sqrt{2v_*}$.
Since $\sqrt n\,r_n\to0$, eventually $\sqrt n\,r_n\leq
\varepsilon\sqrt{2v_*}\leq\varepsilon\widehat s$ on $G$. On the event $G$,
if MSP rejects, then \eqref{eq:m1-rejection} gives
\[
 \sqrt n(\widehat\Delta-r_n)
 >c_{2\alpha}^{\rm MSP}\widehat s-\sqrt n\,r_n
 \geq(z-\varepsilon)\widehat s
 \geq(z-\varepsilon)\widehat\sigma,
\]
where $\widehat\sigma\leq\widehat s$ by the triangle inequality.
Consequently,
\[
 \bP_{\theta_n}(\text{MSP rejects})
 \leq \bP_{\theta_n}(G^c)
 +\bP_{\theta_n}\{\sqrt n(\widehat\Delta-r_n)>(z-\varepsilon)\widehat\sigma\}.
\]
By \eqref{app:eq:scalar-m1-numerator}, for each
$0<\varepsilon<z_{1-\alpha}$,
$\limsup_{n\to\infty}\bP_{\theta_n}(\text{MSP rejects})
  \leq 1-\Phi(z_{1-\alpha}-\varepsilon)$.
Letting $\varepsilon\downarrow0$ gives
$\bP_{\theta_n}(\text{MSP rejects})\leq\alpha+o(1)$.

If $M_n\to\infty$, then Step~2 gives $\sigma_{M_n}^2\to0$.
Since $\sqrt n\,\widehat\Delta$ has mean $\sqrt n\,r_n\to0$
and variance $\sigma_{M_n}^2$, it follows that
$\sqrt n\,\widehat\Delta\to_P0$. On $G$, the MSP rejection threshold
is at least $z\sqrt{2v_*}>0$. Hence, by \eqref{eq:m1-rejection},
 $\bP_{\theta_n}(\text{MSP rejects})
 \leq \bP_{\theta_n}(G^c)
     +\bP_{\theta_n}(\sqrt n\,\widehat\Delta>z\sqrt{2v_*})
 \to 0$. The proof is complete.
\end{proof}

\smallskip
\noindent\textbf{Comparison with the paired test.}
We first show that the two marginal score variances and their covariance
converge to the same positive constant. Consider the family in Step~1
with $r_n=\Delta_{\theta_n}\to0$ and $M_n\to\infty$. By Step~2,
$\sigma_{M_n}^2\asymp r_n+M_n^{-1}\to0$. Since the two scores are
independent given $(X_i,Y_i)$, the law of total variance gives
\[
 \sum_{j=1}^2\E\{\Var(S_{ij}\mid X_i,Y_i)\}
 =\E\{\Var(S_{i1}-S_{i2}\mid X_i,Y_i)\}
 \leq \sigma_{M_n}^2.
\]
Thus, by \eqref{aux:limit_MSP}, $\Var(S_{ij})\to v_*>0$ for $j=1,2$.
Since $2\Cov(S_{i1},S_{i2})=\Var(S_{i1})+\Var(S_{i2})-\sigma_{M_n}^2$,
the covariance also tends to $v_*$.

We next compare the paired standard error and the projected half-width.
By Step~2, the paired standard error is of order
$(r_n+M_n^{-1})^{1/2}n^{-1/2}$. For MSP, Step~3 gives
$\widehat v_j-\Var(S_{ij})\to_P0$ for $j=1,2$, so
$\widehat s\to_P2\sqrt{v_*}$. On $G$, each multiplier statistic is
standard normal conditional on the scores. Writing $\bP^\#$ for probability conditional on the scores, the union
bound gives, on $G$, $\bP^\#\!\left(\max_{j=1,2}|G_j^\#|>z_{1-\alpha/2}\right)
  \leq 4\{1-\Phi(z_{1-\alpha/2})\}=2\alpha$.
Thus, by the definition of the $(1-2\alpha)$ quantile and the lower
bound in Step~3, on $G$ we have $z_{1-\alpha}\leq c_{2\alpha}^{\rm MSP}\leq z_{1-\alpha/2}$. Since $\bP_{\theta_n}(G)\to1$ and $\widehat s\to_P2\sqrt{v_*}>0$,
the projected half-width $c_{2\alpha}^{\rm MSP}\widehat s/\sqrt n$
lies between two positive constant multiples of $n^{-1/2}$ with
probability tending to one. This is the threshold in
\eqref{eq:m1-rejection} for $\widehat\Delta$, whose estimation error
satisfies $\widehat\Delta-r_n=o_P(n^{-1/2})$ since $\sigma_{M_n}^2\to0$.

For this family, MSP has separation rate $n^{-1/2}$ when
$M_n\to\infty$. Indeed, if $r_n=o(n^{-1/2})$, the rejection
probability tends to zero by Lemma~\ref{lem:scalar-m1}.
If $\sqrt n\,r_n\to\infty$ with $r_n\to0$, the preceding estimates
give $\sqrt n\,\widehat\Delta=\sqrt n\,r_n+o_P(1)\to_P\infty$,
whereas $c_{2\alpha}^{\rm MSP}\widehat s=O_P(1)$. Thus
\eqref{eq:m1-rejection} holds with probability tending to one.

For the paired test, these alternatives satisfy $b^2=\Delta=r_n$.
The relevant rate is therefore $\rho_{n,M_n}^{(1)}$, which is
$o(n^{-1/2})$ for $M_n\to\infty$ by \eqref{eq:scalar-rate}.
For $\rho_{n,M_n}^{(1)}\ll r_n\ll n^{-1/2}$,
Theorem~\ref{thm:scalar-upper} gives paired power tending to one,
while MSP power tends to zero. When $M_n\asymp n$, this range is
$n^{-1}\ll r_n\ll n^{-1/2}$.

\section{Simultaneous inference and supporting proofs}

\subsection{Simultaneous intervals for ECMMD risk differences}
\label{sec:intervals}
We use the same paired statistics and multiplier draws as
Algorithms~\ref{alg:ordinary} and~\ref{alg:optimality}.
Let $\widehat{\cJ}_+=\{(\ell,k):\ell<k,\ \widehat v_{\ell k}>0\}$.
If $\widehat{\cJ}_+$ is nonempty, let $c_{B,\alpha}^{\rm abs}$ be the
sample $(1-\alpha)$ quantile of the $B$ maxima
$\max_{(\ell,k)\in\widehat{\cJ}_+}|T_{\ell k}^{\#,b}|$, where
$T_{\ell k}^{\#,b}$ is defined in \eqref{eq:bootstrap}. Set
\begin{equation}\label{eq:interval}
I_{\ell k}=[L_{\ell k},U_{\ell k}]
=\left[\widehat\Delta_{\ell k}\ \pm\ c_{B,\alpha}^{\rm abs}
                 \sqrt{\widehat v_{\ell k}/n}\right],
\qquad (\ell,k)\in\widehat{\cJ}_+ .
\end{equation}
For the remaining unordered pairs, take $I_{\ell k}=\R$. This convention
also covers the case $\widehat{\cJ}_+=\varnothing$. For $\ell<k$, set
$I_{k\ell}=-I_{\ell k}$. The number of missed differences is
\begin{equation}
N_{\rm miss}=\sum_{\ell<k}\ind\{\Delta_{\ell k}\notin I_{\ell k}\}.
\end{equation}
Since $\Delta_{\ell k}=d_k-d_\ell$, a positive lower endpoint supports
$d_\ell<d_k$.

For each evaluation observation $i$, the vector $(Z_i^{(h)})_{h\in\cI}$
contains all ordered pairwise score differences. These vectors are
i.i.d.\ over $i\in[n]$. Let $D$ denote their collection. As in
Section~\ref{sec:theory}, we assume $\sigma_h^2=\Var(Z_i^{(h)})>0$
for every $h\in\cI$. Conditional on $D$, the only randomness in the
bootstrap statistics comes from the Gaussian multipliers.

\begin{theorem}[Joint coverage of ECMMD risk differences]\label{thm:inference}
Suppose Assumption~\ref{ass:tails} holds. For every $B\geq2$ and
$0<\alpha<1$, the intervals in \eqref{eq:interval} satisfy
\begin{equation}\label{eq:coverage}
\bP\{\Delta_{\ell k}\in I_{\ell k}\text{ for every }\ell<k\}
\geq 1-\alpha-C\varepsilon_{n,B},
\end{equation}
where $\varepsilon_{n,B}$ is defined in \eqref{eq:approximation-rate}.
The constant $C$ is absolute under Assumption~\ref{ass:tails}(a) and
depends only on $C_\xi$ under part~(b).
\end{theorem}

See Appendix~\ref{app:proof:simultaneous} for the proof.

\subsection{Gaussian approximation and bootstrap calibration}
\label{app:sec:classical-auxiliary}
Write $q_n=\log(p_n n)$. It suffices to prove the bounds for
$\omega_n$ sufficiently small, since otherwise they follow by increasing $C$.

\subsubsection{Sufficient conditions for Assumption~\ref{ass:tails}}\label{app:sec:tails}
For Assumption~\ref{ass:tails}(a), by the boundedness of $K$ and \eqref{eq:score}, we have $|S_{i\ell}|\leq3C_K$. Thus
\begin{equation}
 |Z_i^{(h)}-\Delta_h|\leq12C_K,\qquad h\in\cI.
\end{equation}
Let $\Lambda_n=12C_K/\min_{h\in\cI}\sigma_h$. By \eqref{eq:varU}, $\sigma_{\ell k}^2\geq v_{\ell k}+a_{\ell k}/M$.
If $\min_{\ell\ne k}a_{\ell k}\geq a_*>0$, then $\Lambda_n^2\leq CM$,
so $Mq_n^5/n\to0$ implies $\Lambda_n^2q_n^5/n\to0$.
If $\min_{\ell\ne k}v_{\ell k}\geq v_*>0$, then $\Lambda_n^2\leq C$,
so $q_n^5/n\to0$ gives the same conclusion.

\smallskip
For Assumption~\ref{ass:tails}(b), recall the conditional mean $\overline Z_{\ell k}$ in
\eqref{eq:idealcontrast}. Suppose that, for some $C_Q<\infty$ and $a_*>0$,
\begin{equation}\label{app:eq:idealtail}
 \|\overline Z_{\ell k}-\Delta_{\ell k}\|_{\psi_1}
 \leq C_Q\sqrt{v_{\ell k}},\qquad
 a_{\ell k}\geq a_*,\qquad (\ell,k)\in\cI.
\end{equation}

\begin{remark}
    The first condition in \eqref{app:eq:idealtail} requires the
$\psi_1$ norm of the centered ideal contrast to be bounded by a
common multiple of its standard deviation, even when $v_{\ell k}$
tends to zero. For example, under the conditions of the logistic
and Gaussian regression examples in Appendix~\ref{app:scalar-primitive},
the bounds proved there give
$\|\mu_\ell(X)-\mu_k(X)\|\leq Cb_{\ell k}$ almost surely and
$v_{\ell k}\geq c b_{\ell k}^2$, with constants common to the pairs.
By \eqref{eq:idealcontrast},
$|\overline Z_{\ell k}|\leq
4\sqrt{C_K}\|\mu_\ell(X)-\mu_k(X)\|$. Since
$\E\overline Z_{\ell k}=\Delta_{\ell k}$, it follows that
$|\overline Z_{\ell k}-\Delta_{\ell k}|
\leq Cb_{\ell k}\leq C\sqrt{v_{\ell k}}$ almost surely,
which gives the required $\psi_1$ bound. The second condition in \eqref{app:eq:idealtail} requires a
common lower bound on the generation coefficient across pairs.
Appendix~\ref{app:proof:scalar-generation-limit} gives a sufficient condition for a single pair.
\end{remark}

Given $(X,Y)$, the $2M$ generated responses are independent. Changing one response
changes one term in the first sum of \eqref{eq:score} and $M-1$ terms in
the second. Since $0\leq K(\cdot,\cdot)\leq C_K$, the change in the contrast is at
most $4C_K/M$. By the bounded differences inequality
\citep[Theorem~2.9.1]{vershynin2018}  conditional on $(X,Y)$, we have
\[
 \bP\{|Z^{(\ell k)}-\overline Z_{\ell k}|>t\mid X,Y\}
 \leq 2\exp(-cMt^2/C_K^2).
\]
Thus, by \cite[Proposition~2.5.2]{vershynin2018},
$\|Z^{(\ell k)}-\overline Z_{\ell k}\|_{\psi_2}\leq CC_K/\sqrt M$.
To bound the $\psi_1$ norm of the standardized contrast, note that
$\|W\|_{\psi_1}\leq C\|W\|_{\psi_2}$ by
\citet[Lemma~2.7.7]{vershynin2018}.
Thus, for $h=(\ell,k)$, by the triangle inequality and
\eqref{app:eq:idealtail}, we have
\[
 \sigma_h\|\xi_{ih}\|_{\psi_1}
 \leq \|\overline Z_{\ell k}-\Delta_{\ell k}\|_{\psi_1}
      +\|Z^{(\ell k)}-\overline Z_{\ell k}\|_{\psi_1}
 \leq C_Q\sqrt{v_{\ell k}}+CC_K/\sqrt M.
\]
By \eqref{eq:varU}, $\sigma_h^2\geq v_{\ell k}+a_*/M$. Hence
$\|\xi_{ih}\|_{\psi_1}\leq C_Q+CC_K/\sqrt{a_*}$ uniformly over
$h\in\cI$ and $M\geq2$. Under \eqref{app:eq:idealtail},
Assumption~\ref{ass:tails}(b) therefore holds whenever $q_n^5/n\to0$.

\subsubsection{Gaussian approximation and empirical correlations}
For $h \in \cI$, write
 \begin{align}
     \label{aux:H_h_s_h2}
     H_h=n^{-1/2}\sum_i\xi_{ih},\quad \text{ and } \quad s_h^2=\widehat v_h/\sigma_h^2.
 \end{align}
For any nonempty deterministic $\cJ\subseteq\cI$, let $F_{n,\cJ}$ denote
the distribution function of $\max_{h\in \cJ}H_h/s_h$ and $F_{n,\cJ}^{\#}$
the distribution function of $\max_{h\in \cJ}T_h^{\#,1}$ given $D$.
In both maxima, set the coordinate to zero if $s_h=0$.

We show that, on an event of probability at least $1-C(p_n n)^{-4}$,
the conditional multiplier distribution $F_{n,\cJ}^{\#}$ approximates
$F_{n,\cJ}$ with error at most $C\omega_n$, uniformly in $t$.
The proof compares both distributions with that of the same Gaussian
maximum. The event and the bound are common to all nonempty
deterministic $\cJ\subseteq\cI$.

\smallskip\noindent\textbf{Step 1. Gaussian approximation with population variances.}
Let $G$ be centered Gaussian with covariance matrix $\Sigma$, where
$\Sigma_{hg}=\E(\xi_{ih}\xi_{ig})$ for $h,g \in \cI$. By \eqref{eq:standardized}, its
coordinates have variance one. Under Assumption~\ref{ass:tails}(a),
$\|\xi_{ih}\|_{\psi_1}\leq C\Lambda_n$ and
$\E|\xi_{ih}|^4\leq\Lambda_n^2\E\xi_{ih}^2=\Lambda_n^2$.
Under Assumption~\ref{ass:tails}(b), both quantities are bounded in terms of $C_\xi$.
Thus Conditions E and M of \citet{cckk2022} hold with $b_1=b_2=1$,
taking $B_n=2\Lambda_n$ under part~(a) and $B_n$ a sufficiently
large constant depending only on $C_\xi$ under part~(b). Applying their Theorem~2.1 to the rectangle
$\{x\in\R^{p_n}:x_h\leq t,\ h\in\cJ\}$ gives
\begin{equation}\label{app:eq:oracle}
 \sup_{t \in \mathbb{R}}\left|\bP\{\max_{h\in \cJ}H_h\leq t\}
             -\bP\{\max_{h\in \cJ}G_h\leq t\}\right|\leq C\omega_n,
\end{equation}
where $\omega_n$ is defined in \eqref{eq:approximation-rate}, and the constant $C$ is absolute under part~(a) and depends only on
$C_\xi$ under part~(b).

\smallskip\noindent\textbf{Step 2. Estimation of the variances and correlations.}
We first bound the uncentered second moments
$\widetilde\Sigma_{hg}=n^{-1}\sum_i\xi_{ih}\xi_{ig}$.
Write $\|\cdot\|_{\max}$ for the largest absolute entry.
For bounded i.i.d.\ variables $W_1,\ldots,W_n$, by Bernstein's inequality
\citep[Theorem~2.8.4]{vershynin2018}, we have that with probability at least
$1-2e^{-t}$,
\[
 \left|n^{-1}\sum_i(W_i-\E W_i)\right|
 \leq C\left\{\sqrt{\frac{t\,\Var(W_1)}{n}}
              +\frac{t\|W_1\|_\infty}{n}\right\}.
\]
We take $t=6q_n = 6 \log(p_n n)$, so a union bound over $p_n^2$ entries gives failure
probability at most $2p_n^2e^{-6q_n}\leq 2(p_n n)^{-4}$.

Under Assumption~\ref{ass:tails}(a), take $W_i=\xi_{ih}\xi_{ig}$.
Then $\E W_i=\Sigma_{hg}$, $|W_i|\leq\Lambda_n^2$, and
$\E W_i^2\leq\Lambda_n^2\E\xi_{ih}^2=\Lambda_n^2$. Thus, with
probability at least $1-2(p_n n)^{-4}$,
\[
 \|\widetilde\Sigma-\Sigma\|_{\max}
 \leq C\{\Lambda_n\sqrt{q_n/n}+\Lambda_n^2q_n/n\}.
\]

Under Assumption~\ref{ass:tails}(b), we first bound the fluctuations
of the truncated products. Let $\tau_n=12C_\xi q_n$ and, for each
$h,g\in\cI$, take
$W_i=\xi_{ih}\xi_{ig}
     \ind\{\max(|\xi_{ih}|,|\xi_{ig}|)\leq\tau_n\}$.
Then $|W_i|\leq\tau_n^2$, and the fourth moment bound in Step~1 gives
$\E W_i^2\leq\{\E\xi_{ih}^4\,\E\xi_{ig}^4\}^{1/2}\leq C$.
By the same Bernstein bound, with probability at least
$1-2(p_n n)^{-4}$,
\[
 \left|n^{-1}\sum_i(W_i-\E W_i)\right|
 \leq C\{\sqrt{q_n/n}+\tau_n^2q_n/n\}
 \qquad\text{for every }h,g\in\cI.
\]

To recover $\widetilde\Sigma_{hg}-\Sigma_{hg}$, note that
$\bP(|\xi_{ih}|>\tau_n)\leq 2e^{-\tau_n/C_\xi}=2(p_n n)^{-12}$.
Hence, with probability at least $1-2(p_n n)^{-11}$, all coordinates
satisfy $|\xi_{ih}|\leq\tau_n$. On this event,
$n^{-1}\sum_i W_i=\widetilde\Sigma_{hg}$ for every $h,g$. Moreover,
by Cauchy--Schwarz,
\[
 |\E W_i-\Sigma_{hg}|
 \leq \{\E(\xi_{ih}^2\xi_{ig}^2)\}^{1/2}
      \bP\{\max(|\xi_{ih}|,|\xi_{ig}|)>\tau_n\}^{1/2}
 \leq C(p_n n)^{-6}.
\]
Combining the previous two results, with probability at
least $1-C(p_n n)^{-4}$,
\[
 \|\widetilde\Sigma-\Sigma\|_{\max}
 \leq C\{\sqrt{q_n/n}+q_n^3/n+(p_n n)^{-6}\}.
\]
By \eqref{eq:approximation-rate}, the bound on
$\|\widetilde\Sigma-\Sigma\|_{\max}$ under either condition is at most
$C\omega_n^2/q_n^2$.

To center the second moments, we bound $\max_{h\in\cI}|H_h|$.
Under Assumption~\ref{ass:tails}(a), we apply the bounded Bernstein
inequality to $\xi_{ih}$, using $\E\xi_{ih}^2=1$ and
$|\xi_{ih}|\leq\Lambda_n$. Under Assumption~\ref{ass:tails}(b), we apply the
sub-exponential Bernstein inequality
\citep[Theorem~2.8.1]{vershynin2018}, using
$\|\xi_{ih}\|_{\psi_1}\leq C_\xi$. In each case, by taking $t=6q_n$
and a union bound over $h\in\cI$, we have that with probability at least
$1-2p_n e^{-6q_n}$,
\[
 \max_{h\in\cI}|H_h|
 \leq
 \begin{cases}
 C\{\sqrt{q_n}+\Lambda_n q_n/\sqrt n\}, & \text{under (a)},\\
 C\{\sqrt{q_n}+q_n/\sqrt n\}, & \text{under (b)}.
 \end{cases}
\]
Since $\Lambda_n^2q_n/n\to0$ under part~(a) and $q_n/n\to0$
under part~(b), the second term in each bound is $o(\sqrt{q_n})$.
Thus, under either condition, $\max_{h\in\cI}|H_h|\leq C\sqrt{q_n}$
with probability at least $1-2p_n e^{-6q_n}$.

Let $\Omega_n$ be the following event:
\begin{equation}
    \label{aux:omega_n}
\Omega_n = \left\{\|\widetilde\Sigma-\Sigma\|_{\max}\leq C\omega_n^2/q_n^2\right\} \cap \left\{\max_h|H_h|\leq C\sqrt{q_n}\right\}.
\end{equation}
This event is determined by $D$, and
the preceding bounds give $\bP(\Omega_n^c)\leq C(p_n n)^{-4}$.
Since $n^{-1}\sum_i\xi_{ih}=H_h/\sqrt n$, the centered second moment is
\[
 A_{hg}:=\frac1n\sum_i
 \left(\xi_{ih}-\frac{H_h}{\sqrt n}\right)
 \left(\xi_{ig}-\frac{H_g}{\sqrt n}\right)
 =\widetilde\Sigma_{hg}-\frac{H_hH_g}{n},
\]
which, due to \eqref{eq:approximation-rate}, implies that, on the event $\Omega_n$,
\[
 \|A-\Sigma\|_{\max}
 \leq \|\widetilde\Sigma-\Sigma\|_{\max}
      +\frac{(\max_h|H_h|)^2}{n}
 \leq C\{\omega_n^2/q_n^2+q_n/n\}
 \leq C\omega_n^2/q_n^2.
\]

Since $s_h^2=A_{hh}$ and $\Sigma_{hh}=1$, the same bound holds for
$\max_h|s_h^2-1|$.  In particular, on $\Omega_n$, $\min_h s_h^2\geq 1/2$ for $\omega_n$
sufficiently small. Thus the sample correlation $\widehat\Sigma_{hg}$
between $(Z_i^{(h)})_{i=1}^n$ and $(Z_i^{(g)})_{i=1}^n$ is well
defined and equals $A_{hg}/(s_hs_g)$. Since
$|\widehat\Sigma_{hg}|\leq1$ and $s_hs_g$ lies between $s_h^2$ and
$s_g^2$, we have
$|\widehat\Sigma_{hg}-A_{hg}|
 =|\widehat\Sigma_{hg}|\,|1-s_hs_g|
 \leq \max_{j\in\cI}|s_j^2-1|$.
Hence, on the event $\Omega_n$, which satisfies $\bP(\Omega_n^c)\leq C(p_n n)^{-4}$, we have
\begin{equation}\label{app:eq:concentration}
 \max_h|s_h^2-1|+\|\widehat\Sigma-\Sigma\|_{\max}
 \leq C\omega_n^2/q_n^2,\quad \text{ and } \quad
 \max_h|H_h|\leq C\sqrt{q_n}.
\end{equation}

\smallskip\noindent\textbf{Step 3. Studentization and multiplier calibration.}
On $\Omega_n$, \eqref{app:eq:concentration} gives
\[
 \left|\max_{h\in\cJ}H_h/s_h-\max_{h\in\cJ}H_h\right|
 \leq \max_{h\in\cJ}|H_h/s_h-H_h|
 \leq u_n:=C\omega_n^2/q_n^{3/2}.
\]
For $|\cJ|\geq2$, we apply the Gaussian anti-concentration inequality
\citep[Lemma~J.3]{cckk2022} to $(G_h)_{h\in\cJ}$,
whose coordinates have variance one. For $|\cJ|=1$, we use the
bounded standard normal density. In either case,
\[
 \sup_{t\in\R}\bP\left\{t<\max_{h\in\cJ}G_h\leq t+u_n\right\}
 \leq Cu_n\sqrt{\log(2p_n)}.
\]
Applying \eqref{app:eq:oracle} at $t-u_n$ and $t+u_n$ and using
this anti-concentration bound gives
\[
 \sup_t\left|F_{n,\cJ}(t)-\bP\{\max_{h\in\cJ}G_h\leq t\}\right|
 \leq C\omega_n+Cu_n\sqrt{\log(2p_n)}+\bP(\Omega_n^c)
 \leq C\omega_n.
\]
On $\Omega_n$, conditional on $D$, the vector
$(T_h^{\#,1})_{h\in\cI}$ in \eqref{eq:bootstrap} is centered Gaussian
with covariance $\widehat\Sigma$. Comparing its maximum over $\cJ$
with $\max_{h\in\cJ}G_h$ by \citet[Proposition~2.1]{cckk2022} gives
\[
 \sup_t\left|F_{n,\cJ}^{\#}(t)
       -\bP\{\max_{h\in\cJ}G_h\leq t\}\right|
 \leq C\|\widehat\Sigma-\Sigma\|_{\max}^{1/2}\log(2p_n)
 \leq C\omega_n,
\]
where the last inequality follows from \eqref{app:eq:concentration}
and $\log(2p_n)\leq q_n$. Thus, on the event $\Omega_n$,
\begin{equation}\label{app:eq:cdf}
 \sup_t|F_{n,\cJ}(t)-F_{n,\cJ}^{\#}(t)|\leq C\omega_n .
\end{equation}

\subsubsection{Bootstrap calibration for a fixed family}
Let $W_{(1)}\leq\cdots\leq W_{(B)}$ be the ordered bootstrap draws.
By the empirical-CDF quantile rule in Section~\ref{sec:method}, the
$(1-\alpha)$ cutoff is $c_B=W_{(j)}$, where
$j=\lceil B(1-\alpha)\rceil$.

\begin{lemma}[Calibration with finitely many draws]\label{app:lem:pit}
Let $T=T(D)$ have distribution function $F$. Given $D$, let
$W_1,\ldots,W_B$ be independent draws from $F_D^\#$. Suppose
$\sup_t|F_D^\#(t)-F(t)|\leq\epsilon$ on an event $G$ determined by
$D$, where $\bP(G^c)\leq\delta$. Then
\[
 \bP(T>c_B)
 \leq 1-\frac{j}{B+1}+\epsilon+\delta
 \leq \alpha+\frac{1-\alpha}{B+1}+\epsilon+\delta.
\]
\end{lemma}
\begin{proof}
Write $Q_H$ for the generalized inverse of a distribution function $H$,
with $Q_H(0)=-\infty$. Let $U_{(j)}$ be the $j$th order statistic of
$B$ independent uniform draws on $(0,1)$, drawn independently of $D$.
Given $D$, the cutoff $c_B=W_{(j)}$ has the same distribution as
$Q_{F_D^\#}(U_{(j)})$. On the event $G$, $F_D^\#(t)\leq F(t)+\epsilon$ for
every $t$, so $Q_{F_D^\#}(u)\geq Q_F((u-\epsilon)_+)$ for $0<u<1$.

Since $T=T(D)$ and $\bP(G^c)\leq\delta$,
\[
 \bP(T>c_B)
 \leq \delta+\bP\{T>Q_F((U_{(j)}-\epsilon)_+)\}
 \leq \delta+1-\E U_{(j)}+\epsilon.
\]
The second inequality follows by conditioning on $U_{(j)}$, using its
independence from $T$ and $\bP\{T>Q_F(v)\}\leq 1-v$. The result
follows from $\E U_{(j)}=j/(B+1)$ and $j\geq B(1-\alpha)$.
\end{proof}

We now apply Lemma~\ref{app:lem:pit} to the multiplier maxima over
a fixed nonempty $\cJ\subseteq\cI$. Let $c_B(\cJ)$ be their
empirical-CDF $(1-\alpha)$ quantile, with the zero-variance convention
used in the definition of $F_{n,\cJ}^{\#}$. Recall the definitions of $H_h$ and $s_h^2$ in \eqref{aux:H_h_s_h2}, and $\varepsilon_{n,B}$ in \eqref{eq:approximation-rate}.

\begin{lemma}[Calibration for a fixed family]\label{app:lem:fixedmax}
Suppose Assumption~\ref{ass:tails} holds. For every nonempty
deterministic $\cJ\subseteq\cI$, $B\geq2$, and $0<\alpha<1$,
\begin{equation}
 \bP\left\{\max_{h\in\cJ}\frac{H_h}{s_h}>c_B(\cJ)\right\}
 \leq \alpha+C\varepsilon_{n,B},
\end{equation}
where $\varepsilon_{n,B}$ is defined in \eqref{eq:approximation-rate}.
The constant $C$ is absolute under Assumption~\ref{ass:tails}(a) and depends only on $C_\xi$ under Assumption~\ref{ass:tails}(b).
\end{lemma}
\begin{proof}
Given $D$, the $B$ maxima over $\cJ$ are independent draws from
$F_{n,\cJ}^{\#}$. Apply Lemma~\ref{app:lem:pit} to $T=\max_{h\in \cJ}H_h/s_h$
with $G=\Omega_n$, $\epsilon=C\omega_n$ by \eqref{app:eq:cdf}, and
$\delta=C(p_n n)^{-4}$.
\end{proof}

\subsection{Proofs of the simultaneous guarantees}
\label{app:proof:simultaneous}
Recall the definitions of $H_h$ and $s_h$ in \eqref{aux:H_h_s_h2}.
As in Appendix~\ref{app:sec:classical-auxiliary}, it suffices to
consider $\omega_n$ sufficiently small.

\begin{proof}[Proof of Theorem~\ref{thm:inference}]
On $\Omega_n$,
\eqref{app:eq:concentration} then gives $\min_{h\in\cI}s_h^2\geq1/2$.
Hence $\widehat v_{\ell k}>0$ for every $\ell<k$, and
$\widehat{\cJ}_+=\{(\ell,k):\ell<k\}$. By \eqref{eq:interval}
and \eqref{aux:H_h_s_h2}, at least one interval misses its target
if and only if
$\max_{\ell<k}\left|{H_{\ell k}}/{s_{\ell k}}\right|
 >c_{B,\alpha}^{\rm abs}$.

On $\Omega_n$, for each $\ell<k$,
${H_{\ell k}}/{s_{\ell k}}=-{H_{k\ell}}/{s_{k\ell}}$, and
$T_{\ell k}^{\#,b}=-T_{k\ell}^{\#,b}$ for $ b\in[B]$.
Since $\cI$ contains both orientations of each pair,
\[
 \max_{h\in\cI}\frac{H_h}{s_h}
 =\max_{\ell<k}\left|\frac{H_{\ell k}}{s_{\ell k}}\right|,
 \qquad
 \max_{h\in\cI}T_h^{\#,b}
 =\max_{\ell<k}|T_{\ell k}^{\#,b}|,\quad b\in[B].
\]
In particular, $c_B(\cI)=c_{B,\alpha}^{\rm abs}$, so we apply
Lemma~\ref{app:lem:fixedmax} with $\cJ=\cI$, and obtain that
\[
 \bP(N_{\rm miss}>0)
 \leq \alpha+C\varepsilon_{n,B}+\bP(\Omega_n^c)
 \leq \alpha+C'\varepsilon_{n,B},
\]
where the last inequality follows from
$\bP(\Omega_n^c)\leq C(p_n n)^{-4}$ and
\eqref{eq:approximation-rate}. This proves \eqref{eq:coverage}.
\end{proof}

\begin{proof}[Proof of Theorem~\ref{thm:simultaneous-summary}]
We first bound the test statistics for a fixed family of true nulls. Recall the event $\Omega_n$ in \eqref{aux:omega_n}. For a nonempty deterministic family $\cJ$ of
true nulls in \eqref{eq:hypotheses},  let
\[
 E_{\cJ}:=\Omega_n\cap
 \{\max_{h\in\cJ}H_h/s_h\leq c_B(\cJ)\}.
\]
By Lemma~\ref{app:lem:fixedmax} and the bound on $\bP(\Omega_n^c)$,
$\bP(E_{\cJ}^c)\leq\alpha+C\varepsilon_{n,B}$. On $E_{\cJ}$, in view of
\eqref{eq:bootstrap} and \eqref{aux:H_h_s_h2}, we have
\[
 T_h=\frac{H_h}{s_h}+\frac{\sqrt n\,\Delta_h}{\sigma_hs_h}
 \leq \frac{H_h}{s_h},\quad \text{ for each }\; h\in\cJ.
\]
On $E_{\cJ}$, all sample variances are positive. For every
$\cJ\subseteq A\subseteq\cI$, the shared multiplier draws give
$\max_{h\in\cJ}T_h^{\#,b}\leq\max_{h\in A}T_h^{\#,b}$ for each
$b\in[B]$. Taking the same order statistic on both sides gives
$c_B(\cJ)\leq c_B(A)$ by \eqref{eq:direction-cutoff}. Hence on $E_{\cJ}$,
\begin{equation}
    \label{aux:key_ordering}
 \max_{h\in\cJ}T_h\leq c_B(\cJ)\leq c_B(A)
 \qquad\text{for every }\cJ\subseteq A\subseteq\cI.
\end{equation}

\smallskip\noindent\textbf{Pairwise orderings.}
Take $\cJ=\{h\in\cI:\Delta_h\leq0\}$, the family of true pairwise
nulls. On $E_{\cJ}$, all sample variances
are positive, so Algorithm~\ref{alg:ordinary} starts with $A=\cI$.
Consider the first stage, if any, at which a pair $h$ with
$\Delta_h\leq0$ is rejected. Every pair removed at an earlier stage had $\Delta_h>0$. Hence every pair in
$\cJ=\{h\in\cI:\Delta_h\leq0\}$ is still in the active family $A$
when the cutoff $c_B(A)$ for this stage is computed. By \eqref{aux:key_ordering}, every $h\in\cJ$ satisfies
$T_h\leq c_B(A)$ on $E_{\cJ}$, so no true null can be rejected
at that stage.
It follows that $\bP(V_1\geq1)\leq\bP(E_{\cJ}^c)\leq\alpha+C\varepsilon_{n,B}$.

\smallskip\noindent\textbf{Rank sets.}
On the event $\{V_1=0\}$, each $k\in\widehat P_\ell$ satisfies $d_k<d_\ell$ and
each $k\in\widehat S_\ell$ satisfies $d_k>d_\ell$. Counting these
comparisons in \eqref{eq:ties} gives
\[
 1+|\widehat P_\ell|\leq r_\ell^-\leq r_\ell^+
 \leq L-|\widehat S_\ell|,\qquad \ell\in[L].
\]
Hence, by \eqref{eq:ranks}, $\widehat C_\ell$ contains
$\{r_\ell^-,\ldots,r_\ell^+\}$ for every $\ell$ on $\{V_1=0\}$. Thus the event in the first bound of
Theorem~\ref{thm:simultaneous-summary} is exactly $\{V_1=0\}$,
and the result follows from the preceding bound on $\bP(V_1\geq1)$.

\smallskip\noindent\textbf{Population minimizers.}
 For the fixed-family calibration, take
$\cJ=\{(k,\ell)\in\cI:\ell\in\cB^\star\}$. Every pair in $\cJ$
satisfies $\Delta_{k\ell}=d_\ell-d_k\leq0$.
Consider the first stage, if any, at which Algorithm~\ref{alg:optimality}
excludes a population minimizer. The algorithm starts with $\cA=[L]$,
and every generator excluded at an earlier stage lies outside
$\cB^\star$. Hence $\cB^\star\subseteq\cA$ when the cutoff
$c_B^{\rm opt}(\cA)$ for this stage is computed. On $\Omega_n$, each $\ell\in\cB^\star$ is still compared with every
$k\ne\ell$, including generators excluded at earlier stages. Thus
$\cJ\subseteq\widehat{\cJ}(\cA)$ by \eqref{eq:optimality-blocks}
and \eqref{eq:optimality-cutoff}. Applying \eqref{aux:key_ordering}
with $A=\widehat{\cJ}(\cA)$ gives that on $E_{\cJ}$,
\[
 \max_{\ell\in\cB^\star}T_\ell^{\rm opt}
 =\max_{h\in\cJ}T_h
 \leq c_B(\cJ)
 \leq c_B\{\widehat{\cJ}(\cA)\}
 =c_B^{\rm opt}(\cA).
\]
Thus, on $E_{\cJ}$, no population minimizer can be excluded at that stage.
Applying the bound on $\bP(E_{\cJ}^c)$ to this family gives
$\bP\{\cB^\star\subseteq\widehat{\cB}_{\rm opt}\}
\geq 1-\alpha-C\varepsilon_{n,B}$.
\end{proof}

\smallskip \noindent \textbf{Proof of Remark~\ref{rem:minimizers-ranks}.}
Let $\cA_*=\widehat{\cB}_{\rm opt}$ and
$J_*=\widehat{\cJ}(\cA_*)$, the set of eligible comparisons
against the generators retained by Algorithm~\ref{alg:optimality}.
We show that Algorithm~\ref{alg:ordinary} rejects no comparison
in $J_*$. This is immediate if $J_*=\varnothing$. Otherwise,
the stopping rule of Algorithm~\ref{alg:optimality} gives
$T_h\leq c_B(J_*)$ for every $h\in J_*$. At the first stage
at which Algorithm~\ref{alg:ordinary} could reject a comparison
in $J_*$, its active family $A$ would still contain all of $J_*$.
With the same multiplier draws, $c_B(A)\geq c_B(J_*)$, so no
such rejection is possible. Hence no competitor is reported as
better than any $\ell\in\cA_*$. By \eqref{eq:ranks},
$1\in\widehat C_\ell$ for every $\ell\in\cA_*$.

\subsection{Power of simultaneous comparisons}
\label{app:proof:power}
Recall the definitions of $H_h$ and $s_h$ in \eqref{aux:H_h_s_h2}.

\begin{proof}[Proof of Theorem~\ref{prop:simultaneous-power}]
We first bound $\max_{h\in\cI}|H_h|$. Since
$H_{k\ell}=-H_{\ell k}$ and $\cI$ contains both orientations of
each pair, $\max_{h\in\cI}|H_h|=\max_{h\in\cI}H_h$. Since $G$ is centered Gaussian and $\Sigma_{hh}=1$, each $G_h$
is standard normal. Hence $\bP(G_h>t)=1-\Phi(t)\leq e^{-t^2/2}$
for $t>0$. Applying \eqref{app:eq:oracle} with $\cJ=\cI$ and
then taking a union bound over the $p_n$ coordinates gives
\[
 \begin{aligned}
 \bP\{\max_{h\in\cI}|H_h|>t\}
 \leq \bP\{\max_{h\in\cI}G_h>t\}+C\omega_n
 \leq p_n e^{-t^2/2}+C\omega_n .
 \end{aligned}
\]
Since $\omega_n\to0$, it follows that
$\max_{h\in\cI}|H_h|=O_P(\sqrt{\log p_n})$.

We next bound the cutoff used by both algorithms at their first
step. On $\Omega_n$ in \eqref{aux:omega_n}, for all sufficiently large $n$,
$\widehat v_h>0$ for every $h\in\cI$ by \eqref{app:eq:concentration}.
Thus Algorithm~\ref{alg:ordinary} starts with $A=\cI$, and
$\widehat{\cJ}([L])=\cI$ in Algorithm~\ref{alg:optimality}.
By \eqref{eq:direction-cutoff} and \eqref{eq:optimality-cutoff},
both cutoffs equal $c_B(\cI)$.

Write $W_b=\max_{h\in\cI}T_h^{\#,b}$. On $\Omega_n$, each
$T_h^{\#,b}$ is standard normal given $D$ by \eqref{eq:bootstrap},
so a union bound gives $\bP(W_b>t\mid D)\leq p_n e^{-t^2/2}$ for $t>0$. By the
empirical-CDF quantile rule, $c_B(\cI)>t$ implies that at least
$B-\lceil B(1-\alpha)\rceil+1=\lfloor B\alpha\rfloor+1>B\alpha$
of the $W_b$ exceed $t$. By applying Markov's inequality to $\sum_{b=1}^B\ind\{W_b>t\}$, we have that on $\Omega_n$,
\begin{equation}\label{app:eq:power-cutoff-tail}
 \bP\{c_B(\cI)>t\mid D\}
 \leq \frac{1}{B\alpha}\sum_{b=1}^B\bP(W_b>t\mid D)
 \leq \frac{p_n}{\alpha}e^{-t^2/2},\qquad t>0.
\end{equation}
Since $T_{k\ell}^{\#,b}=-T_{\ell k}^{\#,b}$, each $W_b$ is
nonnegative. As $\alpha$ is fixed and $\bP(\Omega_n)\to1$,
\eqref{app:eq:power-cutoff-tail} gives
$c_B(\cI)=O_P(\sqrt{\log p_n})$ uniformly over $B\geq2$.

To determine which pairs exceed this cutoff, note that by
\eqref{eq:bootstrap} and \eqref{aux:H_h_s_h2}, on $\Omega_n$,
\[
 T_h>c_B(\cI)
 \quad\Longleftrightarrow\quad
 \frac{\sqrt n\,\Delta_h}{\sigma_h}>s_hc_B(\cI)-H_h.
\]
By \eqref{app:eq:concentration}, $\max_{h\in\cI}|s_h-1|=o_P(1)$.
Thus we have that uniformly over $B\geq2$,
\begin{equation}\label{app:eq:first-step-power-bound}
 \max_{h\in\cI}\{s_hc_B(\cI)-H_h\}
 \leq c_B(\cI)\max_{h\in\cI}s_h+\max_{h\in\cI}|H_h|
 =O_P(\sqrt{\log p_n}).
\end{equation}

\smallskip\noindent\textbf{Pairwise orderings.}
By part (i) of \eqref{eq:main-direction-exclusion-power},
$\min_{h\in\mathcal S_n}\sqrt n\,\Delta_h/\sigma_h$ divided by
$\sqrt{\log p_n}$ tends to infinity. Hence, by \eqref{app:eq:first-step-power-bound} and
$\bP(\Omega_n)\to1$, with probability tending to one,
$\Omega_n$ holds and $\min_{h\in\mathcal S_n}T_h>c_B(\cI)\geq0$.
On this event, Algorithm~\ref{alg:ordinary} rejects every pair in
$\mathcal S_n$ at its first step. For each $(\ell,k)\in\mathcal S_n$,
$T_{\ell k}>0$ and $T_{k\ell}=-T_{\ell k}<0$. The reverse comparison has a negative statistic and cannot be rejected.
This proves $\bP\{\mathcal S_n\subseteq\mathcal R_1\}\to1$.

\smallskip\noindent\textbf{Exclusion of non-minimizers.}
Let $k\in\cB^\star$ be the fixed minimizer in the theorem.
Applying \eqref{app:eq:first-step-power-bound} to the pairs
$(k,\ell)$, $\ell\in\mathcal A_n$, and using
part (ii) of \eqref{eq:main-direction-exclusion-power}, we obtain that, with probability
tending to one, $\Omega_n$ holds and
\[
 \min_{\ell\in\mathcal A_n}T_{k\ell}>c_B(\cI).
\]
On this event, $(k,\ell)\in\widehat{\cJ}_\ell$ for every
$\ell\in\mathcal A_n$. Hence \eqref{eq:optimality-blocks} gives
$T_\ell^{\rm opt}\geq T_{k\ell}>c_B^{\rm opt}([L])$, and
Algorithm~\ref{alg:optimality} excludes every $\ell\in\mathcal A_n$
at its first step. Thus
$\bP\{\widehat{\cB}_{\rm opt}\cap\mathcal A_n=\varnothing\}\to1$.
Both conclusions hold uniformly over $B\geq2$ by
\eqref{app:eq:first-step-power-bound}.
\end{proof}

\smallskip \noindent \textbf{Exact selection in Remark~\ref{remark:sim_inf_rate}.}
Suppose $k$ is the unique minimizer and part (ii) of
\eqref{eq:main-direction-exclusion-power} holds with
$\mathcal A_n=[L]\setminus\{k\}$. The preceding proof shows that all
$j\ne k$ are excluded at the first step with probability tending to
one. Under part (ii), the bounds on $\max_h|H_h|$ and
$\max_h|s_h-1|$ also give $\min_{j\ne k}T_{kj}\to_P\infty$.
Since $T_k^{\rm opt}=-\min_{j\ne k}T_{kj}$ on $\Omega_n$, it follows
that $T_k^{\rm opt}\to_P-\infty$.

Fix $j\ne k$. On $\Omega_n$, every multiplier maximum used while
$k$ is active includes the coordinate $(j,k)$, even after $j$ is
excluded. Thus, if $k$ is excluded, at least $\lceil B(1-\alpha)\rceil$
of the draws $T_{jk}^{\#,b}$ must be below $T_k^{\rm opt}$. Each draw
is standard normal given $D$, so Markov's inequality applied to this
count gives
\[
  \bP\{k\notin\widehat{\cB}_{\rm opt}\mid D\}
  \leq \frac{\Phi(T_k^{\rm opt})}{1-\alpha}
  \qquad\text{on }\Omega_n.
\]
Taking expectations and using $\bP(\Omega_n)\to1$ gives
$\bP\{k\notin\widehat{\cB}_{\rm opt}\}\to0$. Together with the
exclusion of all $j\ne k$, this proves the claim.

\subsection{Separation in the ECMMD risk difference}
\label{app:simultaneous-separation}
We derive the sufficient separation rate in
\eqref{eq:main-simultaneous-rate} and then apply it to the two
conditions in \eqref{eq:main-direction-exclusion-power}. Consider
an ordered pair $h=(\ell,j)$ with $\Delta_h>0$. Suppose that
$b_{\ell j}^2\leq A\Delta_h^\gamma$, where $A>0$ and
$0\leq\gamma\leq1$ are common to the pairs under consideration.
By the variance bound in \eqref{eq:varU},
\[
\sigma_h^2\leq16C_K b_{\ell j}^2+32C_K^2/M
\leq C(\Delta_h^\gamma+M^{-1}),
\]
where $C$ depends only on $A$ and $C_K$.

Since $p_n=L(L-1)$ and $L\geq2$, we have
$\log L\leq\log p_n\leq2\log L$. Dividing the signal by
$\sqrt{\log p_n}$ as required in
\eqref{eq:main-direction-exclusion-power}, we obtain
\begin{equation}\label{aux:remark_sim_rate}
\frac{\sqrt n\,\Delta_h}{\sigma_h\sqrt{\log p_n}}
\geq c\min\left\{
\sqrt{\frac n{\log L}}\,\Delta_h^{1-\gamma/2},\,
\sqrt{\frac{nM}{\log L}}\,\Delta_h
\right\}.
\end{equation}
The first term is
$\{\Delta_h/(\log L/n)^{1/(2-\gamma)}\}^{1-\gamma/2}$,
and the second is $\Delta_h/\sqrt{\log L/(nM)}$.
Thus, if $\Delta_h$ exceeds the larger of the two denominators
by a factor tending to infinity, both terms diverge. The constant
$c$ in \eqref{aux:remark_sim_rate} is common to all such pairs.

\smallskip\noindent\textbf{Pairwise orderings.}
Suppose the risk-gap condition holds for each $h\in\mathcal S_n$.
Under \eqref{eq:main-simultaneous-rate}, the smallest $\Delta_h$
over this set exceeds both $(\log L/n)^{1/(2-\gamma)}$ and
$\sqrt{\log L/(nM)}$ by factors tending to infinity.
Since $1-\gamma/2>0$, both terms in the minimum in
\eqref{aux:remark_sim_rate} diverge uniformly over
$\mathcal S_n$. This gives condition (i) in
\eqref{eq:main-direction-exclusion-power}. Thus
Theorem~\ref{prop:simultaneous-power} gives
$\bP\{\mathcal S_n\subseteq\mathcal R_1\}\to1$.

\smallskip\noindent\textbf{Exclusion of non-minimizers.}
Let $k\in\cB^\star$ be the fixed minimizer in
Theorem~\ref{prop:simultaneous-power}. Suppose the same risk-gap
condition holds for every $(k,\ell)$ with $\ell\in\mathcal A_n$.
If $\min_{\ell\in\mathcal A_n}\Delta_{k\ell}/
\rho_{n,M,L}^{(\gamma)}\to\infty$, then
\eqref{aux:remark_sim_rate} gives
\[
\min_{\ell\in\mathcal A_n}
\frac{\sqrt n\,\Delta_{k\ell}}{\sigma_{k\ell}\sqrt{\log p_n}}
\longrightarrow\infty.
\]
This is condition (ii), so
$\bP\{\widehat{\cB}_{\rm opt}\cap\mathcal A_n=\varnothing\}\to1$.
Both conclusions hold uniformly over $B\geq2$ by
Theorem~\ref{prop:simultaneous-power}.

\section{Numerical results for two generators}
  \subsection{Two-generator Gaussian design}
  \label{app:two-generator-design}
Under \eqref{eq:num-gaussian-data}, write $Y=m(X)+s\epsilon$, where
$s=0.5$ and $\epsilon\sim N(0,1)$ is independent of $X$. For $a\ge0$,
the candidates are
\begin{equation}\label{eq:num-l2-gaussian}
Q_1=P,\qquad Q_{2,a}(\cdot\mid X)=N\{(1+a)m(X),s^2\}.
\end{equation}
  The response kernel is $K(y,u)=\exp(-|y-u|/\sigma)$, where $\sigma\simeq1.43$ is the population median of $|Y-Y'|$ for independent true responses. The risk difference is
  \begin{equation}
  \Delta=b^2(a)=2\left[\operatorname{erfcx}(s/\sigma)
  -\operatorname{erfcx}\!\left(\sqrt{s^2+a^2}/\sigma\right)\right],
  \label{eq:num-l2-distance}
  \end{equation}
  where $\operatorname{erfcx}(z)=e^{z^2}\operatorname{erfc}(z)$ and $b^2(a)=\mathrm E_X\{\operatorname{MMD}_K^2(Q_1,Q_{2,a}\mid X)\}$. For each $(n,\Delta_n)$ we obtain $a_n\ge0$ from
$b^2(a_n)=\Delta_n$ in \eqref{eq:num-l2-distance} and use this value at every budget. Under the null, we set $a=0$. For each Gaussian setting, we run $R=10000$ independent
evaluations with $B=5000$ MSP calibration draws per evaluation. We use the same
evaluation samples and calibration draws at every budget. For each candidate and
covariate, we take the first $M$ draws from a common sequence whenever $M\leq n$.

In both the Gaussian null and power experiments, Paired rejects when $T_{n,M}>z_{1-\alpha}$, with $T_{n,M}=0$ when the paired empirical variance is zero. For MSP, we estimate $c_{2\alpha}^{\rm MSP}$ by the empirical $(1-2\alpha)$ quantile of
$\max_{j\in[2]}|G_j^\#|$ over the $B$ joint Gaussian draws. At $\alpha=0.05$, this is the 4,500th smallest of the 5,000 maxima.
The one-sided size bound in Section~\ref{sec:m1-main} uses the exact conditional quantile. The Gaussian and Bernoulli experiments approximate it with 5,000 and 2,000 multiplier draws, respectively.
MSP rejects when the projected lower endpoint for $d_2-d_1$ is positive, as in \eqref{eq:m1-rejection}. Empirical variances use divisor $n$. A marginal score with zero empirical variance has zero half-width.

\begin{table}[!tb]
\centering\footnotesize
\caption{Rejection rate (\%) of the one-sided Paired test
under the Gaussian null $Q_1=Q_2=P$. At nominal level $0.05$, the test rejects when
$T_{n,M}>z_{0.95}$. Rejection favors $d_1<d_2$. Each $(n,M)$ setting uses 10,000 independent evaluation repetitions.
Brackets give pointwise 95\% Wilson intervals.}
\label{tab:num-l2-size}
\begin{tabular*}{\linewidth}{@{\extracolsep{\fill}}lrrr@{}}
  \toprule
  $M$ & $n=500$ & $n=1000$ & $n=2000$\\
  \midrule
  $\lceil n^{1/4}\rceil$ & 4.86 [4.46, 5.30] & 4.71 [4.31, 5.14] & 4.96 [4.55, 5.40]\\
  $\lceil n^{1/2}\rceil$ & 4.69 [4.29, 5.12] & 5.04 [4.63, 5.49] & 4.80 [4.40, 5.24]\\
  $\lceil n^{3/4}\rceil$ & 4.92 [4.51, 5.36] & 4.81 [4.41, 5.25] & 5.00 [4.59, 5.44]\\
  $n$ & 4.83 [4.43, 5.27] & 5.04 [4.63, 5.49] & 4.70 [4.30, 5.13]\\
  $\lceil n^{3/2}\rceil$ & 5.26 [4.84, 5.71] & 5.16 [4.74, 5.61] & 5.04 [4.63, 5.49]\\
  \bottomrule
  \end{tabular*}
\end{table}

\smallskip
\noindent \textbf{Power under the Gaussian alternatives.}
Write $U=Y-m(X)$ and $g(u)=\E\{K(u,s\epsilon')\}$, where $\epsilon'$
is an independent copy of $\epsilon$. The two candidates have the same
within-generator kernel expectation, so \eqref{eq:scalar-ideal} gives
\[
Z_\infty=2\{g(U)-g(U-a_nm(X))\}.
\]
Since $g$ is smooth and Lipschitz, $Z_\infty/a_n\to 2m(X)g'(U)$ in
$L^2$. The limit has positive variance because $m(X)$ is independent
of $U$ and $g$ is nonconstant. By \eqref{eq:num-l2-distance},
$b^2(a)/a^2\to c_b>0$ as $a\downarrow0$. Hence
$a_0/\Delta_n\to v_0:=\Var\{2m(X)g'(U)\}/c_b>0$.
The Gaussian candidate laws converge to $P(\cdot\mid X)$ in total variation at each $X$. By Appendix~\ref{app:proof:scalar-generation-limit},
$a_1\to v_1>0$, since the centered Laplace kernel has positive second moment under the Gaussian conditional law. As $a_2=O(1)$, \eqref{eq:scalar-variance} gives $\sigma_M^2\asymp\Delta_n+M^{-1}$. The Lipschitz bound on $g$ gives $\E|Z_\infty-\Delta_n|^3=O(a_n^3)$.
Conditional on $(X,Y)$, changing one generated response changes $Z_M$ by $O(M^{-1})$.
The bounded differences inequality \citep[Theorem~2.9.1]{vershynin2018} then gives $\E[|Z_M-Z_\infty|^3\mid
X,Y]=O(M^{-3/2})$. Together with the bounds above on $\E|Z_\infty-\Delta_n|^3$ and
$\sigma_M^2$, this gives $\beta_{3,M}=O(1)$.

By Theorem~\ref{thm:scalar-power}, the one-sided test is consistent
if and only if $n\Delta_n\to\infty$ and $nM\Delta_n^2\to\infty$.
At $\Delta_n=n^{-2/3}$, this is equivalent to $\kappa>1/3$. At $\kappa=1/3$, $n^{1/3}\sigma_M^2\to v_1$, so the standardized
signal tends to $1/\sqrt{v_1}$.
At $\kappa=1/4$, the standardized signal decreases at rate
$n^{-1/24}$, so power approaches the nominal level slowly.
At $\Delta_n=n^{-1}$, the standardized signal is
$1/\sqrt{n\sigma_M^2}$. Here $n\sigma_M^2$ tends to infinity for $0<\kappa<1$, to $v_0+v_1$ for $\kappa=1$, and to $v_0$ for $\kappa>1$. Hence \eqref{eq:scalar-power-approx} gives one-sided power tending to $\alpha$ for $0<\kappa<1$ and to a limit strictly between $\alpha$ and one for each $\kappa\ge1$.

\subsection{Choice of $M$ in the Gaussian experiment}
\label{app:gaussian-pilot-M}

We apply the pilot rule in Appendix~\ref{app:pilot-choice-M} to the two Gaussian generators in \eqref{eq:num-l2-gaussian}, using the same Laplace kernel with bandwidth $\sigma\approx1.43$ as in
Table~\ref{tab:num-main-gaussian}.
We take the
five values of $n$ in Table~\ref{tab:num-main-gaussian} and choose
$a_n$ so that $\Delta_n=n^{-2/3}$. By Lemma~\ref{lem:scalar-variance},
the variance due to finite generation is at most $10\%$ of the variance
with infinitely many draws if
\begin{equation}\label{eq:gaussian-pilot-budget}
  \frac{a_1}{M}+\frac{a_2}{M(M-1)}\leq 0.1a_0.
\end{equation}
Let $M_n^*$ be the smallest integer $M\geq2$ satisfying
\eqref{eq:gaussian-pilot-budget}. We compute $M_n^*$ by numerical
integration of the population moments in \eqref{eq:second_moments}. At $n=8000$, increasing $M$ from $200$ to $M_n^*=1340$  reduces the standard error of $\widehat\Delta$ by about $19\%$.
Starting from $1340$ draws, the most we could gain by increasing $M$ further is another $5\%$ reduction in standard error.

Within each repetition, we use the first $n_{\rm p}$ pilot observations
and the first $2k$ draws per generator at each pilot covariate, with
$n_{\rm p}\in\{500,1000\}$ and $k\in\{10,20,30\}$.
Let $\widehat M_n$ be the number of draws selected by the rule in
Appendix~\ref{app:pilot-choice-M} with $\eta=0.1$ and $M_{\max}=n$.
If $\widehat a_0\leq0$ or no $2\leq M\leq n$ meets the estimated
variance criterion, we set $\widehat M_n=n$.

Table~\ref{tab:gaussian-pilot-M} reports the mean ratio
$\widehat M_n/M_n^*$ over 1,000 repetitions. For $n\leq2000$ and
$k=20$, the mean ratio ranges from $1.01$ to $1.07$ across the two
pilot sample sizes. The choice of $k$ matters more when the risk gap
is smaller. At $n=8000$ and $n_{\rm p}=500$, increasing $k$ from 10
to 20 reduces the mean ratio from $1.83$ to $1.38$. Increasing $k$
to 30 reduces it further to $1.14$ and requires $50\%$ more pilot
draws than $k=20$.

\begin{table}[!tb]
\centering\footnotesize
\caption{Pilot choice of $M$ in the Gaussian experiment at $\Delta_n=n^{-2/3}$
and $\eta=0.1$. Entries are the mean of $\widehat M_n/M_n^*$ over 1,000 repetitions.
Parentheses give the Monte Carlo standard error of the mean, computed as the
sample standard deviation of the ratios divided by $\sqrt{1{,}000}$.}
\label{tab:gaussian-pilot-M}
\setlength{\tabcolsep}{3pt}
\begin{tabular}{@{}rr*{6}{c}@{}}
\toprule
 & & \multicolumn{3}{c}{$n_{\rm p}=500$} & \multicolumn{3}{c}{$n_{\rm p}=1000$}\\
\cmidrule(lr){3-5}\cmidrule(lr){6-8}
$n$ & $M_n^*$ & $k=10$ & $k=20$ & $k=30$ & $k=10$ & $k=20$ & $k=30$\\
\midrule
500 & 215 & 1.036 (0.008) & 1.028 (0.006) & 1.016 (0.005) & 1.013 (0.005) & 1.010 (0.004) & 1.005 (0.003)\\
1000 & 339 & 1.069 (0.011) & 1.040 (0.007) & 1.021 (0.005) & 1.026 (0.007) & 1.014 (0.005) & 1.006 (0.004)\\
2000 & 535 & 1.159 (0.018) & 1.071 (0.010) & 1.034 (0.007) & 1.063 (0.011) & 1.026 (0.006) & 1.011 (0.005)\\
4000 & 846 & 1.389 (0.035) & 1.147 (0.017) & 1.063 (0.010) & 1.168 (0.021) & 1.054 (0.009) & 1.023 (0.006)\\
8000 & 1340 & 1.831 (0.058) & 1.384 (0.036) & 1.144 (0.019) & 1.488 (0.044) & 1.132 (0.017) & 1.051 (0.009)\\
\bottomrule
\end{tabular}
\end{table}

\subsection{Two-generator Bernoulli design}
  \label{app:bernoulli-design}
  The Bernoulli counterpart has no covariates:
  \[
  P=Q_1=\operatorname{Bernoulli}(1/4),\qquad
  Q_2=\operatorname{Bernoulli}(1/4+t_n),\qquad t_n=n^{-1/3},
  \]
with response kernel $K(y,z)=\mathbf1\{y=z\}$. Since $Q_1=P$, the risk difference is $\Delta_n=b_n^2=2t_n^2$. The results use $n=250,16000$ and $M\in\{10,n\}$, with $R=B=2000$.
Gaussian multiplier sums are sampled jointly using their empirical covariance.
Paired and MSP use the one-sided decision rules and variance conventions of the Gaussian power experiment in Appendix~\ref{app:two-generator-design}. The MSP cutoff is the 1,800th smallest of the 2,000 multiplier maxima.

Table~\ref{tab:app-bernoulli-local-power} reports power to detect $d_1<d_2$. Here $a_0=16t_n^2p(1-p)$ with $p=1/4$, and $a_1$ has a positive
limit, so \eqref{eq:scalar-variance} gives
$\sigma_M^2\asymp t_n^2+M^{-1}$. From $n=250$ to $n=16000$, the estimated power of Paired falls from 51.25\% to 28.75\% at
$M=10$ and rises from 86.05\% to 100\% at $M=n$. The gap $\Delta_n=2n^{-2/3}$ shrinks
faster than the paired standard error at $M=10$ and more slowly at $M=n$. The standard
errors are of orders $n^{-1/2}$ and $n^{-5/6}$, respectively
(Lemma~\ref{lem:scalar-variance}). The MSP half-width remains of
order $n^{-1/2}$ at both budgets because the marginal score variances stay bounded away from zero.

  \begin{table}[!tb]
  \centering\footnotesize
 \caption{Power (\%) of the one-sided tests to detect $d_1<d_2$ in the Bernoulli experiment
with $\Delta_n=2n^{-2/3}$. Each $(n,M)$ setting uses 2,000 evaluation
repetitions. Brackets give pointwise 95\% Wilson intervals.}
  \label{tab:app-bernoulli-local-power}
  \setlength{\tabcolsep}{6pt}
\begin{tabular*}{0.70\linewidth}{@{\extracolsep{\fill}}rrcc@{}}
  \toprule
  $n$ & $M$ & Paired & MSP\\
  \midrule
  250 & 10 & 51.25 [49.06, 53.44] & 5.00 [4.13, 6.04]\\
  250 & $n$ & 86.05 [84.46, 87.50] & 19.70 [18.02, 21.50]\\
  16000 & 10 & 28.75 [26.81, 30.77] & 0.00 [0.00, 0.19]\\
  16000 & $n$ & 100.00 [99.81, 100.00] & 0.00 [0.00, 0.19]\\
  \bottomrule
  \end{tabular*}
  \end{table}

\section{Implementation and numerical conventions}
\label{app:sec:implementation}
We use the same evaluation pairs and the complete scores in \eqref{eq:score} for all
procedures. The separate DGP4 reference calculation uses
common random numbers across generators (Appendix~\ref{app:dgp4-reference}). Appendices~\ref{app:two-generator-design} and~\ref{app:bernoulli-design}
give the calibration settings for the Gaussian and Bernoulli two-generator experiments, respectively.
Appendix~\ref{app:benchmark-implementations} describes the calibration of the simultaneous procedures and their benchmarks. Rank bounds count only the pairwise orderings that a procedure reports directly. For example, reports $A\to B$ and $B\to C$ alone add no $A\to C$ comparison to the rank calculation. Interval coverage, directional error, rank coverage and minimizer retention are evaluated as separate events.

We generate $nLM$ responses. Direct evaluation of the scores in \eqref{eq:score} requires $O(nLM^2)$ kernel evaluations. For a scalar response and a Laplace kernel, we can compute the scores exactly in $O(nLM\log M)$ time by sorting the draws. Multiplying the $B\times n$ multiplier matrix by the centered
$n\times L$ candidate-score matrix before taking pairwise differences costs $O(BnL+BL^2)$ after variances are formed, instead of $O(BnL^2)$. Candidate-specific generation costs are additional. For Algorithm~\ref{alg:optimality}, the observed and bootstrap maxima over each comparison set can be computed once; each subsequent stage takes the bootstrap maximum over the remaining generators and a sample quantile, with at most $L$ deletion stages.

MSP uses the same observations, draws and multipliers and calibrates
\[
\max_{\ell:\widehat v_\ell>0}\left|\frac{\sum_i\mathcal{E}_i(S_{i\ell}-\overline S_\ell)}{\sqrt{n\widehat v_\ell}}\right|,
\]
with the convention $0/0=0$. For the one-sided test in \eqref{eq:scalar-hypothesis}, we use the
empirical $(1-2\alpha)$ quantile of the displayed maximum over the two
generators. For simultaneous inference, we use its empirical
$(1-\alpha)$ quantile over all $L$ generators, including when we
report results for a particular pair.

If all marginal empirical
variances are zero, the MSP cutoff is zero.

\subsection{Marginal-score projection (MSP) and paired interval widths}
\label{app:sec:m1-algebra}
For simultaneous comparisons, we use the projection of
Section~\ref{sec:m1-main} with joint calibration over all $L$
generators. Write $\widehat{\Cov}(S_\ell,S_k)=n^{-1}\sum_i(S_{i\ell}-\overline S_\ell)(S_{ik}-\overline S_k)$. The empirical contrast variance is $\widehat v_{\ell k}=\widehat v_\ell+\widehat v_k-2\widehat{\Cov}(S_\ell,S_k)$.
MSP forms intervals $J_\ell=[\overline S_\ell\pm h_\ell]$ for the
$L$ expected scores, with
$h_\ell=c_{B,\alpha}^{\rm MSP}\sqrt{\widehat v_\ell/n}$.
The common cutoff is the empirical $(1-\alpha)$ quantile of the
maximum absolute Studentized marginal-score multiplier statistic
over all $L$ generators. Since $\Delta_{\ell k}=\E S_{i\ell}-\E S_{ik}$,
MSP projects $J_\ell$ and $J_k$ to the interval
$J_\ell-J_k=[\widehat\Delta_{\ell k}\pm(h_\ell+h_k)]$.
 Let $H_{\ell k}^{\rm MSP}=h_\ell+h_k$ and let $H_{\ell k}^{\rm pair}$ denote the half-width of the paired interval in \eqref{eq:interval}. When both marginal variances and the contrast variance are positive,
\begin{equation}\label{eq:ratio}
\frac{H_{\ell k}^{\rm MSP}}{H_{\ell k}^{\rm pair}}
=\frac{c_{B,\alpha}^{\rm MSP}}{c_{B,\alpha}^{\rm abs}}
\frac{\sqrt{\widehat v_\ell}+\sqrt{\widehat v_k}}{\sqrt{\widehat v_{\ell k}}}.
\end{equation}
The second factor in \eqref{eq:ratio} is at least one by the
triangle inequality. For fixed marginal variances, positive
covariance reduces the paired standard error. Thus the comparison of Paired single-step with MSP in
Section~\ref{sec:num-directions} reflects both the standard-error
ratio and the critical-value ratio in \eqref{eq:ratio}. Comparing
Paired stepdown with Paired single-step isolates the gain from
recalibration after rejections.

\subsection{Paired benchmark calibration}
Paired Bonferroni and Paired Holm use the same Studentized pairwise
score differences as the paired multiplier procedures. Write $z_u$ for the $u$th standard normal quantile.

For the $J=L(L-1)/2$ unordered pairs, Paired Bonferroni uses the same paired standard errors as in \eqref{eq:interval}, with the two-sided cutoff $z_{1-\alpha/(2J)}$. If the empirical variance of a score difference is zero, we take its interval to be
$\mathbb R$. If the marginal noncoverage probabilities sum to at most $\alpha+o(1)$, a union bound gives asymptotic simultaneous coverage of at least $1-\alpha$, regardless of dependence among the estimated differences. It suffices that the absolute errors in the marginal normal approximations sum to $o(1)$. For growing $J$, this argument requires checking that the sum still tends to zero.

For the $H=L(L-1)$ ordered hypotheses, Paired Holm applies Holm's
adjustment to the one-sided normal $p$-values. Paired Bonferroni
rejects when $\widehat v_h>0$ and $T_h>z_{1-\alpha/H}$.
For Paired Bonferroni, a vanishing sum of the absolute errors in
the marginal null-tail approximations is sufficient for asymptotic familywise error control.

\smallskip\noindent\textbf{Scope of the numerical evidence.}
The controlled studies assess calibration at the reported finite settings. In DGP2, each candidate law converges in total variation to
$P(\cdot\mid X)$ at every covariate as $n\to\infty$. Total variation
is bounded by one, so the convergence also holds in expectation over
$X$. By Appendix~\ref{app:proof:scalar-generation-limit},
$a_{\ell k}\to\kappa_*>0$ for each pair, with positivity as in the
Gaussian experiment in Appendix~\ref{app:two-generator-design}.
There are only ten generators. Thus, by \eqref{eq:varU}, for all
sufficiently large $n$,
$\min_{\ell\ne k}\sigma_{\ell k}^2\geq\kappa_*/(2M)$.
At each fixed budget $M=50,200,2000$, the bounded scores therefore give Assumption~\ref{ass:tails}(a). For the other designs, the
numerical summaries alone do not establish the variance and tail
conditions. In DGP3, two of the ten generators attain the minimum risk. We record how often each method retains both and how many generators it retains on average. The DGP4 reference diagnostics measure agreement with an independent Monte Carlo reference, rather than population error control. Appendices~\ref{app:results-dgp3} and~\ref{app:results-dgp4} give the counting rules and Monte Carlo uncertainty for these comparisons.

\section{Numerical results for multiple generators}
Tables~\ref{tab:app-results-dgp1}--\ref{tab:app-results-dgp4} summarize the results by design. Table~\ref{tab:comparison-methods} describes the procedures used for pairwise comparisons and minimizer retention.

\subsection{Multiple-generator designs and comparison methods}
\label{app:designs}
  Unless stated otherwise, we use the complete kernel score in
\eqref{eq:score} for each generator, a Laplace response kernel
and $\alpha=0.05$. Let $L$ denote the number of candidate generators, $R$ the number of evaluation repetitions, and $B$ the number of multiplier replicates per repetition. We use $n$ and $M$ as in Section~\ref{sec:simulations}. We fix the generators and kernel before evaluation. Conditional on the generators and the evaluation covariates, the draws are independent across generators and independent of the observed
responses. All reported rates are expressed as percentages, with brackets denoting pointwise 95\% Wilson intervals for binomial proportions.

  In the tables, CI means confidence interval and SE means standard error. Interval widths reported in $10^{-2}$ risk units equal $100$ times their values on the squared ECMMD scale. Throughout, Wilson intervals quantify Monte Carlo uncertainty across repetitions rather than statistical uncertainty for individual risk differences.

  \subsubsection{DGP1 and DGP2: scalar candidate families}
  \label{app:dgp1-design}\label{app:dgp2-design}
  DGP1 and DGP2 use the evaluation law in \eqref{eq:num-gaussian-data}. In DGP1 all $L=18$ generators have the true conditional law. DGP2 has ten candidates
  \[
  \begin{aligned}
  Q_{\ell,n}(\cdot\mid X)&=N\{(1+v_\ell n^{-1/4})m(X),0.5^2\},\\
  v&=(0.4,0.8,1.2,-1.2,1.6,2,2.05,2.5,3,-3).
  \end{aligned}
  \]
  By \eqref{eq:num-l2-distance}, risk increases with $|v_\ell|$. Thus $G_1$ uniquely minimizes risk, $d_3=d_4$ and $d_9=d_{10}$. Of the 43 strict orderings, $d_6<d_7$ is the prespecified close pair. DGP1 calibration and the ten-candidate DGP2 study use $R=10000$ and $B=5000$. At $n=2000$, DGP2 uses $M=200$ for directions and ranks and compares $M=50,200,2000$ for intervals. Across these three budgets, we share the evaluation samples and multiplier draws, using the first $M$ draws from a common sequence of $2000$ generated responses per generator and covariate. DGP1 calibration uses $M=50$ and a Laplace bandwidth of $\sigma=1.4310032$. The DGP1 joint minimizer comparison uses the same bandwidth at $n=2000$, $M=200$ and $R=B=2000$.

  \smallskip\noindent\textbf{Calibration and near-best populations.}
  The distinct equal-risk design consists of $L=18$ laws $N\{m(X)+0.5X_{\ell+2},0.5^2\}$, whereas the four-generator design uses $N\{m(X)+c_0v_\ell m(X),0.5^2\}$ with $c_0=2000^{-1/4}$ and $v=(-1,1,2,2.05)$. In the 18-generator design, translation invariance of the Laplace
kernel implies that the conditional squared MMD depends only on
the shift $0.5X_{\ell+2}$. These shifts have the same distribution for all $\ell$, so the 18 risks are equal. In the four-generator design, $v_1=-1$ and $v_2=1$ yield an exact tie, while $v_3=2$ and $v_4=2.05$ create a small nonzero risk gap. Both calibration studies use $n\in\{500,1000,2000\}$, $M=50$, $R=10000$, and $B=5000$.

  The six-generator minimizer design uses the same Gaussian family with $v=(0.4,0.5,1.25,23/12,31/12,3.25)$, so that $G_1$ uniquely minimizes risk and $G_2$ has the next-smallest risk. DGP2, the tied/near-tied population, and the near-best population use the Laplace bandwidth from Appendix~\ref{app:two-generator-design}. The 18 distinct equal-risk generators use the same bandwidth as DGP1.

  \subsubsection{DGP3: multivariate distributional defects}
  \label{app:dgp3-settings}
For the evaluation law in \eqref{eq:DGP3_XY}, define
\begin{align*}
\begin{split}
&\bigl[R_p(\rho)\bigr]_{jk}=\rho^{|j-k|},\qquad
\mu_p(X)=(X_1+X_2^2/2)u_1+\sin(X_3+X_4)u_2,\\
&s(X)=0.60+0.15|X_5|,\qquad a(X)=0.80+0.20|X_6|.
\end{split}
\end{align*}
  Here $\varepsilon=\sqrt{3/W}\,Z$, $Z\sim N(0,I_p)$, $W\sim\chi^2_5$, and $S$ takes values $\pm 1$ with equal probability, with $X,Z,W,S$ mutually independent. The first three orthonormal vectors of the type-II discrete cosine transform (DCT-II) are $u_{1j}=p^{-1/2}$ and $u_{r+1,j}=\sqrt{2/p}\cos\{\pi r(j-1/2)/p\}$, $r=1,2$.

  Generators $G_1$ and $G_2$ both have conditional law $P(\cdot\mid X)$ and use independent draws. Candidates $G_3,G_4$ add mean shifts $0.10u_1,0.25u_1$; $G_5,G_6$ multiply $s(X)$ by $1.05,1.20$; $G_7,G_8$ replace the correlation parameter by $0.40,0.20$; $G_9$ replaces $\varepsilon$ by $N(0,I_p)$ noise; and $G_{10}$ replaces $S$ by $0.4S+\sqrt{1-0.4^2}Z_0$, with independent $Z_0\sim N(0,1)$.

  All six minimizer procedures use the same 10,000 independent evaluations at $p=30$, $n=2000$, $M=200$ and $B=2000$. The kernel is $K(y,u)=\frac13\sum_{h\in\mathcal H_p}\exp(-\|y-u\|/h)$, with $\mathcal H_p=\{h_p/2,h_p,2h_p\}$ and $h_p$ the median pairwise Euclidean distance in an independent pilot sample of $2{,}000$ true responses, which yields $h_{30}\approx 5.43852$ at $p=30$.

  \subsubsection{DGP4: fitted conditional generators}
We generate the training and evaluation data from \eqref{def:DGP4_XY}. Each of the 20 cohorts contains $2000$ observations, randomly split into $1600$ training and $400$ validation observations. We standardize the covariates and response using the training means and sample standard deviations (floored at $10^{-8}$), and transform generated responses back to the original scale.

\smallskip \noindent \textbf{Generator families.}
The six generator families are mixture density networks (MDN) \citep{bishop1994}, conditional neural spline flows (NSF) \citep{durkan2019,winkler2019}, conditional flow matching (CFM) \citep{lipman2023}, diffusion-based regression \citep{han2022}, Engression \citep{shen2025}, and conditional Wasserstein generative adversarial networks with gradient penalty (cWGAN-GP) \citep{gulrajani2017}. Because Engression and cWGAN-GP generate samples without an explicit conditional density, the common kernel score allows us to compare them directly with the density-based generators.

  We fit the DGP4 generators with Adam and full 1600-row batches: learning rates are $3\times10^{-4}$ for MDN, NSF, Engression and CFM, $10^{-3}$ for diffusion, and $10^{-4}$ with $\beta=(0.5,0.9)$ for cWGAN-GP. For NSF, gradient norms are clipped at 5.

  Table~\ref{tab:app-dgp4-training} lists the 18 DGP4 generators and the ten SDSS generator variants. In the table, $K$ denotes the number of Gaussian mixture components for MDN, while ReLU, SiLU, and LeakyReLU refer to the standard neural activations. For diffusion and CFM, DDIM denotes the denoising diffusion implicit model sampler, and the DDIM and Euler step counts specify the number of discretization steps per generated draw.

  \begin{table}[!tb]
  \centering\fontsize{10}{12}\selectfont
  \caption{DGP4 generator architectures and variant settings for DGP4 and SDSS.}
  \label{tab:app-dgp4-training}
  \setlength{\tabcolsep}{4pt}\renewcommand{\arraystretch}{1.04}
  \begin{tabular*}{\linewidth}{@{\extracolsep{\fill}}>{\raggedright\arraybackslash}p{0.12\linewidth}>{\raggedright\arraybackslash}p{0.38\linewidth}>{\raggedright\arraybackslash}p{0.235\linewidth}>{\raggedright\arraybackslash}p{0.21\linewidth}@{}}
  \toprule
  Family & Architecture & DGP4 variants & SDSS variants\\
  \midrule
  MDN & Two 128-unit ReLU layers & $K=1,5,20$ components & $K=5,20$ components\\
  NSF & Two 128-unit ReLU layers; rational-quadratic spline & $2,8,32$ bins & $8,32$ bins\\
  CFM & Three 128-unit SiLU layers; variance-preserving path & Euler steps $1,10,50$ & Euler steps $10,100$\\
  Diffusion & Three 128-unit SiLU layers; 64-dimensional sinusoidal \mbox{time embedding} & DDIM steps $10,20,50$ & DDIM steps $20,100$\\
  Engression & Two 128-unit ReLU layers; Gaussian noise at hidden layers and output & Noise dimension $1,4,16$ & Noise dimension $4,16$\\
  cWGAN-GP & Generator and critic: two 128-unit LeakyReLU$(0.2)$ layers; \mbox{latent dimension 8} & Snapshots at $200,800,3200$ epochs & ---\\
  \bottomrule
  \end{tabular*}
  \end{table}

  \begingroup\spacingset{1.25}
  For validation, MDN and NSF use negative log-likelihood (NLL), CFM uses flow-matching loss, and Engression uses the energy score. We train each of these four families for up to 400 epochs with early stopping after 40 epochs without an improvement exceeding $10^{-7}$. For diffusion, we run 400 updates and evaluate the validation mean squared error (MSE) of the predicted noise every 20 steps. For each of these five families, we use the checkpoint selected on the validation sample. Within each cohort, we vary the number of Euler steps for a single fitted CFM network and the number of DDIM steps for a single fitted diffusion network. For cWGAN-GP, we take three checkpoints from one
training run with five critic steps per generator step and a gradient penalty of 10. Within each cohort, evaluation uses $R=500$, $n=2000$ and $B=500$, with $M=200$ for directions and $M=2000$ for interval widths and minimizer sets. We use the Laplace kernel $K(y,u)=\exp(-|y-u|/\sigma)$, setting $\sigma\simeq 1.58618$ to the median absolute difference of randomly paired responses from an independent pilot sample of $10^6$ observations.

  \smallskip\noindent\textbf{Independent reference.}
  \label{app:dgp4-reference}
  Each cohort's reference uses $N_{\rm ref}=10^6$ independent covariates and $m=M_{\rm ref}=2000$ conditional draws per true or candidate law. Given the covariate, true draws $Y_r^{(j)}$ are independent of candidate draws $U_{ra}^{(j)}$. Candidate comparisons share the true-response draws and use common random numbers across candidate streams. An unbiased row estimate of the conditional squared MMD is
  \[
  \begin{aligned}
  \widehat d_{ra}^{\rm ref}
  =\frac{\sum_{j\ne k}\{K(Y_r^{(j)},Y_r^{(k)})+K(U_{ra}^{(j)},U_{ra}^{(k)})\}}{m(m-1)}
  \quad-\frac2{m^2}\sum_{j,k}K(Y_r^{(j)},U_{ra}^{(k)}).
  \end{aligned}
  \]
  For each pair of candidates $(a,b)$, let $s_{ab}^{\rm ref}$ denote the sample standard deviation of $D_{r,ab}^{\rm ref}=\widehat d_{rb}^{\rm ref}-\widehat d_{ra}^{\rm ref}$ across the $N_{\rm ref}$ reference covariates (with variance divisor $N_{\rm ref}-1$), giving a paired Monte Carlo SE of $s_{ab}^{\rm ref}/\sqrt{N_{\rm ref}}$. Within each cohort, we construct two-sided Bonferroni intervals over all 153 pairs at nominal familywise level $0.001$. Pairs whose intervals exclude zero are certified in the corresponding direction, whereas those whose intervals contain zero remain unresolved. Table~\ref{tab:app-results-dgp4}(a) reports the recovery of these reference-certified orderings.

 In 18 of the 20 cohorts, only one generator has no competitor that the reference certifies as having smaller risk. In each of the other two cohorts, two generators satisfy this condition. Each cohort has a unique candidate with the smallest estimated reference risk.
We report the percentage of evaluations in which the retained set omits
that candidate.\par
  \endgroup

  \subsubsection{Calibration and comparison methods}
  \label{app:benchmark-implementations}

  Table~\ref{tab:comparison-methods} uses $D_{i,ka}=S_{ik}-S_{ia}$ to compare target $a$ with competitor $k$. A positive expected contrast means that $k$ has lower risk than $a$. Write $T_{ka}$ for the Studentized mean and $Z_{ka}^{(b)}$ for its centered Gaussian multiplier replicate. The competitor set $J_a$ contains the generators $k\ne a$ with positive estimated contrast variance. The candidate statistics are $T_a=\max_{k\in J_a}T_{ka}$ and $W_a^{(b)}=\max_{k\in J_a}Z_{ka}^{(b)}$. A candidate with an empty competitor set is retained. For Screened CVC, $L_c$ counts the candidate score columns that remain after merging exact duplicates and removing columns with a constant score deficit relative to a competitor.
  \begin{table}[!tb]
  \centering\fontsize{10}{11}\selectfont
  \caption{Comparison procedures based on kernel scores and their calibration settings.}
  \label{tab:comparison-methods}
  \setlength{\tabcolsep}{4pt}\renewcommand{\arraystretch}{1.03}
  \begin{tabular*}{\linewidth}{@{\extracolsep{\fill}}>{\raggedright\arraybackslash}p{0.213\linewidth}>{\raggedright\arraybackslash}p{0.768\linewidth}@{}}
  \toprule
  Method & Target and construction\\
  \midrule
  Paired intervals/\newline Paired single-step & Simultaneous intervals use the maximum absolute multiplier cutoff over Studentized unordered contrasts. For $\Delta_{\ell k}=d_k-d_\ell$, a positive lower endpoint gives $d_\ell<d_k$, and a negative upper endpoint gives $d_k<d_\ell$. Constant contrasts stay unresolved.\\[2pt]
  MSP & To obtain the marginal score half-widths $h_a$, calibrate the maximum absolute Studentized marginal-score multiplier statistic at its empirical $(1-2\alpha)$ quantile over both generators for the one-sided two-generator test, or at its empirical $(1-\alpha)$ quantile over all $L$ generators for simultaneous inference.

The projected interval for $d_a-d_k$ has half-width $h_a+h_k$. Retain $a$ if no competitor $k$ yields a positive lower endpoint for $d_a-d_k$. A constant marginal score has zero half-width.\\[2pt]
Paired stepdown & Update the cutoff over the remaining ordered hypotheses after each
rejection step. Use the reported orderings to form the rank sets in
\eqref{eq:ranks}.\\[2pt]
Optimality stepdown & Recalibrate the cutoff using the candidate maxima for the
generators still under consideration. Keep each competitor set $J_a$ fixed.\\[2pt]
  Pairwise rank-one & Retain a generator if its Paired stepdown rank set in \eqref{eq:ranks} includes one.\\[2pt]
  Paired Holm /\newline Paired Bonferroni & Adjust one-sided normal tests over all ordered pairs. Paired Bonferroni also gives two-sided simultaneous contrast intervals over unordered pairs.\\[2pt]
  Candidate Holm & For joint minimizer retention, compute $p_a=B^{-1}\sum_b\mathbf1\{W_a^{(b)}>T_a\}$ on unscreened blocks, with $p_a=1$ for empty blocks. Adjust the $L$ candidate $p$-values by Holm's method and retain candidates with adjusted $p$-values above $\alpha$.\\[2pt]
  Kim--Ramdas~\citep{kimramdas2025} & Split the rows of the loss matrix $\ell_{ia}=-S_{ia}$ at random into equal test and selection sets $D_1,D_2$. For each target $a$, the plug-in rule uses the second half of $D_2$ to select the competitor $b\ne a$ with the lowest mean loss. On the first half ($m$ rows), let $\bar w,s_w$ be the mean and standard deviation (divisor $m$ for the variance) of $w_i=\ell_{ia}-\ell_{ib}$. Set $p_{\rm pre}=1-\Phi(\sqrt m\,\bar w/s_w)$, or $p_{\rm pre}=1$ if $s_w=0$. Let $s$ count targets with $p_{\rm pre}\ge |D_2|^{-1/2}$. For each original target, reselect its competitor on all of $D_2$, compute the one-sided $p$-value on $D_1$ by the same rule and retain the target if $p\ge\alpha/\max(1,s)$.\\[2pt]
  Screened CVC~\citep{lei2020} & Candidatewise retention with $\delta=\alpha/10$ and final level $\alpha-3\delta=0.035$. Use variance divisor $n-1$. Merge duplicates and drop candidates with a fixed score deficit to a competitor. Retain a sole survivor. For $L_c>1$, use $z=\Phi^{-1}\{1-\delta/(L_c-1)\}$ and $c=z/\sqrt{1-z^2/n}$, with $c=\infty$ if $z^2\ge n$. Form observed and multiplier maxima over contrasts with observed Studentized values above $-2c$. Retain if the strict upper-tail $p$-value exceeds $\alpha-3\delta$. \mbox{Duplicates share decisions.}\\[2pt]
  \bottomrule
  \end{tabular*}
  \end{table}

Within each repetition, $N_{\rm miss}$ and $V_1$ denote the numbers of missed risk-difference intervals and false reported orderings respectively, giving joint noncoverage $\bP(N_{\rm miss}\ge 1)$ and false-ordering probability $\bP(V_1\ge 1)$. Joint rank coverage occurs when every rank set contains its full population rank range. For a procedure returning a retained set $\widehat{\mathcal B}$, the probability of excluding any generator in the population minimizer set $\mathcal B^\star$ is $\bP(\mathcal B^\star\not\subseteq\widehat{\mathcal B})$, and the mean retained count is the average cardinality of $\widehat{\mathcal B}$.

  The default multiplier calibration in Table~\ref{tab:comparison-methods} uses a shared $B\times n$ matrix of independent standard normal draws and variance divisor $n$. Both stepdown procedures use the empirical-CDF quantile in Section~\ref{sec:method} and the rejection rules in Algorithms~\ref{alg:ordinary} and~\ref{alg:optimality}.

Paired stepdown targets the probability of reporting any false ordering,
and Optimality stepdown targets the probability of excluding any population
minimizer. Under the assumptions of Theorem~\ref{thm:simultaneous-summary},
both error probabilities are asymptotically bounded by $\alpha$ as $n$ and
$B$ tend to infinity.

\subsection{DGP1 and related Gaussian calibration designs}
Table~\ref{tab:app-results-dgp1}(a) compares joint noncoverage of the
paired simultaneous intervals with the probability that Paired stepdown
reports any false ordering. In DGP1, all 18 generators have the true
conditional law. A second population has 18 distinct laws with equal
risk (Appendix~\ref{app:dgp1-design}). In the first two populations, all risk differences are zero. Paired stepdown reports a false ordering exactly when at least one interval excludes zero at the first step, so the probability of any false ordering equals the joint noncoverage probability. In the four-generator population, an interval can miss a nonzero risk difference yet correctly identify its sign. At $n=2000$, joint noncoverage is 5.25\% and
the probability of any false ordering is 2.22\% in that population. At $n=1000$, the common error rate for the 18 distinct equal-risk
laws is 5.56\%.
In the four-generator design, joint noncoverage is 5.48\%, while the frequency of any false ordering
is 2.16\%.

Table~\ref{tab:app-results-dgp1}(b) concerns DGP1 alone. All 18 generators minimize risk. Optimality stepdown and Pairwise rank-one exclude at least one minimizer in the same 5.35\% of repetitions. With all 18 risks
tied, this event occurs for both procedures whenever their common
first step rejects at least one comparison.

\begin{table}[!tb]
\centering\footnotesize
\caption{DGP1 and related Gaussian calibration designs. In (a),
joint noncoverage means that at least one paired simultaneous
interval misses its risk difference. A false ordering occurs when
Paired stepdown reverses a strict ordering or orders a tied pair.
In (b), all 18 generators minimize risk, so any exclusion omits
a minimizer. Brackets give pointwise 95\% Wilson intervals.}
\label{tab:app-results-dgp1}
\setlength{\tabcolsep}{4pt}
\textit{(a) DGP1 and related calibration populations, $M=50$, $R=10{,}000$ (\%)}\par\smallskip
\begin{fitwidth}\begin{tabular}{@{}llrrr@{}}
\toprule
Population & Error event & $n=500$ & $n=1000$ & $n=2000$\\
\midrule
DGP1 ($L=18$, all laws equal $P$) & Both events coincide & 5.32 [4.90, 5.78] & 5.30 [4.88, 5.76] & 5.20 [4.78, 5.65]\\
Distinct equal-risk laws ($L=18$) & Both events coincide & 5.22 [4.80, 5.67] & 5.56 [5.13, 6.03] & 5.08 [4.67, 5.53]\\
One tied pair and one close pair ($L=4$) & Joint noncoverage & 5.19 [4.77, 5.64] & 5.48 [5.05, 5.94] & 5.25 [4.83, 5.70]\\
 & Any false ordering & 1.91 [1.66, 2.20] & 2.16 [1.89, 2.46] & 2.22 [1.95, 2.53]\\
\bottomrule
\end{tabular}\end{fitwidth}
\par\medskip
\textit{(b) DGP1 minimizer retention, $n=2000$, $M=200$, $R=2000$}\par\smallskip
\begin{tabular*}{.88\linewidth}{@{\extracolsep{\fill}}lrr@{}}
\toprule
Method & Exclusion (\%) & Mean retained\\
\midrule
Optimality stepdown & 5.35 [4.45, 6.42] & 17.934\\
Pairwise rank-one & 5.35 [4.45, 6.42] & 17.935\\
MSP & 0.00 [0.00, 0.19] & 18.000\\
Kim--Ramdas & 3.95 [3.18, 4.90] & 17.943\\
Candidate Holm & 4.85 [3.99, 5.88] & 17.942\\
Screened CVC & 36.45 [34.37, 38.58] & 17.340\\
\bottomrule
\end{tabular*}
\end{table}

\subsection{DGP2 and a related minimizer experiment}
\label{app:frozen-minimizers}
In Table~\ref{tab:app-results-dgp2}(a), ten generators give 43 strict
orderings and two tied pairs. A false ordering occurs whenever a procedure reverses a strict ordering or orders a tied pair. For each procedure, we report the mean percentage of the 43 strict orderings recovered per repetition and the percentage of repetitions in which it reports $d_6<d_7$. Joint rank coverage requires all ten sets to contain their full population rank ranges. Mean cardinality averages the number of ranks per set over generators and repetitions. Its Monte Carlo SE is the sample standard deviation of the 10,000
within-repetition means divided by $\sqrt{10{,}000}$. Paired Bonferroni uses level $\alpha/90$
for each of the 90 ordered hypotheses.

Paired stepdown gains 0.34 percentage points over Paired single-step
in strict-pair recovery
and 1.33 points in close-pair recovery. These
intervals use paired differences across the 10,000 repetitions and a
Student-$t_{9999}$ critical value. By \eqref{eq:ranks}, joint rank coverage can fail only if a procedure reports a false ordering. In these repetitions the two events have the same observed frequency for each procedure.

Panel (b) holds $n$ fixed and varies $M$ for the same ten generators. We use the same observations and multiplier draws at all three budgets, with generator draws as in Appendix~\ref{app:dgp2-design}. We average interval widths over the 45 unordered pairs and all repetitions.
 Paired Bonferroni uses level $\alpha/45$ for each interval. Increasing $M$ from 50 to 2000 reduces the mean width of the
paired intervals by about 18\%. At each of the three budgets,
the intervals cover all 45 risk differences in about 95\% of
repetitions.

\smallskip\noindent\textbf{Six-generator minimizer experiment.}
Panel (c) reports results for the six-generator design in Appendix~\ref{app:dgp2-design}, whose conditional laws remain fixed as $M$ varies. $G_1$ uniquely minimizes risk and $G_2$ has the next-smallest risk. Increasing $M$ from 2 to 1000 raises the frequency with which
Optimality stepdown excludes $G_2$, the closest competitor, from
1.60\% to 99.45\%. Its exclusion rate for the unique minimizer
$G_1$ is at most 0.30\% at each of the five budgets.

\begin{table}[!tb]
\centering\footnotesize
\caption{DGP2 and a separate minimizer experiment at $n=2000$.
Panels (a) and (b) use 10,000 repetitions. In (a), recovery concerns
the 43 strict orderings or the close pair $d_6<d_7$, and coverage
is joint over all ten rank sets. Parentheses give the Monte Carlo
SE for mean cardinality. In (b), noncoverage is joint over all
45 pairs, and width is averaged over these pairs. In (c), $G_1$
minimizes risk among six generators and $G_2$ has the next smallest
risk, with $R=B=2000$ per budget. Brackets give pointwise 95\%
Wilson intervals.}\label{tab:app-results-dgp2}
\setlength{\tabcolsep}{4pt}
\textit{(a) DGP2 pairwise comparisons and rank sets, $M=200$}\par\smallskip
\begin{fitwidth}\begin{tabular}{@{}lrrrrr@{}}
\toprule
 & \multicolumn{3}{c}{Pairwise orderings (\%)} & \multicolumn{2}{c}{Rank sets}\\
\cmidrule(lr){2-4}\cmidrule(l){5-6}
Method & \shortstack{Any false\\ordering} & \shortstack{Strict-pair\\recovery}
 & \shortstack{Close-pair\\recovery} & \shortstack{Joint\\coverage (\%)} & \shortstack{Mean\\cardinality}\\
\midrule
Paired stepdown & 1.16 [0.97, 1.39] & 99.09 & 96.98 [96.63, 97.30] & 98.84 & 1.475 (0.001127)\\
Paired single-step & 0.58 [0.45, 0.75] & 98.75 & 95.65 [95.23, 96.03] & 99.42 & 1.506 (0.001261)\\
Paired Holm & 0.26 [0.18, 0.38] & 98.15 & 92.51 [91.98, 93.01] & 99.74 & 1.558 (0.001366)\\
Paired Bonferroni & 0.12 [0.07, 0.21] & 97.69 & 89.85 [89.24, 90.43] & 99.88 & 1.599 (0.001345)\\
MSP & 0.03 [0.01, 0.09] & 84.92 & 0.00 [0.00, 0.04] & 99.97 & 2.696 (0.001632)\\
\bottomrule
\end{tabular}\end{fitwidth}
\par\medskip
\textit{(b) DGP2 joint noncoverage (\%) and mean interval width ($10^{-2}$ risk units)}\par\smallskip
\begin{fitwidth}\begin{tabular}{@{}rrrrrrr@{}}
\toprule
& \multicolumn{2}{c}{Paired intervals} & \multicolumn{2}{c}{Paired Bonferroni} & \multicolumn{2}{c}{MSP}\\
\cmidrule(lr){2-3}\cmidrule(lr){4-5}\cmidrule(l){6-7}
$M$ & Noncoverage & Width & Noncoverage & Width & Noncoverage & Width\\
\midrule
50 & 4.96 [4.55, 5.40] & 2.457 & 2.08 [1.82, 2.38] & 2.724 & 0.07 [0.03, 0.14] & 5.007\\
200 & 5.15 [4.73, 5.60] & 2.204 & 1.46 [1.24, 1.71] & 2.561 & 0.06 [0.03, 0.13] & 4.848\\
2000 & 5.14 [4.72, 5.59] & 2.021 & 0.85 [0.69, 1.05] & 2.501 & 0.08 [0.04, 0.16] & 4.783\\
\bottomrule
\end{tabular}\end{fitwidth}
\par\medskip
\textit{(c) Minimizer retention and exclusion of $G_2$ in the separate six-generator population}\par\smallskip
\begin{fitwidth}\begin{tabular}{@{}lrrrr@{}}
\toprule
Method & $M$ & $G_1$ excluded (\%) & Mean retained & $G_2$ excluded (\%)\\
\midrule
Optimality stepdown & 2 & 0.30 [0.14, 0.65] & 2.140 & 1.60 [1.14, 2.25]\\
 & 10 & 0.05 [0.01, 0.28] & 1.965 & 3.45 [2.74, 4.34]\\
 & 50 & 0.00 [0.00, 0.19] & 1.828 & 17.20 [15.61, 18.92]\\
 & 200 & 0.00 [0.00, 0.19] & 1.366 & 63.45 [61.32, 65.53]\\
 & 1000 & 0.00 [0.00, 0.19] & 1.006 & 99.45 [99.02, 99.69]\\
\addlinespace[2pt]
Pairwise rank-one & 2 & 0.20 [0.08, 0.51] & 2.159 & 1.10 [0.73, 1.66]\\
 & 10 & 0.00 [0.00, 0.19] & 1.972 & 2.75 [2.12, 3.56]\\
 & 50 & 0.00 [0.00, 0.19] & 1.863 & 13.75 [12.31, 15.33]\\
 & 200 & 0.00 [0.00, 0.19] & 1.411 & 58.85 [56.68, 60.99]\\
 & 1000 & 0.00 [0.00, 0.19] & 1.006 & 99.35 [98.89, 99.62]\\
\bottomrule
\end{tabular}\end{fitwidth}
\end{table}

\Needspace{.43\textheight}
\subsection{Minimizer retention in DGP3}
\label{app:results-dgp3}

The ten multivariate generators in Appendix~\ref{app:dgp3-settings} include two population risk minimizers, $G_1$ and $G_2$. Optimality stepdown retains both in 9,943 of the 10,000 evaluations, with a mean of 6.27 generators retained (SE 0.01). Table~\ref{tab:app-results-dgp3} gives the exclusion rates and retained counts for all six procedures.

\begin{table}[!htb]
\centering\footnotesize
\caption{Minimizer retention in DGP3 at $p=30$, $n=2000$, $M=200$ and $B=2000$. All six methods use the same $R=10{,}000$ independent evaluations. Exclusion is the percentage of evaluations in which the retained set omits $G_1$ or $G_2$. Brackets give pointwise 95\% Wilson intervals. Mean retained is the average number of generators retained per evaluation. Parentheses give its Monte Carlo SE, the sample standard deviation of the retained counts divided by $\sqrt R$.}
\label{tab:app-results-dgp3}
\begin{tabular*}{.84\linewidth}{@{\extracolsep{\fill}}lrr@{}}
\toprule
Method & Exclusion (\%) & Mean retained\\
\midrule
Optimality stepdown & 0.57 [0.44, 0.74] & 6.27 (0.01)\\
Pairwise rank-one & 0.42 [0.31, 0.57] & 6.31 (0.01)\\
MSP & 0.00 [0.00, 0.04] & 10.00 (0.00)\\
Kim--Ramdas & 0.96 [0.79, 1.17] & 7.17 (0.01)\\
Candidate Holm & 0.43 [0.32, 0.58] & 6.34 (0.01)\\
Screened CVC & 2.19 [1.92, 2.50] & 5.72 (0.01)\\
\bottomrule
\end{tabular*}
\end{table}

\subsection{Fitted conditional generators in DGP4}
\label{app:results-dgp4}

Within each of 20 independent training cohorts, we hold the 18 fitted
generators and reference labels fixed. The 500 evaluation samples in each cohort are drawn independently within and across cohorts. All methods use the same sample within a given cohort and repetition. In
Table~\ref{tab:app-results-dgp4}(a), recovery is the percentage of
the cohort's reference-certified orderings reported in the same
direction (Appendix~\ref{app:dgp4-reference}). The last two columns report declarations per 1,000 evaluations. The first counts reversals of reference-certified orderings, and the second counts orderings for pairs that the reference leaves unresolved.

For recovery, let $U_{cr}$ be the percentage of cohort $c$'s
reference-certified orderings recovered in evaluation $r$. For
mean retained, let $U_{cr}$ be the number of generators retained.
We average the 500 evaluations within each cohort and give the
20 cohorts equal weight. Let $s_c^2$ be the sample variance of the
500 values in cohort $c$. Conditional on the fitted generators and
reference labels, the Monte Carlo SE of the reported mean is
$\frac{1}{20}\left(\sum_{c=1}^{20}\frac{s_c^2}{500}\right)^{1/2}$. A single evaluation can contribute several declarations.

In panel (b), each method averages the interval widths over all 153 unordered pairs within each evaluation, then over the 500 evaluations within each cohort and finally over the 20 equally weighted cohorts. All three use the larger
budget $M=2000$. In panel (c), the reference minimizer is the generator
with the smallest estimated reference risk in its cohort. Exclusion
is the percentage of evaluations in which the reported set omits
that generator. For each comparator, the table reports the mean number retained by Optimality stepdown minus the mean number retained by that comparator. The intervals use the 20 paired cohort differences and a Student-$t_{19}$ critical value. Optimality stepdown and
Pairwise rank-one both retain the reference minimizer in every evaluation.
Optimality stepdown retains 0.232 fewer generators on average than Pairwise rank-one.

For Candidate Holm, let $K_a$ be the number of multiplier replicates exceeding the observed statistic for generator $a$. Replacing $K_a/500$ with $(K_a+1)/501$ prior to the Holm adjustment enlarges the retained set in 257 of the $10{,}000$ evaluations, which raises the mean retained count slightly from 2.240 to 2.268 while still retaining the reference minimizer in every evaluation.

\begin{table}[!tb]
\centering\footnotesize
\caption{DGP4 at $n=2000$, with 500 evaluations per cohort and
$B=500$ multipliers. Recovery in (a) uses reference-certified
pairs. Mean width in (b) uses all 153 pairs. The Monte Carlo SEs
for recovery (percentage points) and mean retained condition on the
fitted generators and reference labels. SEs for declaration rates, exclusion rates and differences in mean
retained use variation across the 20 cohorts. In (c), exclusion concerns the generator
with the smallest estimated reference risk. Differences in mean
retained are Optimality stepdown minus the row method, with paired
95\% intervals across cohorts.}
\label{tab:app-results-dgp4}
\setlength{\tabcolsep}{4pt}
\textit{(a) Reference agreement, $M=200$}\par\smallskip
\begin{fitwidth}\begin{tabular}{@{}lrrr@{}}
\toprule
& & \multicolumn{2}{c}{Declarations per 1,000 evaluations}\\
\cmidrule(l){3-4}
Method & \shortstack{Certified-pair\\recovery (\%)}
       & \shortstack{Opposite a certified\\ordering}
       & \shortstack{On a pair unresolved\\by the reference}\\
\midrule
Paired stepdown    & 87.90 (0.0148) & 0.8 (0.3) & 1.9 (0.7)\\
Paired single-step & 87.30 (0.0146) & 0.7 (0.3) & 1.1 (0.4)\\
Paired Holm        & 86.79 (0.0145) & 0.3 (0.2) & 0.7 (0.3)\\
Paired Bonferroni  & 86.13 (0.0145) & 0.3 (0.2) & 0.5 (0.2)\\
MSP                & 74.45 (0.0167) & 0.0 (0.0) & 0.0 (0.0)\\
\bottomrule
\end{tabular}\end{fitwidth}
\par\medskip
\textit{(b) Mean simultaneous interval width ($10^{-2}$ risk units), $M=2000$}\par\smallskip
\begin{tabular*}{.80\linewidth}{@{\extracolsep{\fill}}rrr@{}}
\toprule
Paired intervals & Paired Bonferroni & MSP\\
\midrule
3.909 & 4.241 & 6.101\\
\bottomrule
\end{tabular*}
\par\medskip
\textit{(c) Reference-minimizer exclusion and mean retained, $M=2000$}\par\smallskip
\begin{fitwidth}\begin{tabular}{@{}lrrrr@{}}
\toprule
Method & \shortstack{Mean\\retained} &
\shortstack{Exclusion\\(\%)} &
\shortstack{Difference in\\mean retained} & \shortstack{95\% interval\\for difference}\\
\midrule
Optimality stepdown & 2.167 (0.006143) & 0.00 (0.00) & --- & ---\\
Pairwise rank-one & 2.399 (0.006164) & 0.00 (0.00) & -0.232 (0.022) & $[-0.277,-0.186]$\\
MSP & 4.894 (0.006143) & 0.00 (0.00) & -2.726 (0.164) & $[-3.069,-2.383]$\\
Kim--Ramdas & 2.411 (0.007726) & 0.20 (0.11) & -0.244 (0.033) & $[-0.312,-0.175]$\\
Candidate Holm & 2.240 (0.006271) & 0.00 (0.00) & -0.073 (0.009) & $[-0.093,-0.053]$\\
Screened CVC & 1.893 (0.005471) & 0.08 (0.04) & 0.274 (0.032) & $[0.208,0.341]$\\
\bottomrule
\end{tabular}\end{fitwidth}
\end{table}

\section{Supporting real-data results}
\label{app:real-data}

For each evaluation galaxy $i$, its observed redshift and the $M$ draws
from generator $j$ give one score $S_{ij}$ in \eqref{eq:score}.
We compare two generators by averaging their score differences over
the same galaxies. In both applications we use an equally weighted
mixture of Laplace kernels with bandwidths $h_0/2$, $h_0$ and $2h_0$.
We take $h_0$ to be the median positive absolute difference among
$200{,}000$ pairs of standardized training redshifts. This gives
$h_0\simeq1.01$ for SDSS and $h_0\simeq0.588$ for GalaxiesML.

For Paired stepdown and Optimality stepdown, the primary analyses use $B=1{,}000$
Gaussian multiplier vectors. In each vector we draw one independent
weight per galaxy and use that weight for all generators evaluated on
the galaxy. We calibrate each procedure separately at each SDSS input
dimension and within each GalaxiesML generator family. We apply Algorithms~\ref{alg:ordinary} and~\ref{alg:optimality} with $\alpha=0.05$. Table~\ref{tab:comparison-methods} describes the
benchmark procedures.

\subsection{SDSS photometric redshifts}

\subsubsection{Galaxy sample and candidate generators}

We match the SDSS DR18 tables \texttt{SpecObj} and \texttt{PhotoPrimary}
on \texttt{bestObjID=objID}~\citep{almeida2023}. We require clean
photometry, no redshift warning, $0.01\leq z_{\rm spec}\leq0.60$,
finite nonnegative redshift error and valid measurements of the 30 common covariates. For duplicate photometric identifiers we keep the record with the smallest redshift error, breaking ties by the smallest \texttt{specObjID}. From the resulting $1{,}778{,}483$ galaxies, we
sample without replacement within 100 strata formed by crossing deciles of redshift and extinction-corrected $r$-band magnitude. We allocate counts proportionally by the largest-remainder method. Both dimensions use the same disjoint training, validation, test and reference samples
of $20{,}000$, $5{,}000$, $20{,}000$ and $80{,}000$ galaxies. The
reference sample combines two disjoint draws of $40{,}000$ with the same stratum quotas. Within each sample, we average the score differences over galaxies, so each stratum contributes in proportion to its sample count.

Each of the five bands ($u,g,r,i,z$) contributes a model magnitude
corrected for extinction, its error, a Petrosian radius, a de Vaucouleurs
profile weight, and exponential and de Vaucouleurs profile radii. We
require model magnitudes above $-9000$, nonnegative errors, positive
radii and profile weights in $[0,1]$. The 60 covariates also include
point-spread function, Petrosian and composite model magnitudes and
their errors. The 100 covariates further include fiber magnitudes and
their errors, radii enclosing 50\% and 90\% of the Petrosian flux,
and axis ratios and radius errors for the two fitted profiles. We
replace invalid entries in the added columns with training medians,
apply $\log(1+x)$ to errors and radii, and clip covariates at their
training 0.5th and 99.5th percentiles. We standardize the covariates
and spectroscopic redshift using the training sample.

At each dimension we use Optuna to screen 100 configurations per
network~\citep{akiba2019optuna}. Table~\ref{tab:sdss-generator-families}
lists the eight networks and their samplers. We refit
the baseline and the two best nonbaseline configurations from scratch
and select the refit with the lowest validation loss. For mixture
density networks (MDN) and neural spline flows (NSF) we use conditional
negative log likelihood. Engression uses the energy score. Conditional
flow matching (CFM) and diffusion use mean squared error for velocity
and noise prediction, respectively. Within each dimension
the two CFM samplers share a fitted network, as do the two diffusion
samplers. Evaluating each of those two networks at two step counts
gives ten generators in total.

\begin{table}[!tb]
\centering\footnotesize
\caption{SDSS generators at each input dimension. Each row gives a
family, its two candidate IDs and the network or sampler settings that
distinguish them. K counts Gaussian components, b counts spline bins,
z gives the noise dimension and s counts sampling steps per draw.
The IDs apply to both samples and both dimensions.}
\label{tab:sdss-generator-families}
\setlength{\tabcolsep}{4pt}
\begin{fitwidth}
\begin{tabular}{@{}ll>{\raggedright\arraybackslash}p{.46\linewidth}@{}}
\toprule
Family & Candidate IDs (variants) & Network and sampler\\
\midrule
MDN~\citep{bishop1994} & L01 (K5), L02 (K20) & Two ReLU layers, 5 or 20 Gaussian components\\
NSF~\citep{durkan2019,winkler2019} & L03 (b8), L04 (b32) & Two ReLU layers, 8 or 32 rational quadratic spline bins\\
Engression~\citep{shen2025} & L05 (z4), L06 (z16) & Two ReLU layers with Gaussian noise in the hidden layers and at the output, noise dimension 4 or 16\\
CFM~\citep{lipman2023} & L07 (s10), L08 (s100) & Three SiLU layers, variance-preserving path, 10 or 100 Euler steps\\
Diffusion~\citep{han2022} & L09 (s20), L10 (s100) & Three SiLU layers, 64-dimensional sinusoidal time embedding, 20 or 100 DDIM steps\\
\bottomrule
\end{tabular}
\end{fitwidth}
\end{table}

\subsubsection{Pairwise comparisons and rank sets}
\label{sec:sdss-full-pool-scores}

The five procedures in Table~\ref{tab:sdss-direction-ranks} are those
of Section~\ref{sec:num-directions}. Paired stepdown updates its
cutoff after rejections and Paired single-step uses the initial cutoff.
Paired Holm and Paired Bonferroni adjust tests of the same score
differences. Marginal-score projection (MSP) projects simultaneous
intervals for individual mean scores to intervals for their differences.
All five use the same $M=500$ draws per generator per test galaxy,
with independent generation streams across generators.

For each input dimension, the table reports how many of the 45 pairs
each procedure orders and how many of the ten generators can still
rank first. A generator can rank first if none of the reported
orderings places a competitor ahead of it, as in \eqref{eq:ranks}.
At $d_X=60$, Paired single-step already places MDN-K20 ahead of all
nine competitors, while MSP leaves seven generators that can rank
first. At $d_X=100$, four can rank first under each of the four paired
procedures. The additional ordering from Paired stepdown over Paired
single-step places NSF-b32 ahead of CFM-s10.

The two CFM samplers use the same fitted network within each dimension,
so their comparison isolates the number of Euler steps per draw.
We subtract the risk for 100 steps from that for 10 steps. In units of
$10^{-3}$, the estimated difference is $1.972$ at $d_X=60$ and $-0.160$
at $d_X=100$. The corresponding Paired single-step intervals are
$[1.363,2.581]$ and $[-0.768,0.448]$, simultaneous at the nominal
95\% level over all 45 pairs within each dimension. The first interval
favors 100 steps, and the second includes zero.

Our theory assumes i.i.d. evaluation pairs. Since the SDSS design
fixes the stratum counts, we also compute standard errors and
multiplier statistics after centering the scores within each of the 85 nonempty test strata. We keep the original mean differences and multipliers, use
$n$ as the variance divisor and apply no finite-population correction.
Centering within strata gives the same Paired stepdown orderings at
both dimensions as centering over the full test sample.

\begin{table}[!tb]
\centering\footnotesize
\caption{SDSS test-sample comparisons with kernel scores. At each
input dimension $d_X$, the two entries in each row count the pairs
ordered out of 45 and the generators whose rank set includes first
place out of ten. Table~\ref{tab:sdss-fullpool} gives the individual
Paired stepdown rank sets.}
\label{tab:sdss-direction-ranks}
\setlength{\tabcolsep}{6pt}
\begin{tabular}{@{}lrrrr@{}}
\toprule
 & \multicolumn{2}{c}{$d_X=60$} & \multicolumn{2}{c}{$d_X=100$}\\
\cmidrule(lr){2-3}\cmidrule(l){4-5}
Method & \shortstack{Pairs\\resolved} & \shortstack{Generators that\\can rank first}
       & \shortstack{Pairs\\resolved} & \shortstack{Generators that\\can rank first}\\
\midrule
Paired stepdown   & 37 & 1 & 28 & 4\\
Paired single-step & 37 & 1 & 27 & 4\\
Paired Holm       & 36 & 1 & 27 & 4\\
Paired Bonferroni & 34 & 3 & 27 & 4\\
MSP               & 18 & 7 & 13 & 8\\
\bottomrule
\end{tabular}
\end{table}

\subsubsection{Minimizer retention on the test and reference samples}
\label{sec:sdss-reference}

We use the $80{,}000$ reference galaxies for a second assessment of
the same fitted generators. We keep the kernel fixed and use
$M_{\rm ref}=1{,}000$ draws per generator per galaxy, with independent
generation streams and multipliers between the test and reference
samples. On the reference sample, Optimality stepdown retains MDN-K20
alone at $d_X=60$ and MDN-K20 and NSF-b32 at $d_X=100$.
Table~\ref{tab:sdss-reference-screening} compares each test-sample
procedure with these reference decisions. For example, $7/8$ means
that Optimality stepdown reproduces seven of the eight reference
exclusions at $d_X=100$. It retains MDN-K20 and NSF-b32 on both
samples and also retains MDN-K5 on the test sample.

We compare the six procedures in Section~\ref{sec:num-minimizers} on the same SDSS test scores, using the calibration settings in Table~\ref{tab:comparison-methods}.

At $d_X=100$ on the test sample, the Paired stepdown rank set for NSF-b8 is $[1,7]$. Pairwise rank-one therefore retains NSF-b8. Optimality stepdown excludes it. Once a candidate is excluded, its optimality hypothesis drops out of the joint cutoff, although it can still serve as a competitor for the remaining candidates (Remark~\ref{rem:minimizers-ranks}). For each sample and input dimension, Optimality stepdown retains the same generators under within-stratum and full-sample centering. The test and reference samples contain 85 and 88 nonempty strata, respectively.

\begin{table}[!tb]
\centering\footnotesize
\caption{SDSS minimizer retention with kernel scores. At each input
dimension, the first column lists the generators retained on the test
sample. The fraction counts how many reference exclusions by Optimality
stepdown the indicated method reproduces, out of nine or eight. ID ranges
are inclusive (Table~\ref{tab:sdss-generator-families}). The Kim--Ramdas
row uses one fixed partition per dimension.}
\label{tab:sdss-reference-screening}
\setlength{\tabcolsep}{4pt}
\begin{fitwidth}\begin{tabular}{@{}llrlr@{}}
\toprule
 & \multicolumn{2}{c}{$d_X=60$} & \multicolumn{2}{c}{$d_X=100$}\\
\cmidrule(lr){2-3}\cmidrule(l){4-5}
Method & Retained on test & \shortstack{Exclusions\\reproduced}
       & Retained on test & \shortstack{Exclusions\\reproduced}\\
\midrule
Optimality stepdown & L02 & 9/9 & L01, L02, L04    & 7/8\\
Candidate Holm      & L02 & 9/9 & L01--L04          & 6/8\\
Pairwise rank-one   & L02 & 9/9 & L01--L04          & 6/8\\
MSP                 & L01--L05, L07, L08 & 3/9 & L01--L08 & 2/8\\
Kim--Ramdas           & L02 & 9/9 & L01--L04, L06--L08 & 3/8\\
Screened CVC        & L02 & 9/9 & L01, L02, L04    & 7/8\\
\bottomrule
\end{tabular}\end{fitwidth}
\end{table}

Kim--Ramdas uses $10{,}000$ test galaxies to select competitors and the
other $10{,}000$ to test the selected comparisons
(Table~\ref{tab:comparison-methods}). On the reported splits, two
candidates pass preliminary screening at $d_X=60$ and six at $d_X=100$.
To assess sensitivity to this choice of halves, we repeat Kim--Ramdas
on 200 random partitions of the same test scores. At $d_X=60$, 75
partitions retain MDN-K20 alone and the median number retained is two.
At $d_X=100$, the number retained ranges from three to eight, with
median five. Only eight partitions reproduce the full seven-generator
set in the table, but all 200 retain MDN-K20 and NSF-b32, and 197
also retain MDN-K5.

\subsubsection{Sensitivity to the scoring rule}

For the continuous ranked probability score (CRPS)~\citep{pasquet2019photoz,treyer2024photoz},
we use the same fits, draws and multipliers as for the kernel score and
calibrate each rule separately. Let $Y_i$ be the standardized redshift
of galaxy $i$ and $\widetilde Y_{ijm}$ the $m$th draw from generator $j$
on the same scale. Its finite-ensemble CRPS is
\[
 C_{ij}=\frac{1}{M}\sum_{m=1}^M |\widetilde Y_{ijm}-Y_i|
 -\frac{1}{M(M-1)}\sum_{1\leq m<m'\leq M}|\widetilde Y_{ijm}-\widetilde Y_{ijm'}|.
\]
We use $-C_{ij}$ in the tests so that higher scores favor a generator.

On the test sample, Paired stepdown resolves four fewer pairs with
CRPS than with the kernel score at each dimension
(Table~\ref{tab:sdss-test-score-comparison}). On the reference sample
both scoring rules give MDN-K20 the best empirical mean score and
NSF-b32 the second best at both dimensions.

The retained sets also depend on the scoring rule. At $d_X=60$,
Optimality stepdown retains MDN-K20 alone on the test sample with the
kernel score and also retains MDN-K5 and NSF-b32 with CRPS. On the
larger reference sample it retains MDN-K20 alone with either score.
At $d_X=100$, the reference analysis also retains NSF-b32 with the
kernel score.

\begin{table}[!tb]
\centering\footnotesize
\caption{SDSS sensitivity to the scoring rule. Each row gives one
score at one input dimension $d_X$. The Paired stepdown and MSP
columns count the test-sample pairs ordered out of 45. The last
two columns list the generators retained by Optimality stepdown on
the test and reference samples.}
\label{tab:sdss-test-score-comparison}
\setlength{\tabcolsep}{5pt}
\begin{fitwidth}\begin{tabular}{@{}rlrr>{\raggedright\arraybackslash}p{.26\linewidth}>{\raggedright\arraybackslash}p{.19\linewidth}@{}}
\toprule
 & & \multicolumn{2}{c}{Pairs resolved} & \multicolumn{2}{c}{Generators retained}\\
\cmidrule(lr){3-4}\cmidrule(l){5-6}
$d_X$ & Score & \shortstack{Paired\\stepdown} & MSP & Test & Reference\\
\midrule
60  & Kernel & 37 & 18 & MDN-K20 & MDN-K20\\
    & CRPS   & 33 & 14 & MDN-K5, MDN-K20, NSF-b32 & MDN-K20\\
100 & Kernel & 28 & 13 & MDN-K5, MDN-K20, NSF-b32 & MDN-K20, NSF-b32\\
    & CRPS   & 24 & 12 & MDN-K5, MDN-K20, NSF-b32, CFM-s10 & MDN-K20\\
\bottomrule
\end{tabular}\end{fitwidth}
\end{table}

\subsection{GalaxiesML image encoders}
\label{app:galaxiesml}

\subsubsection{Image representations and generator fits}
\label{app:galaxiesml-settings}

GalaxiesML v6.1 provides five-band $127\times127$-pixel images and
spectroscopic redshifts for $286{,}401$ galaxies~\citep{do2024galaxiesml,do2024release,aihara2019hscpdr2}.
Records sharing a spectroscopic identifier or lying within
$0.5$ arcseconds enter the same split. We use $150{,}000$ galaxies for
training and $60{,}000$ for validation. To split the held-out sample into equal halves for Kim--Ramdas, we use a hash of the galaxy identifiers to omit one of the $76{,}401$ galaxies. We evaluate all fits on the remaining $76{,}400$ galaxies.

Let $X$ denote the three-channel image and $Y$ the standardized spectroscopic
redshift. Each encoder $e$ supplies a feature vector $f_e(X)$. We fit
each generator conditional on these features and evaluate it against
the same conditional law of $Y$ given the full image $X$.

To construct $X$, we map the $i,r,g$ bands to red, green and
blue~\citep{astropyrgb}.
In each band we subtract the median of the 12-pixel border and truncate
negative values at zero. We estimate noise by $1.4826$ times the median
absolute deviation of the border intensities~\citep{rousseeuw1993mad}.
The common noise scale $\sigma$ is the median positive band estimate,
with floor $10^{-8}$, also used if all estimates are zero. We rescale
the three channels together, mapping their mean intensity $I$ to
$\operatorname{asinh}\{I/(2\sigma)\}/\operatorname{asinh}(10)$~\citep{lupton2004rgb}.
If the largest channel value exceeds one, we divide all three channels
by that value before 8-bit conversion.

Table~\ref{tab:galaxiesml-encoders} identifies the frozen encoder
weights and features. E1--E7 resize the full image to $224\times224$.
E8 and E10 resize to $256\times256$ and E9 to $232\times232$ before
taking a $224\times224$ center crop~\citep{torchvisionweights}. We use
each encoder's prescribed interpolation and normalization, and
standardize its features and the redshift using training means and
standard deviations.

\begin{table}[!tb]
\centering\footnotesize
\caption{Frozen GalaxiesML image encoders. Each row gives the encoder
ID, its name and pretrained weights, the number of features per image
and the encoder output used as $f_e(X)$. [CLS] denotes the classification
token.}
\label{tab:galaxiesml-encoders}
\setlength{\tabcolsep}{5pt}
\begin{fitwidth}\begin{tabular}{@{}llrl@{}}
\toprule
ID & Encoder and weights & Dimension & Feature used \\
\midrule
E1 & \href{https://huggingface.co/facebook/dinov2-small/tree/ed25f3a31f01632728cabb09d1542f84ab7b0056}{DINOv2 ViT-S/14}~\citep{oquab2024dinov2} & 384 & [CLS] token \\
E2 & \href{https://huggingface.co/openai/clip-vit-base-patch32/tree/3d74acf9a28c67741b2f4f2ea7635f0aaf6f0268}{CLIP ViT-B/32}~\citep{radford2021clip} & 512 & Projected image embedding \\
E3 & \href{https://huggingface.co/openai/clip-vit-base-patch16/tree/57e6b9622bd450f20321a1e587a7778158ea0610}{CLIP ViT-B/16}~\citep{radford2021clip} & 512 & Projected image embedding \\
E4 & \href{https://huggingface.co/openai/clip-vit-large-patch14/tree/32bd64288804d66eefd0ccbe215aa642df71cc41}{CLIP ViT-L/14}~\citep{radford2021clip} & 768 & Projected image embedding \\
E5 & \href{https://huggingface.co/facebook/dinov2-base/tree/f9e44c814b77203eaa57a6bdbbd535f21ede1415}{DINOv2 ViT-B/14}~\citep{oquab2024dinov2} & 768 & [CLS] token \\
E6 & \href{https://huggingface.co/timm/convnextv2_tiny.fcmae/tree/719850d18d9f48ae47b32b8fd0717cd4b82a8b80}{ConvNeXt V2-Tiny FCMAE}~\citep{woo2023convnextv2} & 768 & Pre-classifier features \\
E7 & \href{https://huggingface.co/facebook/vit-mae-base/tree/25b184bea5538bf5c4c852c79d221195fdd2778d}{MAE ViT-B/16}~\citep{he2022mae} & 768 & Unmasked [CLS] token \\
E8 & \href{https://docs.pytorch.org/vision/stable/models/generated/torchvision.models.vit_b_16.html}{Supervised ViT-B/16}~\citep{dosovitskiy2021vit} (\href{https://download.pytorch.org/models/vit_b_16-c867db91.pth}{V1}) & 768 & Encoder [CLS] token \\
E9 & \href{https://docs.pytorch.org/vision/stable/models/generated/torchvision.models.swin_t.html}{Supervised Swin-T}~\citep{liu2021swin} (\href{https://download.pytorch.org/models/swin_t-704ceda3.pth}{V1}) & 768 & Normalized, spatially averaged features \\
E10 & \href{https://docs.pytorch.org/vision/stable/models/generated/torchvision.models.resnet18.html}{Supervised ResNet-18}~\citep{he2016resnet} (\href{https://download.pytorch.org/models/resnet18-f37072fd.pth}{V1}) & 512 & Spatially averaged features \\
\bottomrule
\end{tabular}\end{fitwidth}
\end{table}

For each encoder we fit a Gaussian MDN~\citep{bishop1994} and a
one-dimensional rational quadratic NSF~\citep{durkan2019,winkler2019}.
We compare the ten MDNs with one another and the ten NSFs with one
another. For each fit, Optuna evaluates 100 configurations~\citep{akiba2019optuna}.
We refit the configuration with the lowest mean validation negative
log likelihood from a new fixed initialization on the training sample
and use its best validation checkpoint. All fits have three hidden layers.
The MDNs have width 128 and the NSFs use 32 bins. With independent
generation streams across fits, we sort the $M=10{,}000$ draws per
fit per test galaxy to compute the complete Laplace score exactly
(Appendix~\ref{app:sec:implementation}).

\subsubsection{Pairwise comparisons and rank sets}

Mean test kernel scores give the same empirical ordering for 43 of
the 45 encoder pairs. MAE ViT-B/16 has the highest mean under MDN
and CLIP ViT-L/14 under NSF.

\begin{figure}[!tb]
\centering
\definecolor{gxBoth}{HTML}{48675B}
\definecolor{gxOne}{HTML}{A74A23}
\definecolor{gxOpen}{HTML}{727A77}
\definecolor{gxGuide}{HTML}{DCE2DE}
\newcommand{\gxBoth}{\textcolor{gxBoth}{\(\bullet\)}}
\newcommand{\gxOne}{\textcolor{gxOne}{\(\blacklozenge\)}}
\newcommand{\gxOpen}{\textcolor{gxOpen}{\(\circ\)}}
\newcommand{\gxCell}[3]{\put(#1,#2){\makebox(0,0){#3}}}
\newcommand{\gxRow}[2]{\put(107,#1){\makebox(0,0)[r]{\footnotesize #2}}}
\newcommand{\gxCol}[2]{\put(#1,145){\makebox(0,0)[lb]{\rotatebox{48}{\scriptsize #2}}}}
\setlength{\unitlength}{1pt}
\begin{picture}(394,209)
\gxCol{125}{MAE ViT-B/16}
\gxCol{151}{CLIP ViT-B/32}
\gxCol{177}{CLIP ViT-B/16}
\gxCol{203}{Supervised Swin-T}
\gxCol{229}{ConvNeXt V2-Tiny}
\gxCol{255}{Supervised ViT-B/16}
\gxCol{281}{DINOv2 ViT-B/14}
\gxCol{307}{DINOv2 ViT-S/14}
\gxCol{333}{Supervised ResNet-18}
\gxRow{134}{CLIP ViT-L/14}
\put(116,127){\color{gxGuide}\linethickness{.3pt}\line(1,0){226}}
\gxCell{125}{134}{\gxOne}
\gxCell{151}{134}{\gxBoth}
\gxCell{177}{134}{\gxBoth}
\gxCell{203}{134}{\gxBoth}
\gxCell{229}{134}{\gxBoth}
\gxCell{255}{134}{\gxBoth}
\gxCell{281}{134}{\gxBoth}
\gxCell{307}{134}{\gxBoth}
\gxCell{333}{134}{\gxBoth}
\gxRow{118}{MAE ViT-B/16}
\put(142,111){\color{gxGuide}\linethickness{.3pt}\line(1,0){200}}
\gxCell{151}{118}{\gxBoth}
\gxCell{177}{118}{\gxBoth}
\gxCell{203}{118}{\gxBoth}
\gxCell{229}{118}{\gxBoth}
\gxCell{255}{118}{\gxBoth}
\gxCell{281}{118}{\gxBoth}
\gxCell{307}{118}{\gxBoth}
\gxCell{333}{118}{\gxBoth}
\gxRow{102}{CLIP ViT-B/32}
\put(168,95){\color{gxGuide}\linethickness{.3pt}\line(1,0){174}}
\gxCell{177}{102}{\gxOpen}
\gxCell{203}{102}{\gxOpen}
\gxCell{229}{102}{\gxBoth}
\gxCell{255}{102}{\gxBoth}
\gxCell{281}{102}{\gxBoth}
\gxCell{307}{102}{\gxBoth}
\gxCell{333}{102}{\gxBoth}
\gxRow{86}{CLIP ViT-B/16}
\put(194,79){\color{gxGuide}\linethickness{.3pt}\line(1,0){148}}
\gxCell{203}{86}{\gxOpen}
\gxCell{229}{86}{\gxBoth}
\gxCell{255}{86}{\gxBoth}
\gxCell{281}{86}{\gxBoth}
\gxCell{307}{86}{\gxBoth}
\gxCell{333}{86}{\gxBoth}
\gxRow{70}{Supervised Swin-T}
\put(220,63){\color{gxGuide}\linethickness{.3pt}\line(1,0){122}}
\gxCell{229}{70}{\gxBoth}
\gxCell{255}{70}{\gxBoth}
\gxCell{281}{70}{\gxBoth}
\gxCell{307}{70}{\gxBoth}
\gxCell{333}{70}{\gxBoth}
\gxRow{54}{ConvNeXt V2-Tiny}
\put(246,47){\color{gxGuide}\linethickness{.3pt}\line(1,0){96}}
\gxCell{255}{54}{\gxBoth}
\gxCell{281}{54}{\gxBoth}
\gxCell{307}{54}{\gxBoth}
\gxCell{333}{54}{\gxBoth}
\gxRow{38}{Supervised ViT-B/16}
\put(272,31){\color{gxGuide}\linethickness{.3pt}\line(1,0){70}}
\gxCell{281}{38}{\gxBoth}
\gxCell{307}{38}{\gxBoth}
\gxCell{333}{38}{\gxBoth}
\gxRow{22}{DINOv2 ViT-B/14}
\put(298,15){\color{gxGuide}\linethickness{.3pt}\line(1,0){44}}
\gxCell{307}{22}{\gxBoth}
\gxCell{333}{22}{\gxBoth}
\gxRow{6}{DINOv2 ViT-S/14}
\put(324,-1){\color{gxGuide}\linethickness{.3pt}\line(1,0){18}}
\gxCell{333}{6}{\gxBoth}
\end{picture}\par\smallskip
{\small \gxBoth\ Both families (41 pairs)\qquad
 \gxOne\ NSF only (1 pair)\qquad
 \gxOpen\ Neither family (3 pairs)}
\caption{GalaxiesML pairwise comparisons with Paired stepdown.
Each cell compares two encoders within each generator family using
one multiplier per galaxy. A filled circle means that
both families support smaller ECMMD risk for the fit using the row
encoder than for the fit using the column encoder. A diamond gives
the same direction under NSF only. An open circle marks a pair that
neither family resolves. Table~\ref{tab:galaxiesml-encoders} identifies
the encoder weights.}
\label{fig:galaxiesml-directions}
\end{figure}
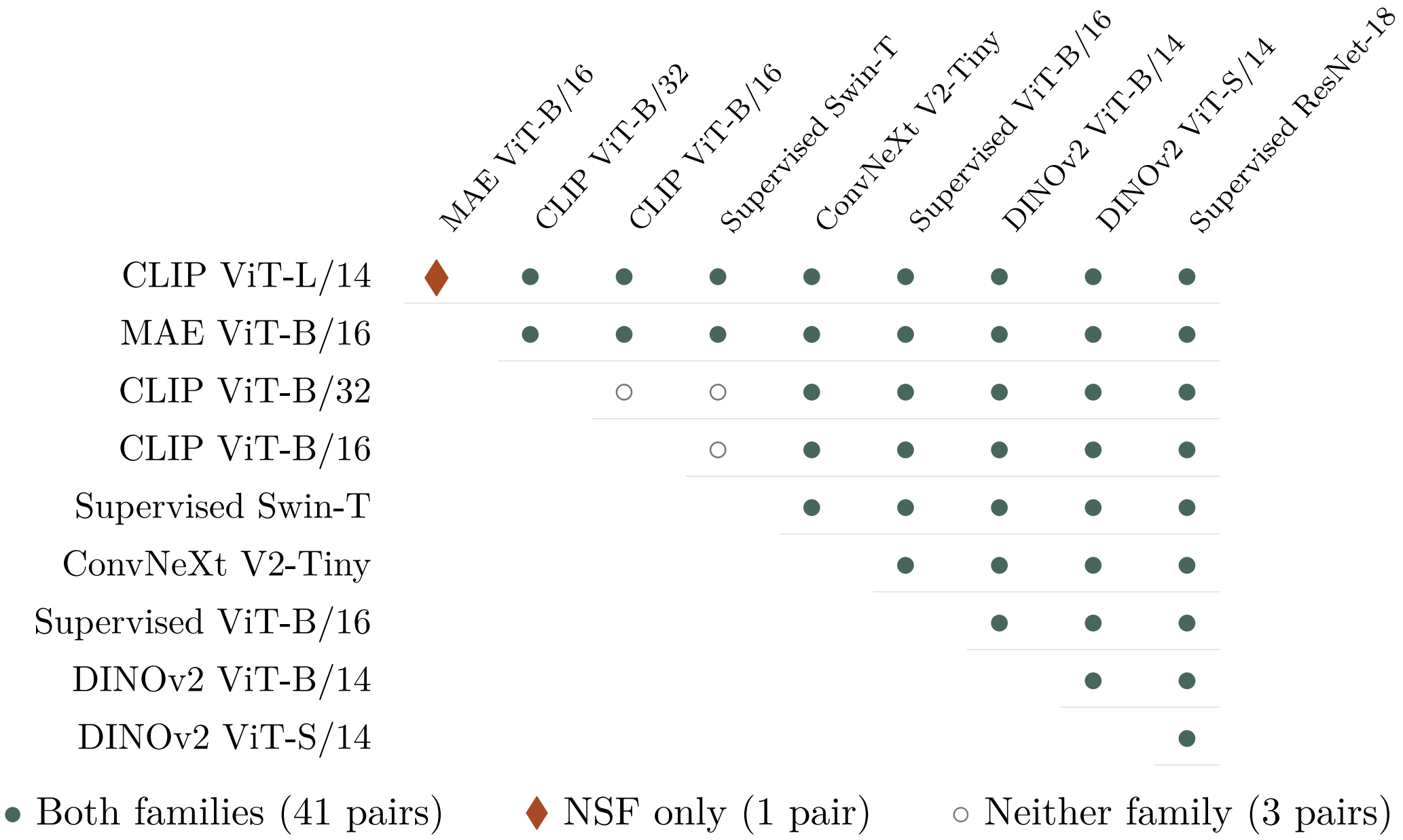

Figure~\ref{fig:galaxiesml-directions} compares the orderings that
Paired stepdown supports in the two families. We use the same
multiplier weights for the same galaxies in both analyses and
calibrate each family separately. Paired stepdown reports 41 orderings in the same direction under MDN and NSF. Under NSF it
also places CLIP ViT-L/14 ahead of MAE ViT-B/16, giving them ranks one and two, respectively. Under MDN either can rank first. Neither family orders the three pairs among CLIP ViT-B/32, CLIP ViT-B/16 and
Supervised Swin-T. Each of these encoders can rank third through
fifth, and the remaining five each have a single rank in both
families (Table~\ref{tab:galaxiesml-encoder-ranks-main}).

Paired single-step and Paired Holm give the same rank sets as Paired
stepdown throughout. Paired Bonferroni differs only for CLIP ViT-L/14
and MAE ViT-B/16 under NSF, where both have rank set $\{1,2\}$.
MSP leaves more ranks possible for several fits
(Table~\ref{tab:galaxiesml-rank-sets}). For example, under NSF,
CLIP ViT-L/14 can rank first or second, and MAE ViT-B/16 can rank
anywhere from first to fifth.

\begin{table}[!tb]
\centering\footnotesize
\caption{Nominal 95\% simultaneous rank sets from MSP. Each row
identifies one encoder from Table~\ref{tab:galaxiesml-encoders}.
The MDN and NSF columns rank its fit among the ten in that family.
An interval includes every integer rank between its endpoints, with
rank~1 denoting the smallest risk.}
\label{tab:galaxiesml-rank-sets}
\setlength{\tabcolsep}{8pt}
\begin{tabular}{@{}llcc@{}}
\toprule
ID & Encoder & MDN & NSF\\
\midrule
E4 & CLIP ViT-L/14 & $[1,3]$ & $[1,2]$\\
E7 & MAE ViT-B/16 & $[1,3]$ & $[1,5]$\\
E2 & CLIP ViT-B/32 & $[3,6]$ & $[2,5]$\\
E3 & CLIP ViT-B/16 & $[1,6]$ & $[2,5]$\\
E9 & Supervised Swin-T (V1) & $[3,6]$ & $[2,5]$\\
E6 & ConvNeXt V2-Tiny FCMAE & $[3,7]$ & $[6,7]$\\
E8 & Supervised ViT-B/16 (V1) & $[6,7]$ & $[6,7]$\\
E5 & DINOv2 ViT-B/14 & $[8,9]$ & $\{8\}$\\
E1 & DINOv2 ViT-S/14 & $[8,9]$ & $\{9\}$\\
E10 & Supervised ResNet-18 (V1) & $\{10\}$ & $\{10\}$\\
\bottomrule
\end{tabular}
\end{table}

Galaxies in the same survey patch may be dependent. We give each galaxy equal weight in the mean paired score difference.
For the sensitivity analysis, we sum the centered differences within each of the $20{,}654$ patches to estimate standard errors and use one Gaussian multiplier per patch to calibrate the stepdown cutoffs. Both families still support the 41 common orderings. NSF no longer distinguishes CLIP ViT-L/14 from MAE ViT-B/16, so either can rank first in each family.

\subsubsection{Minimizer retention}

In the primary analysis, Optimality stepdown retains the CLIP ViT-L/14
and MAE ViT-B/16 fits under MDN and only the CLIP ViT-L/14 fit under
NSF. Candidate Holm, Pairwise rank-one and Screened CVC give the
same sets. MSP also retains CLIP ViT-B/16 under MDN and MAE ViT-B/16
under NSF.

For Kim--Ramdas, we use the same split into $38{,}200$ selection galaxies
and $38{,}200$ testing galaxies in both families. Two candidates pass
preliminary screening in each family, giving a testing level of
$0.025$. Kim--Ramdas retains CLIP ViT-L/14 and MAE ViT-B/16 in both. We repeat Kim--Ramdas on 200 random splits of the test galaxies, using the same splits
for MDN and NSF. Under MDN it retains both fits on 199 splits. Under NSF it retains
both on 55 splits and CLIP ViT-L/14 alone on the other 145.

\section{Further comparisons with related work}
\label{app:sec:literature}

\smallskip \noindent \textbf{Conditional distributional fit.}
\citet*{huang2022} use a kernel score to estimate each generator's ECMMD risk up to a common term. They study how the variance of this estimator depends on the number of sampled covariate values and on how many responses are observed and generated at each value. They do not give a confidence interval or a test for the difference between two generators' ECMMD risks. We use paired score differences
to construct intervals and tests for this difference and study the power of the paired test under a common generation budget. For our MSP benchmark in Section~\ref{sec:m1-main}, we project jointly calibrated intervals for the two expected scores to an interval for the difference in ECMMD risks.

\citet*{chatterjee2024} use ECMMD to test equality of conditional laws. We test whether one generator has smaller ECMMD risk than another. The two risks can agree even when neither generator has the true conditional law. We can compare the ECMMD risks of generators fitted by, for example, joint-distribution matching \citep{zhou2023}, Wasserstein generative regression \citep{song2026}, or conditional MMD
learning \citep{chatterjee2025}. Proper scoring rules provide the broader framework for predictive-distribution evaluation \citep{gneiting2007,waghmare2026}; fair scores account for finite generated ensembles \citep{ferro2014}. \citet*{chen2024ensemble} study ensemble size and compare conditional forecasts using paired Diebold--Mariano tests of energy and variogram scores with Benjamini--Hochberg adjustment. \citet{marcotte2023} use paired score differences to study how
reliably scoring rules detect specified errors in multivariate
probabilistic forecasts. For prediction sets, \citet*{gaoreliability2026} assess performance under a coverage
constraint. For two generators, the paired test attains the minimax rate in \eqref{eq:scalar-rate}
using $M$ draws from each generator at each evaluation covariate. The matching lower
bound allows the same $2nM$ draws to be allocated adaptively.
For growing $L$, we establish asymptotic familywise error control
and give a sufficient separation rate for reporting true orderings and excluding inferior generators.

\smallskip \noindent \textbf{Relative kernel comparisons.}
\citet{bounliphone2016} test relative unconditional MMD fit while accounting for the shared reference sample. \citet{jitkrittum2018} develop localized relative-fit tests, and \citet{lim2019} extend relative kernel comparisons to model selection and multiple comparisons. Conditional ECMMD averages discrepancies between conditional laws; it can give a different ranking from comparisons of response marginals or joint covariate--response laws.

\smallskip \noindent \textbf{Conditional Kullback--Leibler comparisons.}
\citet*{gao2026} compare generators using integrated conditional
Kullback--Leibler (KL) risk. When both risks are finite, their contrast
can be written as
\begin{equation}
\delta_{\rm KL}
=\E_X\{\mathrm{KL}(P\Vert Q_2\mid X)-\mathrm{KL}(P\Vert Q_1\mid X)\}
=\E\!\left[\log\frac{q_1(Y\mid X)}{q_2(Y\mid X)}\right].
\label{eq:relative-kl-target}
\end{equation}
Here $q_j(\cdot\mid x)$ denotes the density of $Q_j(\cdot\mid x)$ with respect to a common dominating measure. The comparison requires the ratio $q_1(Y\mid X)/q_2(Y\mid X)$ at the observed responses. Implicit generators can provide draws from both conditional laws at $X_i$ without giving
us this ratio at the observed
$Y_i$~\citep{goodfellow2014,mirza2014,zhou2023,shen2025,song2026}. A finite KL risk also requires $P(\cdot\mid x)\ll Q_j(\cdot\mid x)$ for $P_X$-almost every $x$; in particular, at each such $x$, the candidate must give positive probability to every response set that has positive probability under the true conditional law. The Studentized normal comparison
requires a finite, positive variance for the log density ratio. When $Q_1=Q_2$ and the risks are finite, all observed log ratios are zero. A rule requiring a positive lower confidence endpoint
then has rejection probability zero at this null. Distinct generators with equal KL risk can have positive log-ratio variance. Cancellation of the true log density in \eqref{eq:relative-kl-target}
also appears in relative likelihood comparisons \citep{vuong1989}.

\smallskip \noindent \textbf{Conditional Fr\'echet Inception Distance (CFID).} Let $Y$ be the observed response and $\widetilde Y$ a generated
response at the same covariate $X\sim P_X$, with conditional laws
$P(\cdot\mid X)$ and $Q(\cdot\mid X)$, respectively. We use $X$ and the responses themselves as features. With finite second moments and nonsingular $\Var(X)$, the joint Gaussian moment formula of \citet[Section~III]{soloveitchik2021} gives zero population CFID if and only if
\[
\E Y=\E\widetilde Y,\qquad
\Var(Y)=\Var(\widetilde Y),\qquad
\Cov(X,Y)=\Cov(X,\widetilde Y).
\]
These are moments of the joint laws of $(X,Y)$ and $(X,\widetilde Y)$. They can agree even when the conditional means $\E(Y\mid X)$ and
$\E(\widetilde Y\mid X)$ differ.

To see the consequence for conditional fit, let $h(X)$ be a
square-integrable nonlinear function with $\E h(X)=0$,
$\Cov\{X,h(X)\}=0$ and $\E\{h(X)^2\}>0$. Consider the scalar
conditional laws $P(\cdot\mid X)=N\{h(X),1\}$ and $ Q(\cdot\mid X)=N\{-h(X),1\}$. Both responses have mean zero, variance $1+\E\{h(X)^2\}$ and zero
cross-covariance with $X$. Their CFID is therefore zero, although the conditional means $h(X)$ and $-h(X)$ differ with positive probability. With a characteristic
response kernel, the ECMMD risk is zero for $P$ and positive for $Q$.

\citet{soloveitchik2021} estimate CFID by substituting empirical moments into the population formula. They do not provide a test or confidence interval for comparing the CFIDs of two generators on the same evaluation sample.

\smallskip \noindent \textbf{Best-model inference from paired losses.}
Conditional on the fitted generators, the loss vectors $(L_{i1},\ldots,L_{iL})$, where $L_{i\ell}=-S_{i\ell}$, are i.i.d.\ across evaluation observations. Candidates in the same vector share the observed response. Each coordinate has mean $\E L_{i\ell}=d_\ell-C_0$. Thus $\E(L_{ik}-L_{i\ell})=\Delta_{\ell k}$, and minimizing expected loss is equivalent to minimizing ECMMD. Paired loss comparisons go back to \citet{diebold1995}.
\citet{hansen2011} test equality of expected losses among the remaining candidates and remove one candidate after each rejection. In Algorithm~\ref{alg:optimality}, an excluded generator can still serve as a competitor in subsequent stages.

The sample-split procedure of \citet{lei2020} compares each candidate with its competitors using the maximum Studentized loss difference. Its guarantee bounds the
probability of excluding a fixed risk minimizer. In Algorithm~\ref{alg:optimality}, we
use the full evaluation sample and calibrate the candidatewise maxima jointly by
multiplier stepdown \citep{romano2005}. Theorem~\ref{thm:simultaneous-summary} bounds the
probability that the resulting set excludes any population minimizer. Other approaches use cross-fitted exponential weighting \citep{zhangleelei2026} or select a competitor on one subsample and test on another \citep{kimramdas2025}. The latter work also develops simultaneous coverage of
population minimizers and local minimax guarantees. Section~\ref{sec:num-minimizers} compares Optimality stepdown with benchmarks including Screened CVC and Kim--Ramdas, using the same score matrix. Appendix~\ref{app:benchmark-implementations}
gives the implementation details.

\smallskip \noindent \textbf{Rank uncertainty.}
\citet{hall2009} study bootstrap uncertainty in empirical rankings. Simultaneous rank inference from confidence regions and pairwise comparisons is developed by \citet{mogstad2024}, \citet*{klein2020} and \citet*{almohamad2022}. In particular, \citet{mogstad2024} use directional Romano--Wolf stepdown tests to obtain rank sets covering the entire population tie range. We apply the stepdown tests to paired differences in kernel scores and use the reported orderings to form the rank sets in \eqref{eq:ranks}. If all reported orderings are correct, each set contains the generator's full population rank range.

\clearpage
{\setlength{\bibsep}{0pt}
\bibliography{references}}
\end{document}